\documentclass[11pt]{article}

\usepackage[T1]{fontenc}
\usepackage[utf8]{inputenc}
\usepackage{lmodern}
\usepackage{amsmath,amssymb,amsthm,mathtools}
\usepackage{bm}
\usepackage{graphicx}
\usepackage{booktabs}
\renewcommand{\arraystretch}{1.12}
\usepackage{algorithm}
\usepackage{algpseudocode}
\usepackage{placeins}
\usepackage{longtable}
\usepackage{float}
\usepackage{needspace}
\algrenewcommand\algorithmicrequire{\textbf{Input:}}
\algrenewcommand\algorithmicensure{\textbf{Output:}}
\usepackage[margin=1in]{geometry}
\usepackage[round]{natbib}
\usepackage{xcolor}
\usepackage{microtype}
\usepackage{hyperref}
\hypersetup{
  colorlinks=true,
  linkcolor=blue!60!black,
  citecolor=blue!60!black,
  urlcolor=blue!60!black
}

\theoremstyle{plain}
\newtheorem{theorem}{Theorem}
\newtheorem{corollary}{Corollary}[section]
\newtheorem{lemma}{Lemma}[section]
\theoremstyle{definition}
\newtheorem{assumption}{Assumption}
\theoremstyle{remark}
\newtheorem{remark}{Remark}

\newcommand{\proofptr}[2]{\textup{(Proof in \hyperref[#1]{#2}.)}}
\newcommand{\backtostmt}[2]{\noindent\hyperref[#1]{\textit{[Back to #2]}}\par\medskip}
\newcommand{\suppref}[2]{\hyperref[#1]{#2}}

\title{\textbf{Fast Semi-Supervised Two-Sample Inference via Rank-Constrained Grid Convolution}$^\dagger$}
\author{Hengyao Xu,\quad Tao Tan$^*$ \\[4pt]
\normalsize College of Mathematics and Systems Science, Xinjiang University,\\
\normalsize Urumqi, Xinjiang, China}
\date{}

\begin{document}
\maketitle
\begingroup
\renewcommand\thefootnote{}\footnote{\hspace{-1.8em}$^*$Corresponding author. Email: \texttt{ttan303@163.com}.}%
\footnote{\hspace{-1.8em}$^\dagger$This research was supported by the Natural Science Foundation of Xinjiang Uygur Autonomous Region (No.~2025D14015) and the National Natural Science Foundation of China (No.~72571102).}%
\addtocounter{footnote}{-2}
\endgroup

\begin{abstract}
Semi-supervised two-sample inference uses unlabelled covariate observations to improve estimation of population comparison probabilities. Computational cost grows rapidly with sample size because semiparametric single-index estimation involves all labelled pairs and perturbation inference requires repeated model fitting. We propose rank-constrained grid convolution with linked bandwidth (RCG-LB), which exploits the additive structure of subject scores and perturbation weights together with the ordering of observed responses. Subject-level Lagrange interpolation, rank-constrained convolution and adjoint scans allow the method to evaluate the discretised objective and its gradient without explicitly constructing the training pairs. We establish uniform approximation bounds, local optimisation stability and first-order equivalence to the exact linked-bandwidth estimator and its perturbation inference under suitable regularity conditions. Under a sufficient grid refinement scheme, this equivalence holds with an $O_p(n^{7/4}\sqrt{\log n})$ training cost per objective and gradient evaluation and $O_p(n)$ working storage. At 2,000 labelled subjects per group, the proposed method achieves 17.6--32.2-fold point-fitting speedups and approximately 88--90\% peak memory savings over explicit pair-grid computation. Simulation studies and two applications assess numerical accuracy, speed and finite-sample inference.
\end{abstract}


\section{Introduction}

The strict comparison probability $\theta = \Pr(Y_1 < Y_2)$ is widely used in biomedical risk assessment, socioeconomic surveys and treatment evaluation. This estimand generalises the classical Mann--Whitney functional \citep{Mann1947,Hoeffding1948} and correlated area-under-the-curve analysis \citep{DeLong1988}. In many studies, outcomes $Y_{ki}$ are costly or observed only on labelled subsamples $L_k$ ($k\in\{1,2\}$), whereas baseline covariates $\bm{X}_{ki}\in\mathbb R^{d_k}$ are recorded on larger unlabelled cohorts $U_k$. Semi-supervised inference improves estimation efficiency by projecting outcome information onto covariates before averaging over the combined samples, as established for mean and regression problems \citep{Chakrabortty2018,Zhang2019,Azriel2022,Zhang2022,Zhang2023} and extended to prediction-powered, $M$-estimation, and $U$-statistic settings \citep{Angelopoulos2023,Zrnic2024,Song2024,Kim2024}.

For two-sample comparisons, \citet{Tan2025} model $\Pr(Y_1<Y_2\mid \bm{X}_1, \bm{X}_2)$ via a single linear index $g(\bm{X}_1^\top\bm{\beta}_{(1)}+\bm{X}_2^\top\bm{\beta}_{(2)})$ fitted by semiparametric least squares \citep{Ichimura1993,Haerdle1993}. Their framework gives three semi-supervised estimators and uses shared-subject Gamma perturbation resampling \citep{Jin2001} to account for dependence between comparisons that share a subject. Related single-index conditional imputation constructions have also been extended to grouped two-sample functionals \citep{Xu2026}.

The cost of this procedure grows rapidly with the number of cross-group pairs. With $n_1,n_2$ labelled subjects and $M_1,M_2$ total subjects per group, training involves $P=n_1n_2$ labelled pairs and prediction involves $M_1M_2$ pairs. For example, $n_1=n_2=240$ yields $P=57{,}600$, $n_1=n_2=1{,}000$ yields $10^6$, and $n_1=n_2=2{,}000$ yields $4\times 10^6$ pairs. Direct evaluation of the Nadaraya--Watson regression and its index gradient requires $O(P^2)$ operations per objective call and $O(PM_1M_2)$ operations for readout. The semiparametric least-squares (SLS) objective is non-convex, and its linked bandwidth $h(\bm{\eta})$ updates with the projected spread at each candidate $\bm{\eta}$. Quasi-Newton optimisation therefore invokes dozens of evaluations per fit, while full Gamma perturbation inference repeats optimisation across $B$ replicates (typically $B=200$ or $300$). Analytical variance formulas \citep{Wang2025} and linearised $k$-step approximations \citep{Andrews2002} provide related approaches to inference. We accelerate the linked-bandwidth SLS fit itself so that the complete Gamma refitting procedure remains feasible.

Fast kernel summation reduces the cost of evaluating the regression. Applied to explicit pair inputs, these methods process $P$ pair coordinates and weights at each iterate. Binned fast Fourier convolution \citep{Wand1994,Gramacki2017} deposits observed points onto a regular grid prior to FFT convolution, so direct application materialises and bins all $P$ pair scores. One-dimensional fast Gaussian approximations via Taylor expansions \citep{TangKarunamuni2016}, complex sum-of-exponentials \citep{Jiang2019}, and nonuniform FFTs with analytic derivatives \citep{Wagner2025,Doumeche2025} achieve linear or near-linear scaling in the input count. Exact univariate recursions for compactly supported or exponential/Matérn kernels \citep{Langrene2019,Langrene2021,Hofmeyr2021} achieve similar scaling. When applied to $P$ pair projections that reorder as $\bm{\eta}$ updates, all of these methods still incur pair-level spreading, transform, or re-sorting operations at every step. Matrix-free GPU reductions \citep{Charlier2021} keep memory linear in $P$ while retaining $O(P^2)$ arithmetic work.

Several recent computational methods exploit algebraic structure to reduce the cost of statistical estimation, including contraction-order optimisation for higher-order $U$-statistics \citep{Chen2026}, grid-point approximation for distributed smoothing \citep{Gao2025}, spectral kernels for quantile regression \citep{Tang2025}, and structured Gaussian-process approximations \citep{Beckman2023}. Work connecting deterministic approximation tolerances to inferential stability \citep{Beckman2024,Pagani2024,Shin2024,Zeng2008,Cheng2010} clarifies when fast solvers preserve asymptotic distributions and resampling validity. The two-sample problem studied here combines an additive two-sample index, non-separable comparison indicators, a moving linked bandwidth with a density floor, and $B$ subject-weighted refits. This structure allows subject-level algebra to bypass pair materialisation in the grid training core.

We exploit three algebraic identities to move grid construction from the $O(n_1n_2)$ pair domain to the $O(n_1+n_2)$ subject domain. First, the pair index $t_{ij}(\bm{\eta})=\bm{X}_{1i}^\top\bm{\beta}_{(1)}+\bm{X}_{2j}^\top\bm{\beta}_{(2)}$ is additive across subjects. Dividing by its unweighted labelled standard deviation $s(\bm{\eta})$ maps the moving Gaussian bandwidth $h(\bm{\eta})$ onto a fixed dimensionless width $c=n^{-1/3}$, while absorbing scale motion into a scalar density floor $F(\bm{\eta})$ and a fixed block-diagonal covariance matrix. Second, the comparison indicators $H_{ij}=\mathbf 1\{Y_{1i}<Y_{2j}\}$ depend solely on fixed response ranks. Sorting $Y_1$ and $Y_2$ once collapses indicator-restricted summation over $\{i:Y_{1i}<Y_{2j}\}$ into rank-constrained prefix and suffix scans. Third, Gamma perturbation weights $\zeta_{ij}=u_i+v_j$ are also subject-additive across pools, preserving bilinear subject structure across objective, gradient, and four-pool prediction evaluations.

Rank-constrained grid convolution with linked bandwidth (RCG-LB) combines these identities. We first represent each of the $n_1+n_2$ subjects by a $q$-point local Lagrange stencil and assemble the discrete pair measures through rank-constrained convolution. Reverse-mode adjoint scans then evaluate the exact smooth-region discrete gradients, including the derivatives of $h(\bm{\eta})$ and $F(\bm{\eta})$. For practical stability, the complete solver pairs this core with weighted least-squares initialisation, local readout corrections near density-floor crossings, adaptive resolution doubling, and a nonuniform FFT fallback when refinement tolerances are not met.

This paper makes three main contributions. First, we introduce RCG-LB, a subject-level algorithm that evaluates the discretised linked-bandwidth SLS objective and its smooth-region gradient without forming training pairs across nominal and Gamma refits, backed by exact algebraic identities for the forward/adjoint rank scans and linked-bandwidth chain rule (Theorems~1--2). Second, we establish uniform high-order grid approximation bounds outside boundary strips around the density floor (Theorem~3), together with local optimisation stability and conditional first-order equivalence to the exact linked-bandwidth estimator and its perturbation inference within a common stationary basin (Theorem~4). Under a sufficient grid refinement schedule, this equivalence holds with an $O_p(n^{7/4}\sqrt{\log n})$ single-evaluation training core cost and $O_p(n)$ working storage (Corollary~4.1). Third, we verify accuracy, computational efficiency, memory usage, and finite-sample inference across paired benchmarks, $4{,}000$ Monte Carlo replications ($900{,}000$ perturbations), and two real-data studies.

Against direct Gaussian summation for the linked-bandwidth criterion, RCG-LB agrees within $1.31\times 10^{-8}$ across point and perturbed fits. Relative to explicit pair grids at $2{,}000$ labelled and $2{,}000$ unlabelled subjects per group, it achieves 17.6--32.2-fold point-fit speedups and 87.9\%--89.7\% peak resident-memory reductions. It also scales to $2.5\times 10^7$ pairs ($5{,}000$ labelled and $5{,}000$ unlabelled subjects per group) in under 19 seconds and 174 MiB, whereas at very small sample sizes ($50$ subjects per group) the grid methods have similar costs.

The remainder of the paper is organised as follows. Section~2 introduces the semi-supervised two-sample setting, linked-bandwidth SLS objective, and Gamma perturbation estimators. Section~3 develops the subject-level grid representation, rank scans and adjoint gradients in Theorems~1--2 and Algorithm~1. Section~4 establishes the approximation and inference results in Theorems~3--4 and Corollary~4.1. Sections~5 and~6 report simulation studies and two real-data applications, and Section~7 concludes, with Supplementary Materials~S1--S4 providing proofs, implementation details, and additional numerical diagnostics.

\section{Statistical Framework}

\subsection{Semi-supervised two-sample comparison}

A comparison of two populations often centres on the probability that a response drawn from the first population falls below one drawn independently from the second. Let $(\bm{X}_k,Y_k)$ denote the covariates and response of a subject drawn from population $k\in\{1,2\}$. For two independent draws, our target is
\begin{equation}\label{eq:theta_target}
\theta=\Pr(Y_1<Y_2)=\mathbb E(H),\qquad H=\mathbf 1\{Y_1<Y_2\}.
\end{equation}
The expectation is taken under the product distribution of independent draws from the two populations, so $\theta$ compares independent draws and assigns zero to ties. When responses are available for only a subset of subjects, covariates measured on the full sample provide a second source of information about this probability \citep{Tan2025}.

For each group $k\in\{1,2\}$, we observe a labelled sample of $n_k$ subjects and an additional unlabelled covariate sample of $N_k$ subjects:
\[
\mathcal L_k=\{(\bm{X}_{ki},Y_{ki}):i\in L_k\},\qquad
\mathcal U_k=\{\bm{X}_{ki}:i\in U_k\},
\]
where $L_k=\{1,\dots,n_k\}$ and $U_k=\{n_k+1,\dots,M_k\}$ with $M_k=n_k+N_k$ and $\bm{X}_{ki}\in\mathbb R^{d_k}$. Writing $A_k=L_k\cup U_k$, the labelled subjects are nested within the full covariate sample $\{\bm{X}_{ki}:i\in A_k\}$. The four samples are mutually independent, observations are independent and identically distributed within each sample, and labelled and unlabelled subjects within each group share the same covariate distribution. We write $n=n_1+n_2$, $N=N_1+N_2$, and $M=n+N$.

Each labelled subject in group~1 contributes to a comparison with every labelled subject in group~2. Averaging $H_{ij}=\mathbf 1\{Y_{1i}<Y_{2j}\}$ over these $P=n_1n_2$ pairs gives the strict-comparison form of the Mann--Whitney estimator $\widehat\theta_{\mathrm{MW}}=P^{-1}\sum_{i\in L_1}\sum_{j\in L_2}H_{ij}$ \citep{Mann1947}. We take $P>1$ and $N_1,N_2\ge 1$. To incorporate the unlabelled subjects, condition on the covariates of both members of a pair. Writing $\bm{Z}=(\bm{X}_1^\top,\bm{X}_2^\top)^\top\in\mathbb R^{d_1+d_2}$, the law of total expectation yields
\begin{equation}\label{eq:reg_target}
m(\bm{z})=\Pr(Y_1<Y_2\mid \bm{Z}=\bm{z}),\qquad
\theta=\mathbb E\{m(\bm{Z})\}.
\end{equation}
This identity separates the conditional comparison probability from its expectation over the covariates. Labelled cross-group pairs are used to estimate $m(\bm{z})$ by regressing the comparison indicator $H$ on the covariates. Averaging over all $M_1M_2$ covariate pairs incorporates the unlabelled covariates in estimation of the outer expectation \citep{Tan2025}. Reusing each labelled subject across all opposite-group pairs induces the dependence structure of a two-sample $U$-statistic. The same labelled observations also contribute to the outer covariate average.

\subsection{Single-index estimation}

Estimating $m(\bm{z})$ nonparametrically in $d=d_1+d_2$ dimensions suffers from the curse of dimensionality when both groups carry multiple covariates. Following \citet{Tan2025}, we model $m(\bm{z})$ by $g(\bm{z}^\top\bm{\beta})$ with an unknown smooth link $g$. Choose a covariate with a nonzero index coefficient as the first coordinate, and fix its coefficient at one to identify the scale and orientation of the index. For $\bm{\beta}=(1,\bm{\eta}^\top)^\top$ with $\bm{\eta}\in\mathbb R^{d-1}$, the index of a pair is
\begin{equation}\label{eq:pair_index}
t_{ij}(\bm{\eta})=\bm{z}_{ij}^\top\bm{\beta}
=\bm{X}_{1i}^\top\bm{\beta}_{(1)}+\bm{X}_{2j}^\top\bm{\beta}_{(2)},
\qquad \bm{z}_{ij}=(\bm{X}_{1i}^\top,\bm{X}_{2j}^\top)^\top,
\end{equation}
where $\bm{\beta}_{(1)}$ and $\bm{\beta}_{(2)}$ are the coefficient blocks for the two groups.

As the index direction changes during fitting, the spread of the projected observations changes with it. Following the standard deviation rule of \citet[Section 5.1]{Tan2025}, we link the bandwidth to the current index direction and update it at every evaluation of the semiparametric least-squares (SLS) objective. Let $\mathcal P=L_1\times L_2$, write $p=(i,j)$ for a pair, and let $\bar{\bm{z}}$ be the mean of $\bm{z}_p$ over $\mathcal P$. The linked bandwidth is
\begin{equation}\label{eq:linked_bw}
h(\bm{\eta})=n^{-1/3}s(\bm{\eta}),\qquad
s(\bm{\eta})=\sqrt{\bm{\beta}^\top \bm{C}\bm{\beta}},\qquad
\bm{C}=\frac{1}{P-1}\sum_{p\in\mathcal P}(\bm{z}_p-\bar{\bm{z}})(\bm{z}_p-\bar{\bm{z}})^\top .
\end{equation}
We optimise over $\mathcal U=\{\bm{\eta}\in\mathbb R^{d-1}:s(\bm{\eta})>0\}$. Here $s(\bm{\eta})$ measures variation across the $P$ labelled pairs, whereas the factor $n^{-1/3}$ depends on the number of labelled subjects.

To describe the original fit and its perturbations together, let $w_p$ be nonnegative weights summing to one over $\mathcal P$; the original fit uses $w_p=1/P$. For $h=h(\bm{\eta})>0$, define $K_h(x)=\exp\{-x^2/(2h^2)\}/(\sqrt{2\pi}h)$. The weighted Nadaraya--Watson estimate at an index value $t$ is
\begin{equation}\label{eq:nw_ratio}
\widehat g_{\bm{\eta},w}(t)=
\frac{\sum_{p\in\mathcal P}w_p H_p K_h(t-t_p(\bm{\eta}))}
{\max\left\{\sum_{p\in\mathcal P}w_p K_h(t-t_p(\bm{\eta})),\,\omega\right\}} .
\end{equation}
At a labelled pair's own index value $t_p(\bm{\eta})$, both sums include the contribution of pair $p$ itself. The lower bound $\omega$ stabilises the ratio in regions of low design density, and we set $\omega=10^{-5}$ throughout the numerical studies. We estimate the index by semiparametric least squares \citep{Ichimura1993}, seeking a local minimiser $\widehat{\bm{\eta}}_w$ of
\begin{equation}\label{eq:sls_obj}
L_w(\bm{\eta})=\sum_{p\in\mathcal P}w_p
\left\{H_p-\widehat g_{\bm{\eta},w}\big(t_p(\bm{\eta})\big)\right\}^2 .
\end{equation}
Each change in $\bm{\eta}$ moves both the kernel centres and the evaluation points while updating the bandwidth $h(\bm{\eta})$. At the fitted index, write $\widehat m_{ij}=\widehat g_{\widehat{\bm{\eta}}_w,w}\{t_{ij}(\widehat{\bm{\eta}}_w)\}$ for the predicted comparison probability of any pair in $A_1\times A_2$.

\subsection{Estimation and perturbation inference}

The fitted regression surface $\widehat m_{ij}$ yields three semi-supervised estimators that target the same probability and differ in how they combine observed comparisons with predictions over the available covariate pairs \citep[Section 2.3]{Tan2025}. For $S\in\{L,U,A\}$, denote the arithmetic mean of an array $f_{ij}$ over $S_1\times S_2$ by $\langle f\rangle_{SS}$. With the original fit and $\lambda=n/M$, the three estimators are
\begin{equation}\label{eq:three_est}
\begin{aligned}
\widehat\theta_1&=\langle\widehat m\rangle_{AA},\\
\widehat\theta_2&=\lambda\langle H\rangle_{LL}+(1-\lambda)\langle\widehat m\rangle_{UU},\\
\widehat\theta_3&=\lambda\langle\widehat m\rangle_{LL}+(1-\lambda)\langle\widehat m\rangle_{UU}.
\end{aligned}
\end{equation}
The first estimator includes mixed pairs with one labelled and one unlabelled subject. The other two share the same prediction average over unlabelled pairs and differ only on the labelled block: $\widehat\theta_2$ retains the observed comparisons, whereas $\widehat\theta_3$ replaces them with fitted probabilities.

Comparisons that share a subject also share that subject's response. Perturbation resampling accounts for this shared-subject dependence by assigning a single random weight to each subject \citep[Section 4]{Jin2001,Tan2025}. In each replicate, draw independent weights $u_i$ for $i\in A_1$ and $v_j$ for $j\in A_2$ from a Gamma distribution with shape and rate both equal to $1/4$, so each weight has mean one and variance four. For every pair, set $\zeta_{ij}=u_i+v_j$. Normalising on the labelled pairs gives the training weights
\begin{equation}\label{eq:gamma_weights}
w_{ij}=\frac{\zeta_{ij}}{n_2\sum_{i\in L_1}u_i+n_1\sum_{j\in L_2}v_j},
\qquad (i,j)\in\mathcal P .
\end{equation}

We refit the index and link with these training weights, keeping $\bm{C}$ fixed and updating $h(\bm{\eta})$ throughout the optimisation. Let $\widehat m^*$ denote the resulting predictions and set $V=\lambda\langle\zeta\rangle_{LL}+(1-\lambda)\langle\zeta\rangle_{UU}$. Using the same subject weights in the final averages gives the perturbed estimators
\begin{equation}\label{eq:perturbed_est}
\begin{aligned}
\widehat\theta_1^*&=\frac{\langle\zeta\widehat m^*\rangle_{AA}}{\langle\zeta\rangle_{AA}},\\
\widehat\theta_2^*&=\frac{\lambda\langle\zeta H\rangle_{LL}+(1-\lambda)\langle\zeta\widehat m^*\rangle_{UU}}{V},\\
\widehat\theta_3^*&=\frac{\lambda\langle\zeta\widehat m^*\rangle_{LL}+(1-\lambda)\langle\zeta\widehat m^*\rangle_{UU}}{V}.
\end{aligned}
\end{equation}
Setting all subject weights to one recovers \eqref{eq:three_est}. For each $\ell\in\{1,2,3\}$, let $\bar\theta_\ell^*$ be the mean of $B$ independent perturbation estimates conditional on the data. We report the standard error and 95\% Wald interval
\begin{equation}\label{eq:se_wald}
\widehat{\mathrm{SE}}_\ell=
\left\{\frac{1}{B-1}\sum_{b=1}^B
(\widehat\theta_\ell^{*(b)}-\bar\theta_\ell^*)^2\right\}^{1/2},
\qquad
\widehat\theta_\ell\ \pm\ z_{0.975}\widehat{\mathrm{SE}}_\ell ,
\end{equation}
where $z_{0.975}$ is the standard normal quantile.

Direct evaluation of the SLS objective \eqref{eq:sls_obj} requires $P^2$ kernel evaluations, and prediction over all covariate pairs requires $PM_1M_2$ operations per fit. Fast kernel summation reduces the cost of smoothing, yet methods that explicitly form the pair indices still process $P$ training pairs at each evaluation and $M_1M_2$ pairs for prediction. The identities in \eqref{eq:pair_index}, \eqref{eq:gamma_weights}, and \eqref{eq:theta_target} allow us to organise these calculations by subject. The index adds two subject scores, the pair weight adds two subject weights up to a common normalising factor, and sorting the labelled responses in group~1 turns the strict comparison $Y_{1i}<Y_{2j}$ into a prefix of that ordering for each $j$. Together, these features lead to the grid convolution developed in Section~3.

\section{Rank-Constrained Grid Convolution}

\begin{figure}[!t]
\centering
\includegraphics[width=\textwidth]{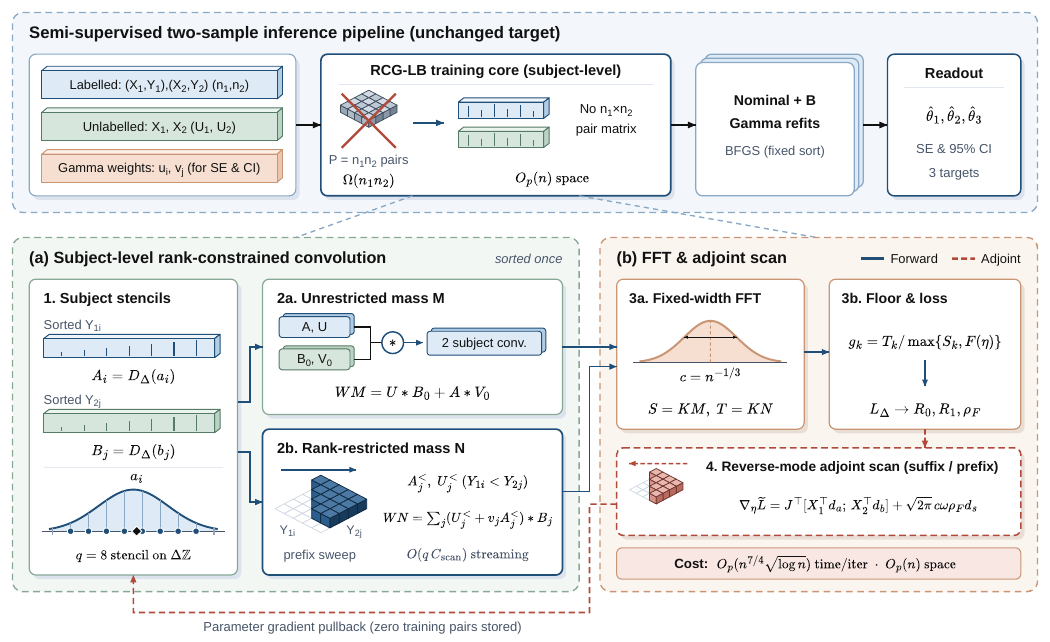}
\caption{Overview of semi-supervised two-sample inference with RCG-LB (top) and its subject-level computation (bottom). Rather than materialising all $P=n_1n_2$ pairs, RCG-LB (a) sorts responses once, applies $q=8$ local Lagrange stencils per subject, and assembles the unrestricted and rank-restricted grid masses via prefix scans; and (b) evaluates the fixed-width FFT Gaussian convolution ($c=n^{-1/3}$) and linked-bandwidth floor before pulling back parameter gradients through reverse-mode adjoint scans. Symbols are defined in Sections~3.1--3.2.}
\label{fig:1}
\end{figure}

The index of a pair is determined by two subject scores. Interpolating the subject scores and applying rank-constrained convolution gives the discrete pair measures without forming all $P$ pairs (Figure~\ref{fig:1}). In \eqref{eq:nw_ratio}--\eqref{eq:sls_obj}, the bandwidth changes with the index direction, and the numerator includes pairs whose responses satisfy $Y_{1i}<Y_{2j}$. We first put the scores on a common standardised scale so that a single fixed-width grid accommodates both kernel sums.

\subsection{Subject-level grid representation}

The scale $s(\bm{\eta})$ in \eqref{eq:linked_bw} is defined over all labelled pairs, yet it can be obtained from the two groups separately. Let $\bar{\bm{X}}_k$ be the mean of the labelled covariates in group $k\in\{1,2\}$ and write
\begin{equation}\label{eq:Qk_scatter}
\bm{Q}_k=\sum_{i\in L_k}(\bm{X}_{ki}-\bar{\bm{X}}_k)(\bm{X}_{ki}-\bar{\bm{X}}_k)^\top.
\end{equation}
In the cross-product block of $\bm{C}$, each centred vector in group~1 is paired with every centred vector in group~2, so the block factors into the outer product of two zero sums. Each vector in the first group occurs $n_2$ times and each in the second occurs $n_1$ times, giving the block-diagonal representation
\begin{equation}\label{eq:C_block}
\bm{C}=\frac{1}{P-1}
\begin{pmatrix}
n_2 \bm{Q}_1 & \bm{0}\\
\bm{0} & n_1 \bm{Q}_2
\end{pmatrix}.
\end{equation}

For $\bm{\eta}\in\mathcal U$, set $c=n^{-1/3}$ and $\bm{\gamma}=\bm{\beta}/s(\bm{\eta})$, so that $\bm{\gamma}^\top \bm{C}\bm{\gamma}=1$ and $\gamma_1>0$. With $a_i=\bm{X}_{1i}^\top\bm{\gamma}_{(1)}$ and $b_j=\bm{X}_{2j}^\top\bm{\gamma}_{(2)}$, the standardised index is
\begin{equation}\label{eq:std_index}
\tau_{ij}=a_i+b_j=\frac{t_{ij}(\bm{\eta})}{s(\bm{\eta})}.
\end{equation}
On this scale the bandwidth equals $c$ throughout the fit. Indeed, for a query $x$ on the standardised scale and $s=s(\bm{\eta})$, the Gaussian kernel satisfies
\[
K_{cs}(sx-t_{ij}(\bm{\eta}))
=\frac{1}{\sqrt{2\pi}\,cs}\,k_c(x-\tau_{ij}),
\qquad k_c(y)=\exp\{-y^2/(2c^2)\}.
\]

The two kernel sums in \eqref{eq:nw_ratio} smooth different empirical measures on the same locations $\tau_{ij}$. Writing $\delta_y$ for a unit point mass at $y$, define
\begin{equation}\label{eq:emp_measures}
\mu_0=\sum_{(i,j)\in\mathcal P}w_{ij}\delta_{\tau_{ij}},
\qquad
\mu_1=\sum_{(i,j)\in\mathcal P}w_{ij}H_{ij}\delta_{\tau_{ij}}.
\end{equation}
Let $(k_c*\mu)(x)=\int k_c(x-y)\,d\mu(y)$. Multiplying the numerator and denominator of \eqref{eq:nw_ratio} by $\sqrt{2\pi}\,cs$ yields
\begin{equation}\label{eq:std_ratio}
\widehat g_{\bm{\eta},w}(sx)=
\frac{(k_c*\mu_1)(x)}
{\max\{(k_c*\mu_0)(x),F(\bm{\eta})\}},
\qquad F(\bm{\eta})=\sqrt{2\pi}\,c\,s(\bm{\eta})\,\omega.
\end{equation}
Thus the kernel width $c$ stays fixed during optimisation, while scale motion is absorbed into the scalar density floor $F(\bm{\eta})$.

We approximate $\mu_0$ and $\mu_1$ on the regular grid $\Delta\mathbb Z$, where $\Delta=c/r$ for a chosen resolution $r>0$. For a subject score $x$, take $q\ge 2$ consecutive nodes starting at index $k(x)$ and express the score in local grid coordinates:
\[
k(x)=\lfloor x/\Delta\rfloor-\lfloor q/2\rfloor+1,
\qquad \xi(x)=x/\Delta-k(x).
\]
The Lagrange basis on these nodes assigns the signed measure
\begin{equation}\label{eq:lagrange_stencil}
D_\Delta(x)=\sum_{h=0}^{q-1}\ell_h(\xi(x))\,
\delta_{(k(x)+h)\Delta},
\qquad
\ell_h(\xi)=\prod_{\substack{0\le m<q\\m\ne h}}
\frac{\xi-m}{h-m}.
\end{equation}
Integrating a function against $D_\Delta(x)$ evaluates its local polynomial interpolant at $x$, and the weights sum to one because interpolation reproduces constants. For $q=8$, the interpolant has degree at most seven. Because higher-order weights can be negative, grid predictions may fall slightly outside $[0,1]$, and we retain those values in the loss and final averages.

To represent a pair, write $\mathsf{A}_i=D_\Delta(a_i)$ and $\mathsf{B}_j=D_\Delta(b_j)$, with grid masses $\mathsf{A}_i[k]$ and $\mathsf{B}_j[l]$ at $k\Delta$ and $l\Delta$. Tensor-product interpolation of a function of the sum assigns weight $\mathsf{A}_i[k]\mathsf{B}_j[l]$ to $(k+l)\Delta$. Collecting terms with the same index sum yields the linear convolution
\begin{equation}\label{eq:pair_conv}
\mathsf{A}_i*\mathsf{B}_j
=\sum_{m\in\mathbb Z}
\left\{\sum_{k\in\mathbb Z}\mathsf{A}_i[k]\mathsf{B}_j[m-k]\right\}\delta_{m\Delta}.
\end{equation}
Replacing each $\delta_{\tau_{ij}}$ in \eqref{eq:emp_measures} by $\mathsf{A}_i*\mathsf{B}_j$ gives the grid representations of $\mu_0$ and $\mu_1$. Every pair involving subject $i$ uses the same $\mathsf{A}_i$, while the response ordering determines which $\mathsf{B}_j$ contribute to $\mu_1$.

\subsection{Rank-constrained convolution and adjoint computation}

We now assemble the grid equivalents of $\mu_0$ and $\mu_1$ without forming pairs. Fix subject weights $u_i,v_j$ with total mass $W=\sum_{(i,j)\in\mathcal P}(u_i+v_j)$, and identify each grid measure with its vector of node masses. Let $\mathbf M$ and $\mathbf N$ represent $\mu_0$ and $\mu_1$ on the grid. To form $\mathbf M$, we only need the unweighted and weighted subject totals
\[
\bm{A}=\sum_{i\in L_1}\mathsf A_i,\quad \bm{U}=\sum_{i\in L_1}u_i\mathsf A_i,\qquad
\bm{B}_0=\sum_{j\in L_2}\mathsf B_j,\quad \bm{V}_0=\sum_{j\in L_2}v_j\mathsf B_j.
\]
Distributing the two terms of $\zeta_{ij}=u_i+v_j$ over \eqref{eq:pair_conv} expresses $\mathbf M$ as two subject-level convolutions:
\begin{equation}\label{eq:M_conv}
W\mathbf M=\bm{U}*\bm{B}_0+\bm{A}*\bm{V}_0.
\end{equation}

For $\mathbf N$, the eligible subjects in group~1 depend on the response of subject $j$ in group~2. As the responses in group~2 are traversed in increasing order, the set of eligible group-1 subjects can only grow, so the corresponding grid totals can be updated incrementally. Sort both groups by increasing response and define the prefix sums
\begin{equation}\label{eq:prefix_sums}
\bm{A}_j^{<}=\sum_{i:Y_{1i}<Y_{2j}}\mathsf A_i,\qquad
\bm{U}_j^{<}=\sum_{i:Y_{1i}<Y_{2j}}u_i\mathsf A_i .
\end{equation}
As $Y_{2j}$ increases, each group-1 subject enters these totals once; at a tie, we evaluate the group-2 contribution before adding the tied subjects from group~1. The resulting forward scan gives
\begin{equation}\label{eq:N_scan}
W\mathbf N=\sum_{j\in L_2} (\bm{U}_j^{<}+v_j \bm{A}_j^{<})*\mathsf B_j.
\end{equation}
Each term adds at most $q$ shifted copies of the current weighted combination to the output. The response order and prefix cutoffs remain fixed throughout optimisation and across all perturbations.

To evaluate the regression at all grid nodes, set $K_{kl}=k_c((k-l)\Delta)$ and form the grid vectors
\begin{equation}\label{eq:grid_eval}
\bm{S}=\bm{K}\mathbf M,\qquad \bm{T}=\bm{K}\mathbf N,\qquad
D_k=\max\{S_k,F\},\qquad g_k=T_k/D_k .
\end{equation}
Because $\bm{K}$ is Toeplitz, a zero-padded fast Fourier transform (FFT) evaluates each convolution. Moreover, since $H_{ij}^2=H_{ij}$, interpolating the squared residual on the tensor grid expresses the discrete SLS objective entirely in terms of $\mathbf M$, $\mathbf N$, and $\bm{g}=(g_k)$:
\begin{equation}\label{eq:grid_loss}
L_\Delta(\bm{\gamma},F)
=\sum_{(i,j)\in\mathcal P}w_{ij}
  \sum_k(\mathsf A_i*\mathsf B_j)[k](H_{ij}-g_k)^2
=\mathbf 1^\top\mathbf N-2\mathbf N^\top \bm{g}
  +\mathbf M^\top(\bm{g}\odot \bm{g}),
\end{equation}
where $\odot$ denotes elementwise multiplication. Squaring at each grid node before averaging allows all pairs contributing to a node to share a single fitted value.

To differentiate \eqref{eq:grid_loss} without forming a pairwise Jacobian, we propagate sensitivities backwards through $\bm{S}$, $\bm{T}$, and $\bm{g}$. The adjoint fields $\bm{R}_0$ and $\bm{R}_1$ measure how the loss changes when mass is added to each node of $\mathbf M$ and $\mathbf N$, respectively, while $\rho_F$ collects the sensitivity to the density floor $F$. Write $I_k=\mathbf 1\{S_k>F\}$ and $\psi_k=2(\mathbf M_k g_k-\mathbf N_k)/D_k$. Substituting $dg_k=(dT_k-g_k\{I_k\,dS_k+(1-I_k)dF\})/D_k$ into $dL_\Delta$ gives
\begin{equation}\label{eq:adjoint_fields}
\begin{aligned}
dL_\Delta &= \bm{R}_0^\top d\mathbf M+\bm{R}_1^\top d\mathbf N+\rho_F\,dF,\\
\bm{R}_0 &= \bm{g}\odot \bm{g}-\bm{K}^\top(\bm{\psi}\odot \bm{g}\odot \bm{I}),\qquad
\bm{R}_1 = \mathbf 1-2\bm{g}+\bm{K}^\top\bm{\psi},\\
\rho_F &= -\sum_k\psi_k g_k(1-I_k).
\end{aligned}
\end{equation}
Two further FFT convolutions produce the adjoint fields $\bm{R}_0$ and $\bm{R}_1$, while nodes with $S_k<F$ contribute through $\rho_F$.

The adjoint of convolution with a grid vector $\bm{Q}$ is the correlation $\mathcal C_{\bm{Q}}(\bm{R})[k]=\sum_l Q[l]R[k+l]$. Because each group-2 subject pairs with group-1 subjects having smaller responses, its contribution from $\bm{R}_1$ uses the same prefix \eqref{eq:prefix_sums} as the forward scan. Symmetrically, each group-1 subject pairs only with group-2 subjects having larger responses, so scanning in decreasing response order produces the suffix sums
\[
\bm{B}_i^{>}=\sum_{j:Y_{2j}>Y_{1i}}\mathsf B_j,\qquad
\bm{V}_i^{>}=\sum_{j:Y_{2j}>Y_{1i}}v_j\mathsf B_j .
\]
Let primes denote differentiation of the interpolation weights with respect to their subject scores, so each local coefficient has derivative $\ell_h'(\xi(x))/\Delta$ within a fixed stencil. Theorem~\ref{thm:1} formalises the exactness and complexity of these forward and adjoint rank scans.

\begin{theorem}[Rank-constrained convolution]\label{thm:1}
Fix $\Delta,c,F>0$ and nonnegative subject weights with $W>0$. The total convolution \eqref{eq:M_conv} and prefix scan \eqref{eq:N_scan} yield exactly the grid masses obtained by summing the tensor contributions $\mathsf A_i*\mathsf B_j$ over all labelled pairs, with total masses $1$ and $\sum_{\mathcal P}w_{ij}H_{ij}$, respectively. Away from stencil changes and equalities $S_k=F$, the score derivatives $d_{a,i}=\partial_{a_i}L_\Delta$ and $d_{b,j}=\partial_{b_j}L_\Delta$ satisfy
\begin{equation}\label{eq:score_derivs}
\begin{aligned}
W d_{a,i}
&=\left\langle\mathsf A'_i,
\mathcal C_{\bm{V}_0+u_i\bm{B}_0}(\bm{R}_0)+
\mathcal C_{\bm{V}_i^{>}+u_i \bm{B}_i^{>}}(\bm{R}_1)\right\rangle,\\
W d_{b,j}
&=\left\langle\mathsf B'_j,
\mathcal C_{\bm{U}+v_j \bm{A}}(\bm{R}_0)+
\mathcal C_{\bm{U}_j^{<}+v_j \bm{A}_j^{<}}(\bm{R}_1)\right\rangle .
\end{aligned}
\end{equation}
Let $G_1$ and $G_2$ be the lengths of the two contiguous subject grids, and set $G=G_1+G_2-1$. Define $C_{\rm scan}$ as the total length of the minimal grid intervals covering each nonempty prefix and suffix stencil union. After sorting, one evaluation of \eqref{eq:grid_loss} and its gradient with respect to $\bm{\gamma}$ takes
\begin{equation}\label{eq:thm1_cost}
O\!\left(q^2+n(d+q)+qC_{\rm scan}+G_1G_2+G\log(2G)\right)
\end{equation}
operations and $O(nq+G)$ working storage, exclusive of the input and gradient output. \proofptr{proof:thm1}{Supplementary Section~S1.1}
\end{theorem}

In \eqref{eq:score_derivs}, the unrestricted $\bm{R}_0$ terms evaluate four shared correlations by linearity, whereas each restricted $\bm{R}_1$ term accesses only the $q$ correlation entries paired with $\mathsf A'_i$ or $\mathsf B'_j$. Consequently, the scan cost is governed by the occupied interval sum $C_{\rm scan}$ and can avoid scaling with the full pair count $P$.

\begin{remark}\label{rem:pair_bypass}
Existing fast kernel-summation methods---including binned FFT convolution \citep{Wand1994,Gramacki2017}, nonuniform FFTs with analytic derivatives \citep{Wagner2025,Doumeche2025}, and quintic-spline grid approximations---operate on the $P=n_1n_2$ pair scores $\tau_{ij}(\bm{\eta})$ after they are formed, so each parameter update must re-evaluate and re-spread $O(P)$ coordinates. By combining additive subject scores, additive perturbation weights, and response-rank scans in \eqref{eq:M_conv}--\eqref{eq:score_derivs}, Theorem~\ref{thm:1} shifts grid deposition and differentiation to the $n_1+n_2$ subjects and evaluates the objective and gradient without constructing training pairs.
\end{remark}

We now express the score and floor derivatives in the free parameter $\bm{\eta}$. Let $\bm{E}\in\mathbb R^{d\times(d-1)}$ contain the last $d-1$ columns of the identity matrix, so $\bm{\beta}=\bm{e}_1+\bm{E}\bm{\eta}$. Differentiating the scale $s(\bm{\eta})$ and the standardised vector $\bm{\gamma}(\bm{\eta})$ gives
\begin{equation}\label{eq:scale_jac}
\bm{d}_s=\nabla_{\bm{\eta}} s=\bm{E}^\top \bm{C}\bm{\beta}/s,\qquad
\bm{J}=\frac{\partial\bm{\gamma}}{\partial\bm{\eta}^\top}
=\frac{\bm{E}}{s}-\frac{\bm{\beta} \bm{d}_s^\top}{s^2}.
\end{equation}
Theorem~\ref{thm:2} links the standardised grid criterion back to the physical SLS problem and supplies the exact smooth-region parameter gradient.

\begin{theorem}\label{thm:2}
For $\bm{\eta}\in\mathcal U$, the standardised kernel ratio \eqref{eq:std_ratio} equals the physical-scale ratio \eqref{eq:nw_ratio} at every query, with $\bm{\gamma}^\top \bm{C}\bm{\gamma}=1$, $\gamma_1>0$, and $F=\sqrt{2\pi}\,cs\omega$. The positive chart has inverse $\bm{\beta}=\bm{\gamma}/\gamma_1$. For each fixed set of weights, the two representations give the same exact SLS criterion \eqref{eq:sls_obj} and the same three estimates \eqref{eq:three_est} or \eqref{eq:perturbed_est} at corresponding fitted parameters. For fixed $q,r$, let $\widetilde L(\bm{\eta})=L_\Delta(\bm{\gamma}(\bm{\eta}),F(\bm{\eta}))$. On each smooth region of Theorem~\ref{thm:1},
\begin{equation}\label{eq:grad_eta}
\nabla_{\bm{\eta}}\widetilde L
=\bm{J}^\top
\begin{pmatrix}\bm{X}_1^\top \bm{d}_a\\ \bm{X}_2^\top \bm{d}_b\end{pmatrix}
+\sqrt{2\pi}\,c\omega\,\rho_F \bm{d}_s ,
\end{equation}
where $\bm{X}_k$ has the labelled covariate vectors of group $k$ as rows, $\bm{d}_a=(d_{a,i})_{i\in L_1}$, and $\bm{d}_b=(d_{b,j})_{j\in L_2}$. \proofptr{proof:thm2}{Supplementary Section~S1.2}
\end{theorem}

In \eqref{eq:grad_eta}, the first term moves the kernel centres and evaluation points jointly through the subject score vectors $\bm{d}_a$ and $\bm{d}_b$, while the second term captures the motion of the density threshold $F(\bm{\eta})$ through the scalar sensitivity $\rho_F$. In physical coordinates, the grid spacing is $s\Delta=h/r$. At a boundary switch, the implementation retains the stencil selected by the floor function and evaluates the threshold branch when $S_k=F$.

\begin{remark}\label{rem:linked_bw}
Under a fixed bandwidth, the denominator derivative vanishes wherever the denominator is capped at $\omega$. Under the linked bandwidth \eqref{eq:linked_bw}, changing $\bm{\eta}$ rescales the standardised floor $F(\bm{\eta})=\sqrt{2\pi}\,c\omega s(\bm{\eta})$, introducing the scalar correction $\sqrt{2\pi}\,c\omega\,\rho_F\bm{d}_s$ in \eqref{eq:grad_eta} even on floor-active nodes. Capturing this term analytically avoids numerical finite-differencing while preserving exact consistency with the linked-bandwidth SLS objective \eqref{eq:sls_obj}.
\end{remark}

\subsection{Fast estimation and inference}

The three estimators in \eqref{eq:three_est} and \eqref{eq:perturbed_est} require averages of fitted probabilities across four subject pools. We reuse the grid construction for prediction, with the labelled subjects supplying the kernel sums and all $M$ subjects supplying the prediction locations. We extend the grid to cover both labelled and unlabelled scores, retaining spacing $\Delta$ and setting the pair grid origin to the sum of the two subject grid origins.

For index sets $I_1\subseteq A_1$ and $I_2\subseteq A_2$, define the unnormalised prediction measure
\[
\bm{Q}_{I_1I_2}=
\left(\sum_{i\in I_1}u_i\mathsf A_i\right)*
\left(\sum_{j\in I_2}\mathsf B_j\right)
+
\left(\sum_{i\in I_1}\mathsf A_i\right)*
\left(\sum_{j\in I_2}v_j\mathsf B_j\right).
\]
The initial predicted value for a pair is $\widetilde m_{ij}=\langle\mathsf A_i*\mathsf B_j,\bm{g}\rangle$. Interchanging the sum over pairs with the grid inner product gives
\begin{equation}\label{eq:pred_inner}
\sum_{i\in I_1,j\in I_2}\zeta_{ij}\widetilde m_{ij}
=\bm{Q}_{I_1I_2}^\top \bm{g} .
\end{equation}
Three inner products therefore supply the prediction totals for the full, labelled, and unlabelled blocks, while the observed comparison total on the labelled block is $W\mathbf 1^\top\mathbf N$.

Near a crossing of the density floor, the ratio $T/\max(S,F)$ can exhibit a kink even when the two kernel sums vary smoothly. For pairs whose stencils meet such a region, we interpolate the two smooth sums separately and apply the floor at the query. Let $\mathcal K$ contain the pairs whose stencils meet a node close to $F$ or an edge across which $\mathbf 1\{S_k>F\}$ changes. Let $\mathcal I_e$ denote local Lagrange interpolation on $q_e\ge q$ consecutive nodes, shifted inwards at grid endpoints. For each affected pair we add the weighted correction
\begin{equation}\label{eq:readout_corr}
\delta_{ij}=\zeta_{ij}
\left\{
\frac{(\mathcal I_e T)(\tau_{ij})}
{\max\{(\mathcal I_e S)(\tau_{ij}),F\}}
-\widetilde m_{ij}
\right\}
\end{equation}
to every block containing that pair, yielding the corrected average
\begin{equation}\label{eq:corr_avg}
\langle\zeta\widehat m\rangle_{I_1I_2}
\ \approx\
\frac{\bm{Q}_{I_1I_2}^\top \bm{g}+
\sum_{(i,j)\in\mathcal K\cap(I_1\times I_2)}\delta_{ij}}
{|I_1|\,|I_2|},
\end{equation}
with corresponding average weight $\mathbf 1^\top \bm{Q}_{I_1I_2}/(|I_1|\,|I_2|)$.

Grid resolution is selected adaptively for each fit. At a candidate solution, we hold $\bm{\eta}$ fixed and compare the loss, gradient, and three estimates at resolutions $r$ and $2r$ to check sensitivity to refinement (the exact error relative to $L_w$ is analysed in Section~4). Supplementary Sections~S2.1 and~S2.2 detail the binary-search correction procedure, tolerances, and spectral safeguard. Algorithm~\ref{alg:rcglb} summarises the complete estimation and perturbation procedure.

\begin{algorithm}[htbp]
\caption{Rank-constrained grid estimation with linked bandwidth (RCG-LB)}\label{alg:rcglb}
\begin{algorithmic}[1]
\small
\Require Labelled data $\{(\bm X_{ki},Y_{ki})\}_{i\in L_k}$, unlabelled covariates $\{\bm X_{ki}\}_{i\in U_k}$ ($k=1,2$), stencil orders $(q,q_e)=(8,12)$, floor $\omega=10^{-5}$, resolution schedule $\mathcal R=\{8,16,32,64,128\}$, replicates $B$.
\Ensure Point estimates $\widehat{\bm\Theta}^{(0)}$, perturbation replicates $\{\widehat{\bm\Theta}^{(b)}\}_{b=1}^B$, standard errors, and 95\% Wald intervals.
\State Sort labelled responses $Y_1, Y_2$ to fix strict comparison cutoffs; compute scatter matrices $\bm Q_1, \bm Q_2$ in \eqref{eq:Qk_scatter} and block covariance $\bm C$ in \eqref{eq:C_block}.
\For{$b = 0, 1, \ldots, B$}
  \State Set $(u_i, v_j) \equiv (1,1)$ if $b=0$, or draw $u_i,v_j \stackrel{\text{i.i.d.}}{\sim} \mathrm{Gamma}(1/4,1/4)$ if $b>0$; compute $W$ and $\bm\eta_{\mathrm{init}}$ via subject-sum WLS (or blockwise QR if ill-conditioned).
  \State Set $\mathrm{accepted} \gets \mathrm{false}$ and $\bm\eta_{\mathrm{cur}} \gets \bm\eta_{\mathrm{init}}$.
  \For{$r \in \mathcal R$}
    \State Minimise $\widetilde L(\bm\eta)$ in \eqref{eq:grid_loss} by BFGS from $\bm\eta_{\mathrm{cur}}$; at each iterate evaluate:
    \Statex \hspace{2.2em}(i) subject scores $a_i,b_j$ and stencils $\mathsf A_i,\mathsf B_j$ via \eqref{eq:std_index}--\eqref{eq:lagrange_stencil};
    \Statex \hspace{2.2em}(ii) forward masses $\mathbf M, \mathbf N$ via \eqref{eq:M_conv}--\eqref{eq:N_scan} and FFT ratio $\bm g$ via \eqref{eq:grid_eval};
    \Statex \hspace{2.2em}(iii) adjoint fields $\bm R_0, \bm R_1, \rho_F$ in \eqref{eq:adjoint_fields} and gradient $\nabla_{\bm\eta}\widetilde L$ via \eqref{eq:score_derivs}--\eqref{eq:grad_eta}.
    \State Evaluate corrected readout $\widehat{\bm\Theta}_\Delta$ via \eqref{eq:pred_inner}--\eqref{eq:corr_avg} at resolutions $r$ and $2r$ (holding $\bm\eta$ fixed).
    \If{two-grid differences and $\|\nabla_{\bm\eta}\widetilde L\|_\infty$ satisfy tolerances (Section~S2.2)}
      \State $\widehat{\bm\Theta}^{(b)} \gets \widehat{\bm\Theta}_\Delta$; $\mathrm{accepted} \gets \mathrm{true}$; \textbf{break}
    \EndIf
  \EndFor
  \If{\textbf{not} $\mathrm{accepted}$}
    \State Restart from $\bm\eta_{\mathrm{init}}$ using FINUFFT, verify endpoint against direct Gaussian sums, and flag if unresolved.
  \EndIf
\EndFor
\State Compute $\widehat{\mathrm{SE}}_\ell$ and 95\% Wald intervals from $\{\widehat{\bm\Theta}^{(b)}\}_{b=0}^B$ via \eqref{eq:se_wald}.
\end{algorithmic}
\end{algorithm}

The scan cost depends on the spread of the standardised scores. If their ranges in the two labelled groups are $D_1^{\rm span}$ and $D_2^{\rm span}$, then $G_k\le\lceil D_k^{\rm span}/\Delta\rceil+q+1$ and $C_{\rm scan}\le n_2G_1+n_1G_2$. For bounded ranges and fixed $d,q$, Theorem~\ref{thm:1} gives
\begin{equation}\label{eq:scan_rate}
O\!\left(n+n^{4/3}r+n^{2/3}r^2+
(1+n^{1/3}r)\log(2+n^{1/3}r)\right)
\end{equation}
operations per training evaluation. Fixed resolution gives $O(n^{4/3})$ time and $O(n)$ space including the labelled inputs, and the time remains subquadratic whenever $r=o(n^{2/3})$. The $G_1G_2$ term in \eqref{eq:thm1_cost} reflects direct convolution of subject totals and direct correlation in the adjoint, while Gaussian grid sums use FFTs.

Prediction uses grids spanning all $M$ subjects, and the threshold correction \eqref{eq:readout_corr} adds work proportional to the number of selected pairs $K_c=|\mathcal K|\le M_1M_2$, accumulated on the fly (\suppref{sec:s2.1}{Supplementary Section~S2.1}). Response sorting and scatter-matrix construction are performed once at costs $O(n\log(2n))$ and $O(nd^2)$, respectively. For each of the $B+1$ fits, weighted least-squares initialisation forms the normal equations from subject sums and response cutoffs in $O(nd^2+d^3)$ time, falling back to blockwise QR only when ill-conditioned. For sequential fits, the grid solver stores subject data, stencils, grid arrays, the BFGS matrix, and output triplets in $O(Md+Mq+G_{\rm all}+d^2+B)$ space, where $G_{\rm all}$ is the largest combined grid length used. The spectral safeguard in lines~12--14 of Algorithm~\ref{alg:rcglb} forms explicit pairs and incurs a direct endpoint check when triggered. Section~5 reports point fitting and complete inference separately.

\section{Theoretical Properties}

Grid interpolation affects both the kernel sources and the evaluation of squared residuals. In Section~4.1 we state the regularity conditions and control both effects uniformly at a common index direction. In Section~4.2 we allow the exact and grid criteria to select different directions and track the resulting displacement through the Gamma perturbation distribution.

\subsection{Uniform approximation error}

Fix the data and a set of subject weights as in Section~2.3. For $p=(i,j)$ write $Q_p=\mathsf A_i*\mathsf B_j$ and $\tau_p=a_i+b_j$. For $\nu_p=1$ or $H_p$, define the exact and grid-smoothed source fields
\begin{equation}\label{eq:fields_UV}
U_\nu(x)=\sum_{p\in\mathcal P}w_p\nu_p k_c(x-\tau_p),\qquad
U_{\nu,\Delta}(x)=\sum_{p\in\mathcal P}w_p\nu_p
\langle Q_p,k_c(x-\cdot)\rangle .
\end{equation}
Write $(S,T)=(U_1,U_H)$ and $(S_\Delta,T_\Delta)=(U_{1,\Delta},U_{H,\Delta})$, whose values at grid nodes yield the vectors $\bm{S}$ and $\bm{T}$ in \eqref{eq:grid_eval}. With $F=\sqrt{2\pi}\,c\omega s(\bm{\eta})$, put $g=T/\max(S,F)$ and $g_\Delta=T_\Delta/\max(S_\Delta,F)$. In these coordinates the exact linked-bandwidth criterion \eqref{eq:sls_obj} and its grid approximation \eqref{eq:grid_loss} read
\begin{equation}\label{eq:Lex_Ltilde}
L_{\rm ex}(\bm{\eta})=\sum_p w_p\{H_p-g(\tau_p)\}^2,\qquad
\widetilde L(\bm{\eta})=\sum_p w_p\langle Q_p,(H_p-g_\Delta)^2\rangle .
\end{equation}

We begin with the deterministic regularity conditions on the parameter region and local empirical mass.

\begin{assumption}\label{ass:local_mass}
Fix $q\ge 2$, $0<c\le 1$, $r\ge 1$, and $\Delta=c/r$. On a parameter set $\mathcal E\subset\mathcal U$, the labelled covariate norms, $\|\bm{\beta}\|$, and $\|\bm{C}\|_{\rm op}$ are uniformly bounded, $s(\bm{\eta})\ge s_0>0$, and $\omega>0$ is fixed. Moreover, for a fixed constant $K_0>0$,
\begin{equation}\label{eq:local_mass_cond}
\sup_{\bm{\eta}\in\mathcal E,\,x\in\mathbb R}
\sum_p w_p\exp\!\left\{-\frac{(x-\tau_p)^2}{8c^2}\right\}
\le K_0 c .
\end{equation}
\end{assumption}

The boundedness conditions in Assumption~\ref{ass:local_mass} ensure that the scale reparameterisation $\bm{\gamma}(\bm{\eta})=\bm{\beta}/s(\bm{\eta})$ stays non-degenerate across $\mathcal E$ (we relax bounded covariates to sub-Gaussian covariates below). Condition \eqref{eq:local_mass_cond} prevents empirical pair weight from concentrating excessively within a single bandwidth, which keeps derivatives of the kernel sums well-scaled.

The approximation error has two sources: interpolation on smooth regions and the contribution of stencils that cross the density floor. The density floor introduces a slope change wherever $S=F$, so a stencil near such a crossing may sample both branches of the ratio. To measure field variation across a stencil, set
\begin{equation}\label{eq:Astar}
A_* = 1+c^{-1}\sup_{\bm{\eta}\in\mathcal E,\,x\in\mathbb R}
\bigl(|S_x|+|T_x|+\|\nabla_{\bm{\eta}} S\|+\|\nabla_{\bm{\eta}} T\|\bigr),
\end{equation}
where parameter derivatives hold $x$ fixed. Define the crossing-strip width and its largest training mass by
\begin{equation}\label{eq:tau_mstar}
\delta_{\rm strip}=C_0(A_*\Delta+r^{-q}),\qquad
m_*=\sup_{\bm{\eta}\in\mathcal E}\sum_p w_p
\mathbf 1\{|S(\tau_p)-F|\le c\delta_{\rm strip}\},
\end{equation}
where $C_0$ is chosen large enough to cover variation across a stencil and the source-field error. For prediction, consider in each block with positive total weight the fraction of pair weight in this strip left uncorrected by \eqref{eq:readout_corr}, and let $m_{\rm miss}(\bm{\eta})$ be the largest such fraction across the full, labelled, and unlabelled blocks. Thus $m_*$ measures all training weight near the floor, whereas $m_{\rm miss}(\bm{\eta})$ measures only the weight left uncorrected during prediction. Theorem~\ref{thm:3} bounds the uniform approximation errors of the fields, objective, directional derivatives, and predicted estimates.

\begin{theorem}\label{thm:3}
Under Assumption~\ref{ass:local_mass}, the following bounds hold uniformly over $\bm{\eta}\in\mathcal E$, query locations $x$, and unit directions $\bm{v}$. Write $D_{\bm{v}}$ for the right directional derivative in $\bm{\eta}$, holding the data, weights, $\bm{C},c,\Delta$ fixed (and holding $x$ fixed for the fields). Constants in $\lesssim$ may depend on the stated bounds and interpolation orders, independently of $n,c,r$, and the weight realisation. For every fixed integer $j\ge 0$, with $U$ ranging over $S,T$,
\begin{equation}\label{eq:thm3_fields}
\sum_U|\partial_x^j(U_\Delta-U)|\lesssim c^{1-j}r^{-q},\qquad
\sum_U|D_{\bm{v}}(U_\Delta-U)|\lesssim r^{-(q-1)},\qquad
|g_\Delta-g|\lesssim r^{-q}.
\end{equation}
For the training criterion \eqref{eq:Lex_Ltilde},
\begin{equation}\label{eq:thm3_loss}
\begin{aligned}
\sup_{\mathcal E}|\widetilde L-L_{\rm ex}|
&\lesssim r^{-q}+A_*\Delta m_*,\\
\sup_{\mathcal E,\,\|\bm{v}\|=1}|D_{\bm{v}}\widetilde L-D_{\bm{v}}L_{\rm ex}|
&\lesssim c^{-1}r^{-(q-1)}+A_*m_* .
\end{aligned}
\end{equation}
At points of common differentiability, the second bound in \eqref{eq:thm3_loss} applies to $\|\nabla_{\bm{\eta}}\widetilde L-\nabla_{\bm{\eta}} L_{\rm ex}\|$; at a stencil or floor transition, it applies to the directional derivatives taken on the corresponding sides. Furthermore, let $\theta_{\ell,\Delta}(\bm{\eta})$ and $\theta_{\ell,{\rm ex}}(\bm{\eta})$ denote the corrected grid and exact versions of the three estimates in \eqref{eq:three_est} or \eqref{eq:perturbed_est} at the same parameter. Suppose the prediction grid covers all query stencils and contains at least $q_e\ge q$ nodes. Mark at least the nodes satisfying $|S_\Delta(k\Delta)-F|\le\rho_{\rm mark} F$ for fixed $\rho_{\rm mark}>0$, together with the endpoints of threshold crossings. Then
\begin{equation}\label{eq:thm3_pred}
\max_{\ell\le 3}|\theta_{\ell,\Delta}(\bm{\eta})-\theta_{\ell,{\rm ex}}(\bm{\eta})|
\lesssim r^{-q}+A_*\Delta m_{\rm miss}(\bm{\eta}),
\end{equation}
and for a sufficiently large constant $C_*$, the condition $C_*(A_*\Delta+r^{-q})\le\rho_{\rm mark}\sqrt{2\pi}\omega s_0$ ensures $m_{\rm miss}(\bm{\eta})=0$ throughout $\mathcal E$. \proofptr{proof:thm3}{Supplementary Section~S1.3}
\end{theorem}

The different rates in \eqref{eq:thm3_loss} and \eqref{eq:thm3_pred} arise near the density floor. Away from the crossing strip, every stencil lies on one smooth branch and polynomial reproduction gives the full interpolation order $r^{-q}$. Inside the strip, squaring the non-smooth ratio before averaging yields a Lipschitz remainder $A_*\Delta m_*$. The prediction readout \eqref{eq:readout_corr} interpolates $S_\Delta$ and $T_\Delta$ separately before applying the floor and recovers $r^{-q}$ accuracy once the marking condition holds.

For unbounded covariates, retain the scale and covariance bounds and put $B_n=1+\max_{k=1,2}\max_{i\in L_k}\|\bm{X}_{ki}\|$. Because the derivative of a projected subject score is bounded by $C B_n$, the field parameter-derivative and loss directional-derivative bounds in \eqref{eq:thm3_fields}--\eqref{eq:thm3_loss} acquire this factor through the chain rule, while spatial derivative and function-value bounds retain their stated orders (Supplementary Section~S1.3).

To verify that \eqref{eq:local_mass_cond} holds and that the crossing-strip mass $m_*$ shrinks rapidly under random sampling, we impose standard distributional regularity on the two-sample projections.

\begin{assumption}\label{ass:sampling_density}
The two groups are independent with i.i.d.\ observations within each group, $n_k\asymp n$, and covariates are bounded or sub-Gaussian in fixed dimension. The standardised directions lie in a deterministic compact set $\mathcal G_0$. Over this set, the independent-pair projections $\bm{Z}^\top\bm{\gamma}$ have densities $f_{\bm{\gamma}}(x)$ that are uniformly bounded and jointly Lipschitz in $(\bm{\gamma},x)$. Weights are either unit weights or i.i.d.\ positive Gamma subject weights with fixed shape and scale independent of the data, $c\downarrow 0$, $nc/\log n\to\infty$, and $c^{-1}$ grows at most polynomially. Furthermore, a compact interval $\mathcal I\subset(0,\infty)$ contains all density levels $\omega s(\bm{\eta})$ with probability tending to one, and for $0<\delta\le\delta_0$,
\begin{equation}\label{eq:anticonc}
\sup_{\bm{\gamma}\in\mathcal G_0,\,a\in\mathcal I}
\Pr\{|f_{\bm{\gamma}}(\bm{Z}^\top\bm{\gamma})-a|\le\delta\}\le C_L\delta .
\end{equation}
\end{assumption}

The joint Lipschitz and anti-concentration conditions in Assumption~\ref{ass:sampling_density} ensure that the projected pair density places little mass near the threshold level $\omega s(\bm{\eta})$, so only a vanishing fraction of pairs falls inside the crossing strip. Under Assumption~\ref{ass:sampling_density}, both Assumption~\ref{ass:local_mass} (with probability tending to one) and the strip-mass rate
\begin{equation}\label{eq:mstar_rate}
m_*=O_p(\delta_{\rm strip}+d_n),\qquad d_n=c+\sqrt{\log n/(nc)},
\end{equation}
hold jointly for any prespecified polynomial number of Gamma perturbations (Supplementary Section~S1.3).

\subsection{Estimator stability and inference equivalence}

The uniform objective bound in Theorem~\ref{thm:3} translates directly into parameter and inferential stability whenever the exact criterion exhibits local quadratic curvature. Index the original fit by $b=0$ and the Gamma refits by $b=1,\ldots,B$, coupling each grid fit to its exact linked-bandwidth counterpart through identical data and subject weights. Let $\mathcal E_b\subseteq\mathcal E$ be a compact convex neighbourhood of the selected branch; this neighbourhood may depend on the data and weights. Write $\widehat{\bm{\eta}}_{\rm ex}^{(b)}$ for a minimiser of $L_{\rm ex}^{(b)}$ on $\mathcal E_b$ and $\widehat{\bm{\eta}}_\Delta^{(b)}\in\mathcal E_b$ for the computed grid fit. Define
\begin{equation}\label{eq:eb_errors}
e_{L,b}=\sup_{\bm{\eta}\in\mathcal E_b}|\widetilde L^{(b)}(\bm{\eta})-L_{\rm ex}^{(b)}(\bm{\eta})|,\qquad
e_{\theta,b}=\sup_{\bm{\eta}\in\mathcal E_b}\max_{\ell\le 3}
|\theta_{\ell,\Delta}^{(b)}(\bm{\eta})-\theta_{\ell,{\rm ex}}^{(b)}(\bm{\eta})|.
\end{equation}
Let $D_b$ be a common Lipschitz constant of the three exact estimates on $\mathcal E_b$, and denote the fitted triplet for method $j\in\{{\rm ex},\Delta\}$ by $\widehat{\bm{\Theta}}_j^{(b)}=(\theta_{\ell,j}^{(b)}(\widehat{\bm{\eta}}_j^{(b)}))_{\ell=1}^3$.

\begin{assumption}\label{ass:quad_growth}
For each fit $b$ and some $\kappa_b>0$, the exact criterion satisfies the local quadratic growth condition
\begin{equation}\label{eq:quad_growth}
L_{\rm ex}^{(b)}(\bm{\eta})-L_{\rm ex}^{(b)}(\widehat{\bm{\eta}}_{\rm ex}^{(b)})
\ge \tfrac12\kappa_b\|\bm{\eta}-\widehat{\bm{\eta}}_{\rm ex}^{(b)}\|^2
\qquad \text{for all }\bm{\eta}\in\mathcal E_b,
\end{equation}
and the computed grid solution achieves excess grid loss at most $\varepsilon_b\ge 0$ relative to $\widehat{\bm{\eta}}_{\rm ex}^{(b)}$:
\begin{equation}\label{eq:opt_tol}
\widetilde L^{(b)}(\widehat{\bm{\eta}}_\Delta^{(b)})
\le\widetilde L^{(b)}(\widehat{\bm{\eta}}_{\rm ex}^{(b)})+\varepsilon_b .
\end{equation}
\end{assumption}

Condition \eqref{eq:quad_growth} gives local quadratic growth within a stationary basin. Condition \eqref{eq:opt_tol} bounds the objective gap of the computed fit in that basin. Under Assumption~\ref{ass:quad_growth}, Theorem~\ref{thm:4} traces the error from the objective to the parameter through local quadratic growth, then to the three estimates via Lipschitz continuity, and finally to the perturbation distribution, standard errors, and interval endpoints under common draws.

\begin{theorem}[Inference equivalence]\label{thm:4}
Under Assumption~\ref{ass:quad_growth}, each fit satisfies
\begin{equation}\label{eq:thm4_det}
\begin{aligned}
\|\widehat{\bm{\eta}}_\Delta^{(b)}-\widehat{\bm{\eta}}_{\rm ex}^{(b)}\|
&\le \delta_b:=\sqrt{(4e_{L,b}+2\varepsilon_b)/\kappa_b},\\
\|\widehat{\bm{\Theta}}_\Delta^{(b)}-\widehat{\bm{\Theta}}_{\rm ex}^{(b)}\|_\infty
&\le E_b:=e_{\theta,b}+D_b \delta_b .
\end{aligned}
\end{equation}
If $\sqrt n E_0=o_p(1)$ and $\sqrt n E_1=o_p(1)$ under the joint law of the sample and one perturbation, the original grid estimates share the first-order limit of their exact counterparts whenever that limit exists. Moreover, with $\mathcal L^*$ denoting the conditional law given the data and $d_{\rm BL}$ the bounded Lipschitz distance,
\begin{equation}\label{eq:thm4_dBL}
d_{\rm BL}\!\left(
\mathcal L^*\{\sqrt n(\widehat{\bm{\Theta}}_\Delta^{(1)}-\widehat{\bm{\Theta}}_\Delta^{(0)})\},
\mathcal L^*\{\sqrt n(\widehat{\bm{\Theta}}_{\rm ex}^{(1)}-\widehat{\bm{\Theta}}_{\rm ex}^{(0)})\}
\right)\xrightarrow{p}0 .
\end{equation}
For fixed or growing $B\ge 2$, put $E_{\max}=\max_{0\le b\le B}E_b$. Using common draws, the empirical standard errors satisfy
\begin{equation}\label{eq:thm4_se}
\max_{\ell\le 3}|\widehat{\rm SE}_{\ell,\Delta}-\widehat{\rm SE}_{\ell,{\rm ex}}|
\le \sqrt{B/(B-1)}\,E_{\max}.
\end{equation}
For Wald and $t$-Wald intervals with a common bounded critical value $z_B$, each endpoint differs by at most $(1+|z_B|\sqrt{B/(B-1)})E_{\max}$. With a common empirical quantile rule based on order statistics or their convex interpolation, the bounds are $E_{\max}$ for percentile intervals and $3E_{\max}$ for basic intervals. Whenever $\sqrt n E_{\max}=o_p(1)$, all these differences are negligible on the $\sqrt n$ scale. \proofptr{proof:thm4}{Supplementary Section~S1.4}
\end{theorem}

In Theorem~\ref{thm:4}, comparing the grid and exact losses at just two points ($\widehat{\bm{\eta}}_\Delta^{(b)}$ and $\widehat{\bm{\eta}}_{\rm ex}^{(b)}$) converts the uniform loss gap $e_{L,b}$ into the parameter displacement $\delta_b$ even when the active set of the density floor shifts inside $\mathcal E_b$.

Combining Theorems~\ref{thm:1}, \ref{thm:3}, and~\ref{thm:4} yields an explicit grid refinement schedule that gives $\sqrt n$ inferential equivalence and sub-quadratic training core cost.

\begin{corollary}\label{cor:4.1}
Assume Assumption~\ref{ass:sampling_density} with fixed-dimensional sub-Gaussian covariates and $M=O(n)$. For $a=0,1$, assume the scalar and vector measures
\[
\mathbb E[H^a\mathbf 1\{\bm{Z}^\top\bm{\gamma}\in dt\}],\qquad
\mathbb E[H^a \bm{Z}\mathbf 1\{\bm{Z}^\top\bm{\gamma}\in dt\}]
\]
have uniformly bounded Lipschitz densities in $t$ over $\mathcal G_0$, taking $H^0=1$. Let $\mathcal E$ be compact and convex with the scale, covariance, and direction bounds of Assumption~\ref{ass:local_mass}. For the original fit and at most polynomially many Gamma draws, suppose Assumption~\ref{ass:quad_growth} holds jointly with probability tending to one, with $\min_b\kappa_b\ge\kappa_0>0$ and $\max_b\varepsilon_b=O_p(n^{-13/12})$. Under the corrected prediction rule of Theorem~\ref{thm:3}, take
\begin{equation}\label{eq:cor41_sched}
q=8,\qquad c=n^{-1/3},\qquad r_n=n^{5/12},\qquad \Delta=n^{-3/4}.
\end{equation}
Then
\begin{equation}\label{eq:cor41_rates}
\begin{aligned}
\max_b\|\widehat{\bm{\eta}}_\Delta^{(b)}-\widehat{\bm{\eta}}_{\rm ex}^{(b)}\|
&=O_p(n^{-13/24}(\log n)^{3/4}),\\
\max_b\|\widehat{\bm{\Theta}}_\Delta^{(b)}-\widehat{\bm{\Theta}}_{\rm ex}^{(b)}\|_\infty
&=O_p(n^{-13/24}(\log n)^{9/4})=o_p(n^{-1/2}).
\end{aligned}
\end{equation}
The conditional and empirical conclusions of Theorem~\ref{thm:4} follow. Moreover, one evaluation of the training loss and gradient takes $O_p(n^{7/4}\sqrt{\log n})$ time and $O_p(n)$ working space. \proofptr{proof:cor41}{Supplementary Section~S1.4}
\end{corollary}

Under the schedule \eqref{eq:cor41_sched}, we obtain $A_*=O_p(\log n)$ and $m_*=O_p(n^{-1/3}\sqrt{\log n})$, so the loss error is $O_p(n^{-13/12}(\log n)^{3/2})$ while the subject grids have length $O_p(n^{3/4}\sqrt{\log n})$. Together these rates show that $\sqrt n$ inferential equivalence and sub-quadratic training cost are compatible. Corollary~\ref{cor:4.1} provides a sufficient refinement schedule, whereas Algorithm~\ref{alg:rcglb} selects $r$ adaptively for each fit; asymptotic normality and Gamma validity transfer whenever established for the specified exact linked-bandwidth estimator.

\begin{remark}\label{rem:grid_theory}
Existing grid-approximation theory for kernel smoothing and distributed estimation \citep{Wand1994,Gao2025} typically analyses smooth fixed-bandwidth objectives evaluated on explicit observations. Corollary~\ref{cor:4.1} extends uniform approximation and $\sqrt n$ perturbation equivalence to a non-smooth density-floored ratio, a direction-linked bandwidth, and $B$ shared-subject Gamma refits simultaneously, while keeping working storage linear in $n$.
\end{remark}

\section{Numerical Studies}

We first examine agreement with direct Gaussian summation, then measure fitting time and memory as the sample size grows. The final study assesses coverage and precision of the perturbation intervals.

\subsection{Simulation design and numerical accuracy}

We use two designs adapted from \citet[Section 5.1]{Tan2025}, retaining their scenario labels S1 and S3. In S1, response means are linear in correlated Gaussian covariates, giving a comparison probability of $0.5$ by symmetry. In S3, each mean includes an exponential term and the covariates in group~2 have twice the standard deviation of those in group~1, yielding a comparison probability of approximately $0.648505$ (\suppref{sec:s3.1}{Supplementary Section~S3.1} gives the exact generating equations). To report balanced designs compactly, we write $m=n_1=n_2$ and $u=N_1=N_2$ for the per-group sample sizes, so the bandwidth in \eqref{eq:linked_bw} uses $n=2m$.

We compared five implementations of the linked-bandwidth criterion: direct Gaussian summation (the numerical reference), two spectral methods evaluating the same Gaussian expansion via FINUFFT or quintic-spline interpolation, an explicit pair grid interpolating the summed pair scores, and RCG-LB. The two grid methods use different representations of the same pairwise index, which allows us to assess the cost of explicit pair construction. For each design, we generated two independent data sets at $m=u\in\{50,120,240\}$, holding the observations, weighted least-squares initialisation, and subject weights fixed across all five solvers. At $m\in\{50,120\}$ we also ran $B=12$ matched perturbation refits to assess numerical agreement in standard errors and interval endpoints; Section~5.3 examines longer perturbation sequences for coverage.

Table~\ref{tab:1} shows close agreement across all methods. For RCG-LB, the largest discrepancy from direct summation was $1.08\times 10^{-10}$ for point estimates, $1.31\times 10^{-8}$ across all original and perturbed fits, and $2.29\times 10^{-9}$ for Wald interval endpoints. A separate fixed-parameter check across the ten RCG-LB data sets gave a maximum absolute gradient discrepancy of $3.85\times 10^{-8}$.

\begin{table}[!htb]
\centering
\caption{Maximum absolute discrepancies from direct Gaussian summation ($\times 10^{-9}$).}
\label{tab:1}
\footnotesize
\setlength{\tabcolsep}{5.5pt}
\begin{tabular}{lcccccc}
\toprule
Method & Point est. & All fits & SE & CI endpt. & Loss & Gradient \\
\midrule
FINUFFT & 0.0005 & 0.0010 & 0.0001 & 0.0005 & $<$0.0001 & $<$0.0001 \\
Quintic spline & 0.0004 & 0.0060 & 0.0008 & 0.0015 & 0.0014 & 0.0068 \\
Pair grid & 0.252 & 10.8 & 1.28 & 2.50 & 0.158 & 80.9 \\
RCG-LB & 0.108 & 13.1 & 1.17 & 2.29 & 0.693 & 38.5 \\
\bottomrule
\end{tabular}
\par\vspace{4pt}\noindent\parbox{\textwidth}{\footnotesize\textit{Note:} All values are scaled by $10^{9}$ (e.g., $0.108$ represents $1.08\times 10^{-10}$). Columns 2--5 report maxima over all three estimators after separate optimisation (12 data sets for point estimates; 8 perturbed data sets for all fits, SE, and Wald endpoints). Loss and Gradient report fixed-parameter maxima across the eight $m\in\{50,120\}$ data sets.}
\end{table}

Changing the starting value had a much larger effect on two data sets than changing the numerical solver. In the second sample at $m=50$, the range across three starting values reached $0.0123$ in S1 and $0.0141$ in S3, and direct summation reproduced those same ranges to four decimal places. On the remaining ten data sets, the RCG-LB range across starts stayed below $4.5\times 10^{-9}$. This contrast between solver agreement and branch selection motivates the common-neighbourhood condition in Theorem~\ref{thm:4}.

\subsection{Computational efficiency}

\begin{figure}[!htb]
\centering
\includegraphics[width=0.88\textwidth]{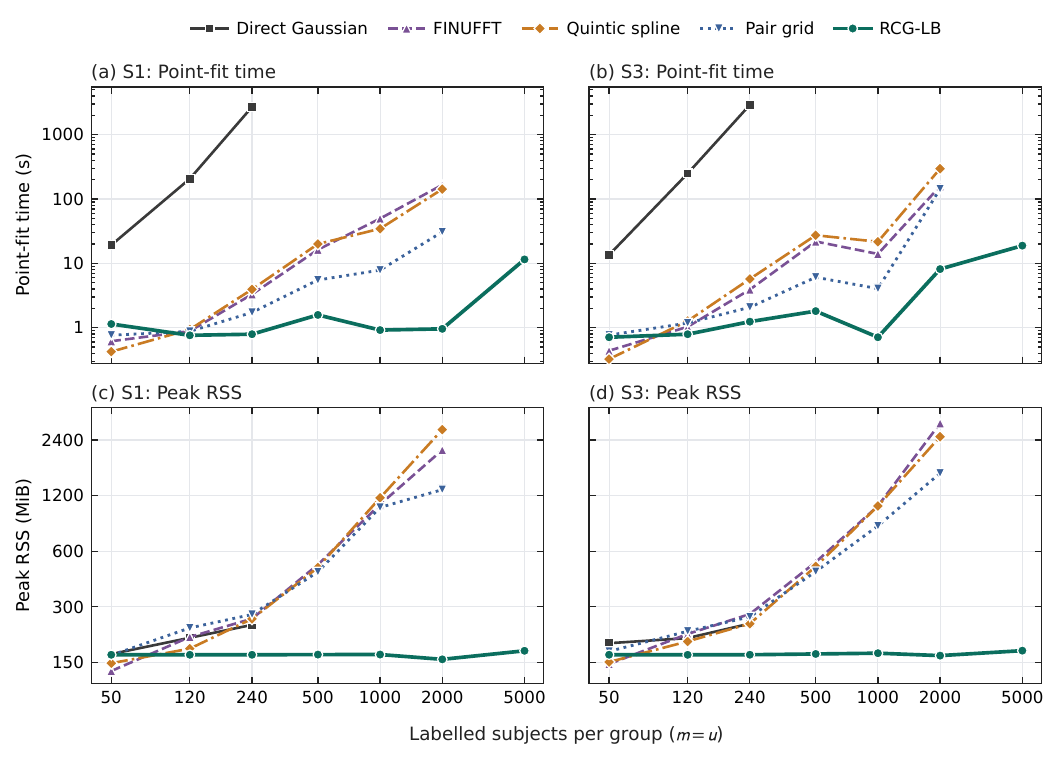}
\caption{Point-fit time (a, b) and peak resident set size (c, d) for $m=u$ on logarithmic scales. Curves show medians over three runs (single run for direct summation at $m=240$); only RCG-LB was run at $m=5{,}000$.}
\label{fig:2}
\end{figure}

We timed the five implementations on an Apple Silicon Mac (arm64, 10 logical CPUs, 16 GiB RAM), restricting each process to a single numerical thread while allowing up to ten independent tasks concurrently. Within each sample size, data and timing repetitions were identical across methods. Figure~\ref{fig:2} plots median point-fit times and peak resident set size (RSS), while Table~\ref{tab:2} reports runtimes, speedups, and peak memory across competing solvers. Point-fit time includes data preparation and estimation for the nominal fit, cumulative pipeline time accumulates these costs over the nominal fit and all $B$ perturbation refits, and wall-clock time additionally includes process overhead (\suppref{sec:s2.3}{Supplementary Section~S2.3}).

\begin{table}[htb]
\centering
\caption{Median runtime (s), speedup, and peak memory across competing solvers.}
\label{tab:2}
\footnotesize
\setlength{\tabcolsep}{3.6pt}
\begin{tabular}{lccccccccc}
\toprule
Design & $m$ & $B$ & Direct & FINUFFT & Spline & Pair grid & RCG-LB & Speedup & RSS (P/R) \\
\midrule
S1 & 50 & 12 & 143.58 & 10.22 & 4.98 & 2.07 & 2.04 & 1.02 & 164/165 \\
S1 & 120 & 12 & 2589.70 & 12.58 & 15.00 & 4.15 & 2.26 & 1.83 & 231/165 \\
S1 & 240 & 3 & --- & 13.68 & 16.40 & 4.07 & 1.53 & 2.66 & 273/165 \\
S1 & 500 & 3 & --- & 74.21 & 82.81 & 18.35 & 3.22 & 5.70 & 463/165 \\
S1 & 1000 & 0 & --- & 49.64 & 34.50 & 7.84 & 0.92 & 8.55 & 1035/165 \\
S1 & 2000 & 0 & --- & 165.63 & 142.22 & 30.83 & 0.96 & 32.16 & 1292/156 \\
S1 & 5000 & 0 & --- & --- & --- & --- & 11.50 & --- & ---/173 \\
\midrule
S3 & 50 & 12 & 107.38 & 5.13 & 4.91 & 1.98 & 2.07 & 0.96 & 172/165 \\
S3 & 120 & 12 & 2695.73 & 15.06 & 18.97 & 4.99 & 2.64 & 1.89 & 221/165 \\
S3 & 240 & 3 & --- & 16.44 & 27.24 & 5.43 & 2.44 & 2.22 & 265/165 \\
S3 & 500 & 3 & --- & 87.21 & 109.61 & 20.96 & 6.13 & 3.42 & 465/167 \\
S3 & 1000 & 0 & --- & 13.98 & 21.65 & 4.04 & 0.71 & 5.69 & 822/168 \\
S3 & 2000 & 0 & --- & 157.75 & 296.04 & 143.16 & 8.14 & 17.59 & 1585/163 \\
S3 & 5000 & 0 & --- & --- & --- & --- & 18.84 & --- & ---/174 \\
\bottomrule
\end{tabular}
\par\vspace{4pt}\noindent\parbox{\textwidth}{\footnotesize\textit{Note:} Entries report cumulative pipeline time (for $B>0$, one nominal fit plus $B$ Gamma refits) or point-fit time ($B=0$). Speedup divides Pair-grid time by RCG-LB time. RSS (P/R) compares median peak resident memory (MiB) of Pair grid versus RCG-LB; dashes denote unmeasured workloads.}
\end{table}

At $m=50$, quintic splines gave the fastest point fit, and both grid methods completed the 12-refit sequence in about two seconds. As $m$ increases, the cost of forming the explicit pair grid becomes more apparent. At $m=240$, point fits took $0.79$ and $1.24$ seconds with RCG-LB versus $3.94$ and $5.72$ seconds with splines (and $2{,}693$ and $2{,}899$ seconds with direct summation). By $m=500$, RCG-LB outperformed the explicit pair grid by factors of $5.70$ in S1 and $3.42$ in S3 across the three-refit workload, even though nine of the twelve S3 fits triggered adaptive resolution doubling.

At $m=u=2{,}000$ ($4\times 10^6$ labelled pairs), RCG-LB accelerated point fitting by $32.16$-fold in S1 and $17.59$-fold in S3 relative to the explicit pair grid, while cutting peak RSS from $1{,}292.1$ to $155.8$ MiB ($87.9\%$) in S1 and from $1{,}585.4$ to $163.2$ MiB ($89.7\%$) in S3. At $m=5{,}000$ ($2.5\times 10^7$ pairs), RCG-LB fitted the two samples in $11.50$ and $18.84$ seconds using under $174$ MiB of memory (\suppref{sec:s3.2}{Supplementary Section~S3.2} lists all measured workloads).

\subsection{Statistical inference performance}

To assess finite-sample inference, we generated $500$ independent data sets in each of eight $(m,u)$ settings ($4{,}000$ data sets and $900{,}000$ Gamma perturbations in total, using $B=300$ at $(100,100)$ and $B=200$ elsewhere). All $4{,}000$ data sets produced complete intervals. Across all $904{,}000$ original and perturbed fits, $23{,}530$ ($2.60\%$) refined to a higher grid resolution and eight ($0.0009\%$), all in S3, invoked the FINUFFT safeguard.

\begin{table}[htb]
\centering
\caption{Monte Carlo estimation, standard error, and coverage probability (CP) across 500 replications.}
\label{tab:3}
\footnotesize
\renewcommand{\arraystretch}{1.03}
\setlength{\tabcolsep}{4.5pt}
\begin{tabular}{llccccccc}
\toprule
Design & $(m,u)$ & Estimator & Bias $\times 10^3$ & SD & SE & RMSE & Wald CP (\%) & Perc. CP (\%) \\
\midrule
S1 & (100, 100) & $\widehat\theta_1$ & -1.71 & 0.0334 & 0.0315 & 0.0334 & 92.4 & 92.8 \\
   &            & $\widehat\theta_2$ & -1.71 & 0.0331 & 0.0313 & 0.0331 & 92.2 & 93.0 \\
   &            & $\widehat\theta_3$ & -1.73 & 0.0334 & 0.0316 & 0.0334 & 92.2 & 93.0 \\
\addlinespace[2pt]
S1 & (100, 200) & $\widehat\theta_1$ & -0.49 & 0.0253 & 0.0261 & 0.0253 & 94.8 & 94.6 \\
   &            & $\widehat\theta_2$ & -0.51 & 0.0252 & 0.0259 & 0.0251 & 95.0 & 95.0 \\
   &            & $\widehat\theta_3$ & -0.49 & 0.0253 & 0.0261 & 0.0253 & 94.8 & 94.4 \\
\addlinespace[2pt]
S1 & (200, 200) & $\widehat\theta_1$ & -1.46 & 0.0223 & 0.0221 & 0.0223 & 94.8 & 95.2 \\
   &            & $\widehat\theta_2$ & -1.47 & 0.0221 & 0.0220 & 0.0222 & 95.0 & 95.6 \\
   &            & $\widehat\theta_3$ & -1.49 & 0.0223 & 0.0221 & 0.0223 & 95.0 & 95.6 \\
\addlinespace[2pt]
S1 & (200, 400) & $\widehat\theta_1$ & -0.20 & 0.0191 & 0.0183 & 0.0191 & 93.6 & 94.8 \\
   &            & $\widehat\theta_2$ & -0.21 & 0.0190 & 0.0182 & 0.0190 & 93.8 & 95.2 \\
   &            & $\widehat\theta_3$ & -0.21 & 0.0191 & 0.0183 & 0.0191 & 93.8 & 95.2 \\
\midrule
S3 & (100, 100) & $\widehat\theta_1$ &  0.53 & 0.0291 & 0.0302 & 0.0291 & 96.8 & 97.4 \\
   &            & $\widehat\theta_2$ & -0.33 & 0.0290 & 0.0301 & 0.0289 & 97.2 & 97.0 \\
   &            & $\widehat\theta_3$ &  0.51 & 0.0291 & 0.0303 & 0.0291 & 97.0 & 97.4 \\
\addlinespace[2pt]
S3 & (100, 200) & $\widehat\theta_1$ & -0.46 & 0.0280 & 0.0263 & 0.0279 & 91.8 & 92.2 \\
   &            & $\widehat\theta_2$ & -1.00 & 0.0279 & 0.0262 & 0.0279 & 92.4 & 93.2 \\
   &            & $\widehat\theta_3$ & -0.44 & 0.0280 & 0.0263 & 0.0279 & 91.8 & 92.8 \\
\addlinespace[2pt]
S3 & (200, 200) & $\widehat\theta_1$ & -0.64 & 0.0198 & 0.0214 & 0.0198 & 95.8 & 96.6 \\
   &            & $\widehat\theta_2$ & -1.19 & 0.0197 & 0.0213 & 0.0198 & 95.8 & 96.8 \\
   &            & $\widehat\theta_3$ & -0.65 & 0.0198 & 0.0214 & 0.0198 & 96.0 & 97.0 \\
\addlinespace[2pt]
S3 & (200, 400) & $\widehat\theta_1$ & -0.22 & 0.0182 & 0.0185 & 0.0182 & 95.2 & 95.2 \\
   &            & $\widehat\theta_2$ & -0.58 & 0.0181 & 0.0185 & 0.0181 & 94.8 & 95.2 \\
   &            & $\widehat\theta_3$ & -0.21 & 0.0182 & 0.0185 & 0.0181 & 95.2 & 95.2 \\
\bottomrule
\end{tabular}
\par\vspace{4pt}\noindent\parbox{\textwidth}{\footnotesize\textit{Note:} $(m,u)$ gives balanced per-group labelled and unlabelled sizes ($B=300$ perturbations at $(100,100)$ and $B=200$ elsewhere). SD denotes empirical standard deviation, SE denotes mean Gamma perturbation standard error, and Wald CP and Perc.\ CP report nominal 95\% empirical coverage probabilities for the Wald and Weibull percentile intervals.}
\end{table}

\begin{figure}[htb]
\centering
\includegraphics[width=0.88\textwidth]{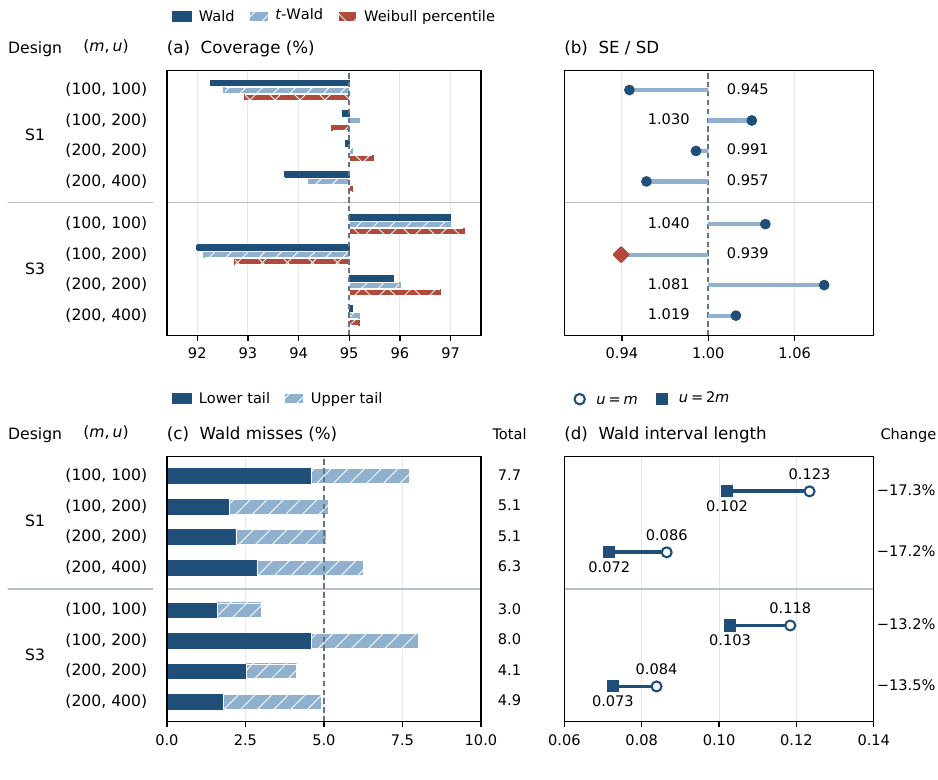}
\caption{Nominal 95\% intervals in S1 and S3, averaged over three estimators and 500 data sets per setting. (a) Coverage relative to 95\%. (b) Ratio of mean perturbation SE to empirical SD. The diamond marks S3 at $(m,u)=(100,200)$. (c) Lower- and upper-tail Wald miss rates. Dashed lines in (a)--(c) mark 95\%, 1 and 5\%, respectively. (d) Mean Wald interval lengths for $u=m$ (open circles) and $u=2m$ (filled squares), with the percentage change at fixed $m$.}
\label{fig:3}
\end{figure}

Within each setting, the three estimators had nearly identical empirical standard deviations and absolute biases below $0.0018$ (Table~\ref{tab:3}). Figure~\ref{fig:3} therefore averages each measure over the three estimators. Across the eight settings, coverage averaged $94.47\%$ for Wald intervals, $94.67\%$ for $t_{B-1}$ intervals and $95.02\%$ for percentile intervals with Weibull plotting positions. The corresponding mean lengths were $0.0951$, $0.0957$ and $0.0968$.

All three interval constructions have lower coverage in S3 at $(m,u)=(100,200)$ (Figure~\ref{fig:3}a). Here the mean perturbation SE was $0.0263$, about $6\%$ below the empirical SD of $0.0280$ (panel~b). Both tails contributed to the shortfall in Wald coverage. The lower and upper tails accounted for $4.6\%$ and $3.4\%$ of the samples, respectively, each exceeding the nominal $2.5\%$ (panel~c).

An independent set of 500 samples yielded Wald coverage of $92.87\%$, close to the original $92.0\%$. Over the combined 1,000 samples, coverage ranged from $92.43\%$ for Wald intervals to $92.70\%$ for percentile intervals, with $t_{B-1}$ intervals at $92.53\%$. The shortfall is consistent with underestimation of sampling variability. In paired checks using identical data and Gamma weights, replacing grid convolution with direct Gaussian summation changed the perturbation SE by at most $4.35\times10^{-10}$ across the three settings examined (\suppref{sec:s3.4}{Supplementary Section~S3.4}).

The gain in precision from additional unlabelled observations was more uniform across sample sizes (Figure~\ref{fig:3}d). Doubling $u$ at fixed $m$ shortened mean Wald intervals in S1 by $17.3\%$ at $m=100$ and $17.2\%$ at $m=200$. In S3 the corresponding reductions were $13.2\%$ and $13.5\%$. At $m=100$ in S3, however, the empirical SD fell only from $0.0291$ to $0.0280$ for $\widehat\theta_1$ (Table~\ref{tab:3}). The larger reduction in interval length at this setting thus partly reflects the change in SE calibration.

\section{Real Data Applications}

We apply RCG-LB to a stratified census-tract survey with unlabelled covariates and a larger article archive grouped by publication day. In both studies, all three estimators target the same strict comparison probability $\theta=\Pr(Y_1<Y_2)$. Table~\ref{tab:4} summarises the fitted estimates, Gamma perturbation standard errors, and 95\% Wald intervals.

\begin{table}[htb]
\centering
\caption{Real-data point estimates, Gamma standard errors, 95\% Wald intervals, and fit times.}
\label{tab:4}
\footnotesize
\setlength{\tabcolsep}{5pt}
\begin{tabular}{lcccccc}
\toprule
Application & Estimator & Estimate & SE & 95\% CI & $B$ & Total fit time \\
\midrule
LAHSA & $\widehat\theta_1$ & 0.631999 & 0.036615 & [0.5602, 0.7038] & 300 & 134.98 s cum. (32.44 s wall) \\
LAHSA & $\widehat\theta_2$ & 0.631019 & 0.036542 & [0.5594, 0.7026] & 300 & 134.98 s cum. (32.44 s wall) \\
LAHSA & $\widehat\theta_3$ & 0.631837 & 0.036637 & [0.5600, 0.7036] & 300 & 134.98 s cum. (32.44 s wall) \\
\midrule
News & $\widehat\theta_1$ & 0.624922 & 0.012870 & [0.5997, 0.6501] & 200 & 11,931.84 s cum. (1,920.88 s proj.) \\
News & $\widehat\theta_2$ & 0.624853 & 0.012798 & [0.5998, 0.6499] & 200 & 11,931.84 s cum. (1,920.88 s proj.) \\
News & $\widehat\theta_3$ & 0.624922 & 0.012874 & [0.5997, 0.6502] & 200 & 11,931.84 s cum. (1,920.88 s proj.) \\
\bottomrule
\end{tabular}
\par\vspace{4pt}\noindent\parbox{\textwidth}{\footnotesize\textit{Note:} LAHSA uses $m=100$, $u=200$, $d_1=d_2=7$ (301 fits; six-process elapsed wall time in parentheses). News uses $m=1{,}000$, $u=1{,}000$, $d_1=d_2=4$ (201 fits; parentheses show the arithmetic projection replacing replicate~183's 10,044.72~s safeguard fit with the 33.76~s cross-check).}
\end{table}

\subsection{Los Angeles homelessness data}

The first application follows the Los Angeles Homeless Services Authority (LAHSA) study of \citet[Section 5.2]{Tan2025}, comparing randomly selected census tracts (group~1) with tracts preselected as likely homelessness hotspots (group~2). The response is the tract-level count of homeless residents, and seven tract covariates record industrial, residential, vacant, and commercial land use, owner occupancy, minority composition, and median household income. From the $265$ randomly selected tracts, $244$ hotspot tracts, and $1{,}545$ unvisited tracts in the source data, we sample $m=100$ labelled and $u=200$ additional unlabelled subjects per group ($n=200$, $N=400$, $M_1=M_2=300$, and $d_1=d_2=7$, giving pair-index dimension $d=14$) and standardise covariates jointly across both groups.

The unvisited tracts were assigned through the survey design, so the labelled and unlabelled pools may have different covariate distributions. This motivates using the application to examine the computational and numerical performance of the linked-bandwidth estimators targeting $\Pr(Y_1<Y_2)$.

\begin{figure}[htb]
\centering
\includegraphics[width=0.88\textwidth]{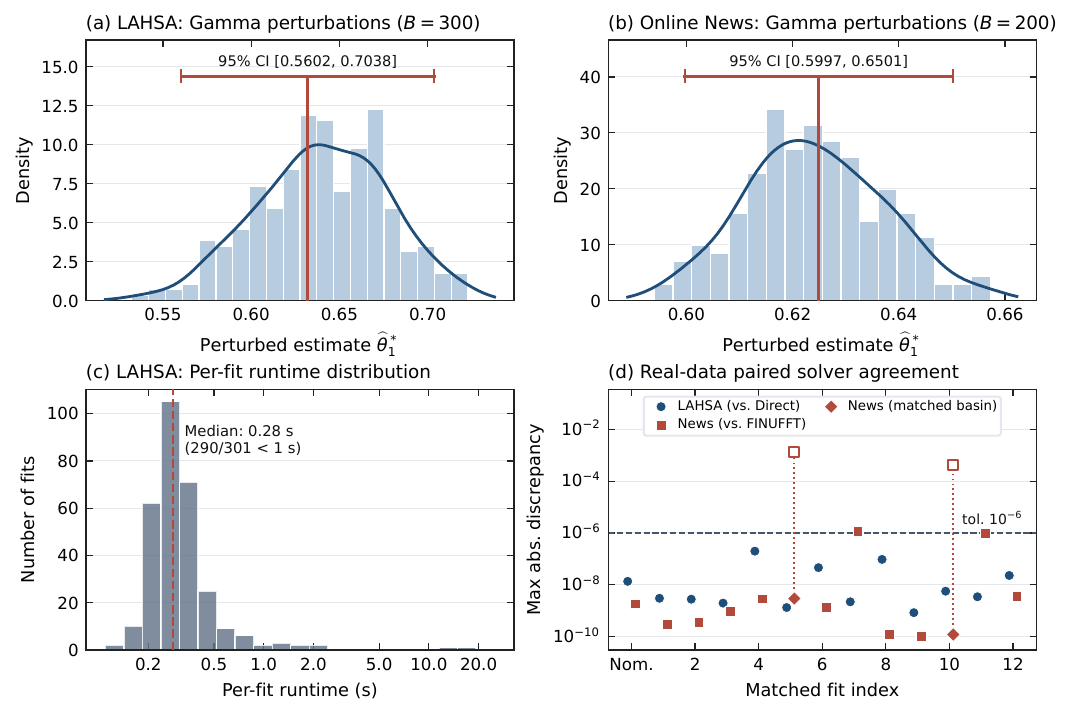}
\caption{Real-data diagnostics for LAHSA and Online News. (a, b) Gamma perturbation histograms and kernel density curves for $\widehat\theta_1^*$ alongside the nominal estimate and 95\% Wald interval. (c) Distribution of per-fit RCG-LB runtimes across the 301 LAHSA fits. (d) Maximum absolute estimate discrepancies across the 13 matched fits relative to direct Gaussian summation (LAHSA) and FINUFFT (News), showing single-start branch differences (open squares) resolved by cross-initialisation within a common basin (filled diamonds).}
\label{fig:4}
\end{figure}

All three estimates in Table~\ref{tab:4} lie near $0.632$, indicating an estimated probability of about $63.2\%$ that a randomly selected tract has a lower homeless count than an independently drawn hotspot tract. Perturbation standard errors are around $0.0366$, with an approximately symmetric Gamma perturbation distribution (Figure~\ref{fig:4}a). Preparation and fitting took $134.98$ seconds in total across the nominal fit and $B=300$ Gamma refits. The elapsed time was $32.44$ seconds with six concurrent processes, and $290$ of the $301$ fits finished in under one second with a median time of $0.28$ seconds (Figure~\ref{fig:4}c). Across the $13$ fits paired with direct Gaussian summation (the nominal fit and the first $12$ perturbations under identical weights), the largest absolute estimate discrepancy was $1.98\times 10^{-7}$ (Figure~\ref{fig:4}d). \suppref{sec:s4.1}{Supplementary Section~S4.1} documents cross-solver numerical agreement on these reference fits.

\ifdefined\jcgsAllowTwoOnLast\setcounter{totalnumber}{2}\fi

\subsection{Online news popularity data}

The Online News Popularity data contain article-level features for $39{,}644$ Mashable stories, with social-media share counts as the response \citep{Fernandes2015}. We compare weekday articles ($Y_1$, $34{,}454$ rows) with weekend articles ($Y_2$, $5{,}190$ rows) using four covariates (title token count, content token count, number of hyperlinks and global subjectivity score). We sample $m=1{,}000$ labelled and $u=1{,}000$ unlabelled articles per group ($n=N=2{,}000$, $M_1=M_2=2{,}000$, $d_1=d_2=4$, $d=8$) and standardise covariates jointly across groups. The target is $\Pr(Y_{\mathrm{weekday}}<Y_{\mathrm{weekend}})$, the probability that a weekday article receives fewer shares than an independently drawn weekend article.

The three estimates in Table~\ref{tab:4} range from $0.624853$ to $0.624922$, a spread below $7\times 10^{-5}$ that is small relative to standard errors near $0.0128$ (Figure~\ref{fig:4}b). Under the non-convex SLS objective, different optimisers reached distinct local minima on two perturbations in the matched 12-replicate FINUFFT comparison. Cross-initialisation within a shared basin restores agreement to $10^{-10}$--$10^{-8}$ (Figure~\ref{fig:4}d and \suppref{sec:s4.2}{Supplementary Section~S4.2}).

The recorded $B=200$ perturbation sequence required $11{,}931.84$ seconds cumulatively. Nearly all of the excess came from replicate~183 ($10{,}044.72$ seconds), which triggered the direct-kernel endpoint check in lines~12--14 of Algorithm~\ref{alg:rcglb}. A separate run of that same replicate using FINUFFT with an $r=256$ RCG-LB cross-check finished in $33.76$ seconds; substituting that cost yields an arithmetic projection of $1{,}920.88$ seconds (\suppref{sec:s4.2}{Supplementary Section~S4.2} gives the full breakdown).

\ifdefined\jcgsAllowTwoOnLast\else\FloatBarrier\fi

\section{Discussion}

RCG-LB provides a subject-level algorithm for semi-supervised two-sample comparison under a single-index semiparametric least-squares objective with a linked bandwidth. Sorting the observed responses within each sample organises the indicator-restricted sums as rank-constrained prefix and suffix accumulations over subject grids. Combining these rank scans with high-order local Lagrange interpolation and reverse-mode adjoint scans yields exact gradients of the discrete grid objective on smooth regions, including the contributions of the data-dependent bandwidth and density floor. When covariate dimension and interpolation order are fixed and grid length grows sub-linearly, a single training evaluation takes sub-quadratic time in the labelled sample size and only linear working space. The resulting computations avoid materialising pairwise design matrices and Jacobians while preserving the four-pool semi-supervised estimators and shared-subject Gamma perturbation inference of \citet{Tan2025}.

The approximation bounds relate grid resolution to the error in the fitted estimates. On dense regular grids inside smooth interiors away from stencil and floor-switching boundaries, uniform approximation errors decay rapidly in the grid resolution ratio. These bounds translate into local parameter and perturbation-distribution stability within a shared stationary basin. The total estimation time includes the training evaluations as well as subject preparation, adaptive resolution refinement, prediction readout, perturbation refits, and any verification checks. The exact numerical reference is the linked-bandwidth Gaussian criterion specified in Section~2, based on \citet{Tan2025}. For the non-convex SLS objective, local numerical equivalence is established within a common stationary basin.

The subject-level decomposition also suggests extensions to settings where pairwise kernels are built from additive subject scores $\bm{X}_{1i}^\top\bm{\beta}_{(1)} + \bm{X}_{2j}^\top\bm{\beta}_{(2)}$ and monotone comparison or rank-ordered indicators. Examples include covariate-adjusted ROC and AUC regression, grouped semi-supervised two-sample functionals \citep{Xu2026}, and weighted two-sample $U$-statistics under perturbation resampling, where rank-constrained grid convolution can bypass quadratic pair storage without altering the statistical estimand.

\section*{Acknowledgments}
This research was supported by the Natural Science Foundation of Xinjiang Uygur Autonomous Region (No.~2025D14015) and the National Natural Science Foundation of China (No.~72571102).

\section*{Competing interests}
The authors declare no competing financial interests or personal relationships that could influence the work reported in this paper.

\section*{Data and Code Availability}
The Los Angeles homeless tract data (\texttt{LAHSA\_author.csv}) originate from the supplementary archive of \citet{Tan2025}, and the Online News Popularity data (\texttt{OnlineNewsPopularity.zip}) are publicly available from the UCI Machine Learning Repository \citep{Fernandes2015}. Python implementations of the RCG-LB solver (\texttt{lb.py}, \texttt{formal\_model.py}), simulation and perturbation drivers (\texttt{p0.py}, \texttt{formal\_run.py}, \texttt{formal\_summary.py}), archived numerical summaries, reconciled \texttt{.npz} result arrays, and figure/table regeneration scripts (\texttt{study5/build.py}, \texttt{study6/build.py}) are documented in \suppref{sec:s2.4}{Supplementary Section~S2.4}.

\bibliography{references}

\clearpage
\appendix
\setcounter{section}{0}
\setcounter{table}{0}
\setcounter{figure}{0}
\setcounter{equation}{0}
\renewcommand{\thesection}{S\arabic{section}}
\renewcommand{\thesubsection}{S\arabic{section}.\arabic{subsection}}
\renewcommand{\thetable}{S\arabic{table}}
\renewcommand{\thefigure}{S\arabic{figure}}
\renewcommand{\theequation}{S\arabic{equation}}
\renewcommand{\theHsection}{SI.\arabic{section}}
\renewcommand{\theHsubsection}{\theHsection.\arabic{subsection}}
\renewcommand{\theHequation}{SI.\arabic{equation}}
\renewcommand{\theHtable}{SI.\arabic{table}}
\renewcommand{\theHfigure}{SI.\arabic{figure}}

\begin{center}
\Large\textbf{Supplementary Materials for ``Fast Semi-Supervised Two-Sample Inference via Rank-Constrained Grid Convolution''}
\end{center}
\medskip

\setlength{\LTleft}{0pt}
\setlength{\LTright}{0pt}
\section{Proofs of theoretical results}

The weighted estimators and parameter transformation below supply the notation for the proofs of Theorems~\ref{thm:1}--\ref{thm:4} and Corollary~\ref{cor:4.1}. Lemmas~\ref{lem:s1.1}--\ref{lem:s1.7} establish the auxiliary bounds.

\subsubsection*{Weighted comparisons and parameter charts}

For each perturbation replicate $b\in\{1,\ldots,B\}$, draw mutually independent subject-level weights $u_i\sim\mathrm{Gamma}(1/4,1/4)$ for $i\in A_1$ and $v_j\sim\mathrm{Gamma}(1/4,1/4)$ for $j\in A_2$ (unit mean and variance four under shape $1/4$ and rate $1/4$). Assign every pair $(i,j)\in A_1\times A_2$ the additive weight $\zeta_{ij}=u_i+v_j$ \citep[Section 4]{Tan2025}. On the labelled product set $\mathcal P=L_1\times L_2$ of cardinality $P=n_1n_2$, summing $\zeta_{ij}$ over $i\in L_1$ and $j\in L_2$ yields the unnormalised mass
\begin{equation}\label{eq:s1_W}
W=\sum_{i\in L_1}\sum_{j\in L_2}(u_i+v_j)=n_2\sum_{i\in L_1}u_i+n_1\sum_{j\in L_2}v_j,
\end{equation}
so the normalised training weights $w_{ij}=\zeta_{ij}/W$ sum to unity over $\mathcal P$. In the nominal fit, $u_i\equiv 1$ and $v_j\equiv 1$ give $\zeta_{ij}\equiv 2$, $W=2P$, and $w_{ij}=1/P$.

To write the perturbed semi-supervised estimators \citep[Equations (12)--(13), (20)]{Tan2025}, recall the four-pool decomposition
\begin{equation}\label{eq:s1_pools}
A_1\times A_2=(L_1\times L_2)\cup(L_1\times U_2)\cup(U_1\times L_2)\cup(U_1\times U_2).
\end{equation}
For any pair array $f_{ij}$ and pool pair $(S_1,S_2)$ with $S_1,S_2\in\{L,U,A\}$, denote the unweighted arithmetic average by $\langle f\rangle_{SS}=(|S_1||S_2|)^{-1}\sum_{i\in S_1}\sum_{j\in S_2}f_{ij}$. Define $V_w=\lambda\langle\zeta\rangle_{LL}+(1-\lambda)\langle\zeta\rangle_{UU}$ with $\lambda=n/M$. Using $\widehat m_{ij}=\widehat g_{\widehat{\bm{\eta}}_w,w}\{t_{ij}(\widehat{\bm{\eta}}_w)\}$ from \eqref{eq:nw_ratio}--\eqref{eq:sls_obj}, the three perturbed estimators are
\begin{equation}\label{eq:s1_pert_est}
\begin{aligned}
\widehat\theta_{1,w}&=\frac{\langle\zeta\widehat m\rangle_{AA}}{\langle\zeta\rangle_{AA}}
=\frac{\sum_{S_1,S_2\in\{L,U\}}|S_1||S_2|\langle\zeta\widehat m\rangle_{S_1S_2}}{\sum_{S_1,S_2\in\{L,U\}}|S_1||S_2|\langle\zeta\rangle_{S_1S_2}},\\
\widehat\theta_{2,w}&=\frac{\lambda\langle\zeta H\rangle_{LL}+(1-\lambda)\langle\zeta\widehat m\rangle_{UU}}{V_w},\\
\widehat\theta_{3,w}&=\frac{\lambda\langle\zeta\widehat m\rangle_{LL}+(1-\lambda)\langle\zeta\widehat m\rangle_{UU}}{V_w}.
\end{aligned}
\end{equation}
Here $\widehat\theta_{1,w}$ averages over all four blocks of \eqref{eq:s1_pools}, whereas $\widehat\theta_{2,w}$ and $\widehat\theta_{3,w}$ combine only the diagonal blocks $L_1\times L_2$ and $U_1\times U_2$ through $\lambda$. Setting $u_i\equiv v_j\equiv 1$ cancels the common factor $2$ and recovers \eqref{eq:three_est}. Standard errors are computed from the $B$ perturbed replicates via the sample standard deviation with denominator $B-1$.

For $k\in\{1,2\}$, let $\bm{X}_{kc}\in\mathbb R^{n_k\times d_k}$ be the labelled covariate matrix centred at the within-group labelled mean over $L_k$. Because $\bm{z}_{ij}=(\bm{X}_{1i}^\top,\bm{X}_{2j}^\top)^\top$ pairs every $i\in L_1$ with every $j\in L_2$, the cross-group block in the centred labelled-pair sample covariance vanishes identically:
\begin{equation}\label{eq:s1_cross_zero}
\sum_{i\in L_1}\sum_{j\in L_2}(\bm{X}_{1i}-\bar{\bm{X}}_{1L})(\bm{X}_{2j}-\bar{\bm{X}}_{2L})^\top
=\left(\sum_{i\in L_1}(\bm{X}_{1i}-\bar{\bm{X}}_{1L})\right)\left(\sum_{j\in L_2}(\bm{X}_{2j}-\bar{\bm{X}}_{2L})\right)^\top=\bm{0}.
\end{equation}
Hence the pair-sample covariance matrix $\bm{C}$ in \eqref{eq:linked_bw} simplifies to the subject-level block-diagonal matrix
\begin{equation}\label{eq:s1_Cblock}
\bm{C}=\frac{1}{P-1}\begin{pmatrix}n_2 \bm{X}_{1c}^\top \bm{X}_{1c}&\bm{0}\\ \bm{0}&n_1 \bm{X}_{2c}^\top \bm{X}_{2c}\end{pmatrix}\in\mathbb R^{d\times d},
\end{equation}
which depends only on the unweighted labelled covariates and remains fixed across the nominal fit and all $B$ Gamma perturbations.

Writing $\bm{\beta}(\bm{\eta})=\bm{e}_1+\bm{E}\bm{\eta}=(1,\bm{\eta}^\top)^\top\in\mathbb R^d$, where $\bm{E}\in\mathbb R^{d\times(d-1)}$ drops the first column of $\bm{I}_d$, the projected sample standard deviation and linked bandwidth on $\mathcal U=\{\bm{\eta}\in\mathbb R^{d-1}:s(\bm{\eta})>0\}$ are
\begin{equation}\label{eq:s1_s_h}
s(\bm{\eta})=\sqrt{\bm{\beta}(\bm{\eta})^\top \bm{C}\bm{\beta}(\bm{\eta})},\qquad h(\bm{\eta})=c\,s(\bm{\eta}),\qquad c=n^{-1/3}.
\end{equation}
Normalising by $s(\bm{\eta})$ defines the scale-free coordinate chart
\begin{equation}\label{eq:s1_chart}
\bm{\gamma}(\bm{\eta})=\frac{\bm{\beta}(\bm{\eta})}{s(\bm{\eta})}\in\mathcal S_+=\{\bm{\gamma}\in\mathbb R^d:\bm{\gamma}^\top \bm{C}\bm{\gamma}=1,\ \gamma_1>0\},
\end{equation}
with inverse chart $\bm{\eta}(\bm{\gamma})=\bm{\gamma}_{2:d}/\gamma_1$ whenever $\gamma_1>0$ (Lemma~\ref{lem:s1.2}). Under this chart, the physical index $t_p(\bm{\eta})=\bm{z}_p^\top\bm{\beta}(\bm{\eta})$ maps to $\tau_p(\bm{\eta})=t_p(\bm{\eta})/s(\bm{\eta})=\bm{z}_p^\top\bm{\gamma}(\bm{\eta})$, and the Gaussian kernel obeys $K_h(t-t_p)=k_c(\tau-\tau_p)/(\sqrt{2\pi}\,h)$, where $k_c(x)=\exp\{-x^2/(2c^2)\}$. Dividing numerator and denominator of \eqref{eq:nw_ratio} by $(\sqrt{2\pi}\,h)^{-1}$ transforms $\omega$ into the parameter-dependent standardised density floor
\begin{equation}\label{eq:s1_floor}
F(\bm{\eta})=\sqrt{2\pi}\,c\,s(\bm{\eta})\,\omega,
\end{equation}
with $\omega=10^{-5}$. This coupled reparameterisation separates the fixed dimensionless kernel width $c$ from the moving floor $F(\bm{\eta})$.

\subsection{Rank scans and their adjoints}\label{sec:s1.1}

\begin{proof}[Proof of Theorem~\ref{thm:1}]\phantomsection\label{proof:thm1}
Expanding the subject weights gives the mass vectors $\mathbf M$ and $\mathbf N$ in \eqref{eq:M_conv} and \eqref{eq:N_scan}. Differentiating \eqref{eq:grid_loss} through \eqref{eq:grid_eval} gives \eqref{eq:score_derivs}. Counting the operations establishes \eqref{eq:thm1_cost}.

Recall that $\mathsf A_i=D_\Delta(a_i)$ and $\mathsf B_j=D_\Delta(b_j)$ are the $q$-point Lagrange stencils \eqref{eq:lagrange_stencil} on $\Delta\mathbb Z$, $W$ is given by \eqref{eq:s1_W}, and $\mathcal C_{\bm{Q}}(\bm{R})[k]=\sum_l Q[l]R[k+l]$. Expanding $(u_i+v_j)(\mathsf A_i*\mathsf B_j)$ by bilinearity and summing over both groups yields $W\mathbf M=\bm{U}*\bm{B}_0+\bm{A}*\bm{V}_0$. Restricting the sum to $Y_{1i}<Y_{2j}$ gives the prefix formula \eqref{eq:N_scan} on summing first over $i$. Reversing the summation order gives
\begin{equation}\label{eq:s1_N_rev}
W\mathbf N=\sum_{i\in L_1}\mathsf A_i*(\bm{V}_i^>+u_i \bm{B}_i^>).
\end{equation}
At equal responses both expressions exclude the pair. Because each stencil has mass one and the mass of a convolution equals the product of the masses, the total masses of $\mathbf M$ and $\mathbf N$ are $1$ and $\sum_{\mathcal P}w_{ij}H_{ij}$, respectively.

At any smooth point where $S_k\ne F$ for all $k$ and no stencil shifts, differentiating $g_k=T_k/\max(S_k,F)$ gives $dg_k=(dT_k-g_k\{I_k\,dS_k+(1-I_k)dF\})/D_k$. Substituting this differential into \eqref{eq:grid_loss} yields $\bm{R}_0,\bm{R}_1,\rho_F$ in \eqref{eq:adjoint_fields}. Holding $F$ fixed, a variation in $a_i$ changes $W\mathbf M$ by $\mathsf A_i'*(\bm{V}_0+u_i \bm{B}_0)\,da_i$ and $W\mathbf N$ by $\mathsf A_i'*(\bm{V}_i^>+u_i \bm{B}_i^>)\,da_i$ via \eqref{eq:s1_N_rev}. Grouping finite sums establishes the adjoint identity
\begin{equation}\label{eq:s1_adj_id}
\langle \bm{R},\bm{P}_0*\bm{Q}\rangle=\sum_k P_0[k]\sum_l Q[l]R[k+l]=\langle \bm{P}_0,\mathcal C_{\bm{Q}}(\bm{R})\rangle.
\end{equation}
Applying \eqref{eq:s1_adj_id} with $\bm{P}_0=\mathsf A_i'$ gives the first formula in \eqref{eq:score_derivs}, and applying it to \eqref{eq:N_scan} with $\bm{P}_0=\mathsf B_j'$ gives the second.

For complexity, sorting responses and locating strict cutoffs takes $O(n\log(2n))$ operations and $O(n)$ storage. Computing projections and transposed design products costs $O(nd)$. Evaluating the $q$ Lagrange denominators costs $O(q^2)$ once. Prefix and suffix products of the linear factors in \eqref{eq:lagrange_stencil}, differentiated by the product rule, give all weights and derivatives in $O(q)$ operations per subject. Thus updating all totals costs $O(nq+G)$. The two unrestricted convolutions and four unrestricted correlations cost $O(G_1G_2)$ by direct summation. Each restricted shift or correlation accesses the occupied interval, giving $O(qC_{\rm scan}+nq)$ for the scans. The four Gaussian products use zero-padded FFTs of length $O(G)$ and cost $O(G\log(2G))$. Reusing running totals requires only the stencils and a constant number of grid vectors, giving $O(nq+G)$ working space, and a group score span $D_k^{\rm span}$ needs at most $\lceil D_k^{\rm span}/\Delta\rceil+q+1$ nodes, yielding \eqref{eq:scan_rate}. The prediction identity \eqref{eq:pred_inner} follows by applying the same unrestricted expansion on each block $I_1\times I_2$ and taking its inner product with $\bm{g}$.
\end{proof}
\backtostmt{thm:1}{Theorem~1}

\subsection{Linked bandwidth and differentiation}\label{sec:s1.2}

Before proving Theorem~\ref{thm:2}, we record two algebraic lemmas controlling the floor contribution and the scale-free coordinate map \eqref{eq:s1_chart}.

\begin{lemma}\label{lem:s1.1}
On the floor branch $D=F$, we have $dF/F=ds/s$, and the exact and discrete floor terms in $\nabla_{\bm{\eta}} L_w$ and $\nabla_{\bm{\eta}}\widetilde L$ are respectively
\begin{equation}\label{eq:s1_floor_terms}
-\frac{\bm{d}_s}{s}\sum_p 2w_p(g_p-H_p)g_p(1-I_p),\qquad
-\frac{\bm{d}_s}{s}\sum_k 2(\mathbf M_k g_k-\mathbf N_k)g_k(1-I_k).
\end{equation}
The first term has Euclidean norm at most $2\sqrt{\|\bm{E}^\top\bm{C}\bm{E}\|_{\rm op}}/s$. Moreover, if the errors in the fixed-floor gradient with respect to $\bm{\gamma}$ and in $F\partial_F L$ are $e_{\bm{\gamma}}$ and $\widetilde e_F$, the chain rule bounds the total parameter-gradient error by $\|\bm{J}\|_{\rm op}e_{\bm{\gamma}}+\sqrt{\|\bm{E}^\top\bm{C}\bm{E}\|_{\rm op}}\,\widetilde e_F/s$.
\end{lemma}

\begin{proof}
Differentiate the scale transformation and apply Cauchy--Schwarz to bound the floor term. Differentiating $F(\bm{\eta})=\sqrt{2\pi}\,c\omega s(\bm{\eta})$ gives $dF/F=ds/s$, which yields \eqref{eq:s1_floor_terms}. Since $0\le g_p\le 1$, $|g_p-H_p|\le 1$, and $\sum_p w_p=1$, the sum in the first term of \eqref{eq:s1_floor_terms} is bounded in magnitude by $2$. Cauchy--Schwarz in the $\bm{C}$ seminorm gives $\|\bm{d}_s\|=\|\bm{E}^\top\bm{C}\bm{\beta}/s\|\le \sqrt{\|\bm{E}^\top\bm{C}\bm{E}\|_{\rm op}}$ because $\bm{\beta}^\top\bm{C}\bm{\beta}=s^2$. Combining $\nabla_{\bm{\eta}}\widetilde L=\bm{J}^\top\nabla_{\bm{\gamma}}L_\Delta + (\partial_F L_\Delta) F\bm{d}_s/s$ with the triangle inequality gives the final bound.
\end{proof}

\begin{lemma}\label{lem:s1.2}
On the manifold $\mathcal S_+=\{\bm{\gamma}\in\mathbb R^d:\bm{\gamma}^\top\bm{C}\bm{\gamma}=1,\ \gamma_1>0\}$, the inverse of \eqref{eq:s1_chart} is $\bm{\beta}=\bm{\gamma}/\gamma_1$, with $s=1/\gamma_1$. The Jacobian $\bm{J}=\partial\bm{\gamma}/\partial\bm{\eta}^\top$ in \eqref{eq:scale_jac} has minimum singular value $\sigma_{\min}(\bm{J})\ge 1/(s\|\bm{\beta}\|)$ and columns spanning the tangent space of $\mathcal S_+$. Consequently, stationarity in $\bm{\eta}$ is equivalent to constrained stationarity on $\mathcal S_+$ with the floor expressed as $\sqrt{2\pi}\,c\omega/\gamma_1$.
\end{lemma}

\begin{proof}
The inverse chart and a projection bound give the tangent-space characterisation. Since $\beta_1=1$, $\gamma_1=1/s>0$ and $\bm{\beta}=\bm{\gamma}/\gamma_1$. Differentiating $\bm{\gamma}^\top\bm{C}\bm{\gamma}=1$ gives $\bm{\gamma}^\top\bm{C}\bm{J}=\bm{0}^\top$. Thus the columns of $\bm{J}$ lie in the $(d-1)$-dimensional tangent space. For any $\bm{v}\in\mathbb R^{d-1}$, orthogonally projecting $s\bm{J}\bm{v}=\bm{E}\bm{v}-\bm{\gamma}\bm{d}_s^\top\bm{v}$ onto the orthogonal complement of $\bm{\beta}$ removes $\bm{\gamma}\bm{d}_s^\top\bm{v}$ (since $\bm{\gamma}\parallel\bm{\beta}$) and leaves the orthogonal projection of $\bm{E}\bm{v}$. Because $\beta_1=1$ and the first coordinate of $\bm{E}\bm{v}$ is zero, that projection has squared norm at least $\|\bm{v}\|^2/\|\bm{\beta}\|^2$, proving $\sigma_{\min}(\bm{J})\ge 1/(s\|\bm{\beta}\|)$. Since $\dim\mathcal S_+=d-1$, $\bm{J}$ is injective onto the tangent space, yielding the equivalence of stationarity.
\end{proof}

\begin{proof}[Proof of Theorem~\ref{thm:2}]\phantomsection\label{proof:thm2}
The chart \eqref{eq:s1_chart}--\eqref{eq:s1_floor} identifies \eqref{eq:std_ratio} with \eqref{eq:nw_ratio} by Lemma~\ref{lem:s1.2}. The chain rule for $\bm{\gamma}(\bm{\eta})$ and $F(\bm{\eta})$ then gives the exact gradient and \eqref{eq:grad_eta}.

Centring the labelled designs eliminates the cross block of $\bm{C}$ as in \eqref{eq:s1_cross_zero}--\eqref{eq:s1_Cblock}. For $s>0$, the substitution $t=sx$ multiplies both kernel sums in \eqref{eq:nw_ratio} by $(\sqrt{2\pi}\,cs)^{-1}$, and dividing $\omega$ by the same factor gives $F(\bm{\eta})$ in \eqref{eq:s1_floor}. Hence \eqref{eq:std_ratio} equals \eqref{eq:nw_ratio} at all training and prediction queries, so the loss and three estimators agree identically draw by draw. A physical spacing $h/r$ corresponds to $\Delta=c/r$ with identical fractional coordinates.

For the exact criterion \eqref{eq:sls_obj}, write $g_p=\widehat g_{\bm{\eta},w}(t_p)$, $S_p=(k_c*\mu_0)(\tau_p)$, $D_p=\max(S_p,F)$, $I_p=\mathbf 1\{S_p>F\}$, and $\alpha_p=2w_p(g_p-H_p)/D_p$. Wherever $S_p\ne F$ for all $p\in\mathcal P$, differentiating each lag $\tau_p-\tau_l=(\bm{z}_p-\bm{z}_l)^\top\bm{\gamma}$ gives $\nabla_{\bm{\eta}}(\tau_p-\tau_l)=\bm{J}^\top(\bm{z}_p-\bm{z}_l)$, and $dg_p=(dT_p-g_p\,dD_p)/D_p$ with $dD_p=I_p\,dS_p+(1-I_p)dF$ yields
\begin{equation}\label{eq:s1_exact_grad}
\nabla_{\bm{\eta}} L_w=
\sum_{p,l\in\mathcal P}\alpha_p w_l(H_l-g_p I_p)
k_c'(\tau_p-\tau_l)\bm{J}^\top(\bm{z}_p-\bm{z}_l)
-\sqrt{2\pi}\,c\omega\,\bm{d}_s\sum_{p\in\mathcal P}\alpha_p g_p(1-I_p).
\end{equation}
For the discrete criterion $\widetilde L(\bm{\eta})=L_\Delta(\bm{\gamma}(\bm{\eta}),F(\bm{\eta}))$, substituting $d\bm{\gamma}=\bm{J}\,d\bm{\eta}$ and $dF=\sqrt{2\pi}\,c\omega\,\bm{d}_s^\top d\bm{\eta}$ into \eqref{eq:adjoint_fields}, and using $da_i=\bm{X}_{1i}^\top d\bm{\gamma}_{(1)}$ and $db_j=\bm{X}_{2j}^\top d\bm{\gamma}_{(2)}$, gives \eqref{eq:grad_eta} on every smooth region of Theorem~\ref{thm:1}. At a floor equality, the right directional derivative of $\max(S,F)$ is the larger of the two branch derivatives. At a stencil boundary, one-sided derivatives follow the polynomial on the entered side because adjacent stencils agree at the common node.
\end{proof}
\backtostmt{thm:2}{Theorem~2}

\subsection{Uniform error bounds}\label{sec:s1.3}

We establish Theorem~\ref{thm:3} and the probabilistic strip-mass bound \eqref{eq:mstar_rate} through four lemmas: local tensor-interpolation and ratio-difference bounds (Lemma~\ref{lem:s1.3}), Gaussian source-field bounds (Lemma~\ref{lem:s1.4}), empirical local-mass concentration (Lemma~\ref{lem:s1.5}), and crossing-strip mass concentration (Lemma~\ref{lem:s1.6}).

\begin{lemma}\label{lem:s1.3}
Put $R=2\lceil q/2\rceil$ and let $\mathcal I_p$ be the interval with centre $\tau_p$ and radius $R\Delta$. For any $\phi\in C^{q+1}(\mathcal I_p)$, the tensor stencil $Q_p=\mathsf A_i*\mathsf B_j$ satisfies
\begin{equation}\label{eq:s1_interp_rem}
|\langle Q_p,\phi\rangle-\phi(\tau_p)|\lesssim\Delta^q\|\phi^{(q)}\|_{\infty,\mathcal I_p},
\end{equation}
and applying a score-derivative stencil gives remainder $\lesssim\Delta^{q-1}\|\phi^{(q)}\|_{\infty,\mathcal I_p}$. Moreover, for $g=T/\max(S,F)$ and an approximation $\widetilde g=\widetilde T/\max(\widetilde S,F)$ with $0\le T/D\le 1$,
\begin{equation}\label{eq:s1_ratio_diff}
|\widetilde g-g|\le \frac{|\widetilde T-T|+|\widetilde S-S|}{\widetilde D},
\end{equation}
and for directional derivatives (with $B_D=D'$, $\widetilde B_D=\widetilde D'$),
\begin{equation}\label{eq:s1_ratio_deriv}
\widetilde g'-g'=
\frac{\widetilde T'-T'-\widetilde g(\widetilde B_D-B_D)}{\widetilde D}
+(T'-\widetilde g B_D)\frac{D-\widetilde D}{D\widetilde D}
-(\widetilde g-g)\frac{B_D}{D}.
\end{equation}
\end{lemma}

\begin{proof}
Polynomial reproduction gives the interpolation remainder, and subtraction of the two ratios gives the remaining identities. The tensor stencil $Q_p$ lies in $\mathcal I_p$ (including limiting stencils). Because local coordinates lie in a fixed compact interval, the total variation of $Q_p$ is bounded by the square of the 1D Lebesgue constant. Each derivative stencil has zero mass and total variation $O(\Delta^{-1})$. Tensor interpolation reproduces polynomials in $(a,b)$ of degree at most $q-1$ in each variable. Taylor expansion of $\phi(a+b)$ around $\tau_p$ gives \eqref{eq:s1_interp_rem}. Applying the derivative stencil with the expansion centre fixed gives $\lesssim\Delta^{q-1}\|\phi^{(q)}\|_{\infty,\mathcal I_p}$. Subtracting ratios using $0\le T/D\le 1$ yields \eqref{eq:s1_ratio_diff}, and subtracting quotient rules yields \eqref{eq:s1_ratio_deriv}, where on strict branches $\widetilde B_D-B_D=\widetilde I(\widetilde S'-S')+(\widetilde I-I)(S'-F')$ separates branch switches from field errors.
\end{proof}

\begin{lemma}\label{lem:s1.4}
Denote the local Gaussian sum in \eqref{eq:local_mass_cond} by $\mathcal E_c(x,\bm{\eta})$. Under Assumption~\ref{ass:local_mass}, the source fields \eqref{eq:fields_UV} and ratio $g_\Delta$ satisfy \eqref{eq:thm3_fields}. For unbounded covariates with $B_n=1+\max_{k=1,2}\max_{i\in L_k}\|\bm{X}_{ki}\|$, the spatial and function-value bounds in \eqref{eq:thm3_fields} retain their stated orders, while the parameter-derivative bound acquires a factor $B_n$.
\end{lemma}

\begin{proof}
Gaussian derivative bounds combined with the local mass condition control the source-field error. On $\mathcal I_p$, each $l$-th derivative of $k_c(x-\cdot)$ is bounded by $C_l c^{-l}\exp\{-(x-\tau_p)^2/(8c^2)\}$ by absorbing the Hermite polynomial and using $R\Delta\le Rc$. Applying \eqref{eq:s1_interp_rem} with $l=j+q$ yields the spatial error $C_j c^{-j}r^{-q}\mathcal E_c(x,\bm{\eta})$. For a unit direction $\bm{v}$, differentiating a projected score gives $|D_{\bm{v}} a_i|+|D_{\bm{v}} b_j|\le C B_n$ uniformly when $s\ge s_0$ and $\|\bm{C}\|_{\rm op},\|\bm{\beta}\|$ are bounded. The derivative-stencil bound in Lemma~\ref{lem:s1.3} yields $C B_n c^{-1}r^{-(q-1)}\mathcal E_c(x,\bm{\eta})$. Under Assumption~\ref{ass:local_mass}, $\mathcal E_c\le K_0 c$ and $F\ge\sqrt{2\pi}\omega s_0 c$. Substitution into \eqref{eq:s1_ratio_diff} gives \eqref{eq:thm3_fields}. Under sub-Gaussian covariates in fixed dimension, $B_n=O_p(\sqrt{\log n})$.
\end{proof}

\begin{proof}[Proof of Theorem~\ref{thm:3}]\phantomsection\label{proof:thm3}
For pair $p$, define $f=(H_p-g)^2$ and $f_\Delta=(H_p-g_\Delta)^2$, and split the error as
\begin{equation}\label{eq:s1_pair_split}
\langle Q_p,f_\Delta-f\rangle+\langle Q_p,f\rangle-f(\tau_p).
\end{equation}
For bounded covariates, Lemmas~\ref{lem:s1.4} and~\ref{lem:s1.3} bound these two terms outside and inside $\{|S(\tau_p)-F|\le c\delta_{\rm strip}\}$. We then use \eqref{eq:s1_ratio_deriv} for loss derivatives and \eqref{eq:readout_corr} for the corrected readout at rate $r^{-q}$.
By Lemma~\ref{lem:s1.4}, the first term in \eqref{eq:s1_pair_split} is uniformly $O(r^{-q})$. Outside the crossing strip \eqref{eq:tau_mstar}, the variation of $S$ over $\mathcal I_p$ is at most $c A_*R\Delta$, while $|S_\Delta-S|=O(cr^{-q})$. Choosing $C_0$ large enough places both $S$ and $S_\Delta$ on the same strict branch throughout $\mathcal I_p$. On this branch, Lemma~\ref{lem:s1.4} gives $\partial_x^j S,\partial_x^j T=O(c^{1-j})$ and $\partial_x^j D_{\bm{v}}S,\partial_x^j D_{\bm{v}}T=O(c^{-j})$, so repeated quotient differentiation gives $\partial_x^j f=O(c^{-j})$ and $\partial_x^j D_{\bm{v}}f=O(c^{-j-1})$. Lemma~\ref{lem:s1.3} therefore bounds $\langle Q_p,f\rangle-f(\tau_p)$ by $O(r^{-q})$. Inside the strip, $f$ is Lipschitz with constant $O(A_*)$ because $\max(S,F)$ is Lipschitz, so reproduction of constants gives $O(A_*\Delta)$ for the second term. Summing over $p\in\mathcal P$ with $\sum_p w_p=1$ proves the first bound in \eqref{eq:thm3_loss}.

For directional derivatives on a common branch, Lemmas~\ref{lem:s1.3} and~\ref{lem:s1.4} give $D_{\bm{v}}(f_\Delta-f)=O(c^{-1}r^{-(q-1)})$. Differentiating $\langle Q_p,f_\Delta-f\rangle$ adds $O(\Delta^{-1}r^{-q})=O(c^{-1}r^{-(q-1)})$ from $D_{\bm{v}}Q_p$. In the second term of \eqref{eq:s1_pair_split}, the moving query contributes $\langle D_{\bm{v}}Q_p,f\rangle-f_x(\tau_p)D_{\bm{v}}\tau_p=O(\Delta^{q-1}c^{-q})$, and the remaining interpolation error for $D_{\bm{v}}f$ is $O(\Delta^q c^{-q-1})$. Inside the strip, because $D_{\bm{v}}Q_p$ has zero mass, we may subtract $f(\tau_p)$ from $f_\Delta$ at every node, bounding $|\langle D_{\bm{v}}Q_p,f_\Delta\rangle|$ by $O(\Delta^{-1}(r^{-q}+A_*\Delta))$; the remaining terms are $O(A_*+c^{-1}r^{-(q-1)})$ by \eqref{eq:s1_ratio_deriv} and Lemma~\ref{lem:s1.4}. Weighting by $m_*$ inside the strip and $1-m_*$ outside yields the second bound in \eqref{eq:thm3_loss}, including one-sided transitions by Section~\ref{sec:s1.2}. Unbounded covariates multiply $D_{\bm{v}}a_i,D_{\bm{v}}b_j$ by $B_n$ in the parameter-derivative bounds while leaving spatial bounds unchanged.

For prediction, uncorrected queries satisfy $|g_\Delta-g|\lesssim r^{-q}$ by \eqref{eq:thm3_fields}. For corrected queries, the $q_e$-point stencil $\mathcal I_e$ has bounded absolute weight sum even at grid endpoints, so interpolating $U_\Delta-U$ and adding the univariate remainder for $U$ gives
\begin{equation}\label{eq:s1_Ie_bound}
|(\mathcal I_e U_\Delta)(\tau_p)-U(\tau_p)|\lesssim c(r^{-q}+r^{-q_e}),\qquad U\in\{S,T\}.
\end{equation}
Since $q_e\ge q$ and $F\gtrsim c$, \eqref{eq:s1_ratio_diff} gives $O(r^{-q})$ error for every corrected pair. Outside the strip, uncorrected pairs already achieve $O(r^{-q})$, whereas uncorrected pairs inside the strip incur at most $O(A_*\Delta)$ by the Lipschitz bound on $g$. Averaging over each block yields \eqref{eq:thm3_pred}. Finally, for any query in the strip, every stencil node satisfies $|S_\Delta(k\Delta)-F|\lesssim c(A_*\Delta+r^{-q})$ by the source and variation bounds, so $C_*(A_*\Delta+r^{-q})\le\rho_{\rm mark}\sqrt{2\pi}\omega s_0$ guarantees all strip pairs are marked ($m_{\rm miss}(\bm{\eta})=0$).
\end{proof}
\backtostmt{thm:3}{Theorem~3}

\begin{lemma}\label{lem:s1.5}
Under Assumption~\ref{ass:sampling_density}, the local empirical mass condition \eqref{eq:local_mass_cond} holds with probability tending to one, jointly across any prespecified polynomial number of Gamma perturbations. Moreover, under the additional density assumptions of Corollary~\ref{cor:4.1},
\begin{equation}\label{eq:s1_Astar_rate}
A_*=O_p\!\left(1+b_n\sqrt{\frac{\log n}{nc^3}}+\frac{b_n\log n}{nc^2}\right),
\end{equation}
where $b_n=C\sqrt{\log n}$ for sub-Gaussian covariates and $b_n$ is constant for bounded covariates.
\end{lemma}

\begin{proof}
A random matching gives concentration for independent pairs, and a finite net makes the bound uniform. Take $m=\min(n_1,n_2)$ and form a uniform random matching of $m$ subjects from each group. For any nonnegative kernel bounded by one with expectation $O(c)$, the conditional mean of the matching average of $(u_i+v_j)k_{ij}$ equals the full sum divided by $P$, while unconditionally the matched pairs are independent. The Gamma exponential moment gives moments of order $j\ge 2$ bounded by $j!C^j c$, so Jensen's inequality for the exponential followed by Bernstein's bound yields the two-sided tail
\begin{equation}\label{eq:s1_bernstein}
2\exp\{-mt^2/[C(c+t)]\}
\end{equation}
for the centred full average, and likewise for $W/P$ around its positive mean. On the high-probability event $\|\bm{X}_{ki}\|\le b_n$, cover the projection region and $\mathcal G_0$ at spacing $c^2/(1+b_n)$ (a polynomial-size net since $d$ is fixed and $c^{-1}$ grows at most polynomially). Between net points the kernel Lipschitz constant $O(c^{-1})$ costs $O(c)$. Beyond an enlarged margin of order $b_n$, Gaussian tails are smaller than any prescribed polynomial order. Setting $t\propto c$ in \eqref{eq:s1_bernstein} gives exponent $\asymp nc$, and a union bound over the net and up to $n^A$ Gamma draws adds $O(\log n)$, which is absorbed since $nc/\log n\to\infty$.

For \eqref{eq:s1_Astar_rate}, under the density conditions of Corollary~\ref{cor:4.1}, the expectation of $c^{-1}k_c'$ against the scalar or vector density is bounded by cancellation and Lipschitz continuity. Truncating $\bm{Z}$ at $2b_n$ incurs negligible bias, with second moment $O(b_n^2 c^{-3})$ and Bernstein scale $O(b_n c^{-2})$ (with $b_n$ replaced by $1$ for spatial derivatives). Applying \eqref{eq:s1_bernstein} on a net of spacing $c^4/n$ and dividing by $W/P$ with bounded $\|\bm{J}\|_{\rm op}$ yields \eqref{eq:s1_Astar_rate}.
\end{proof}

\begin{lemma}\label{lem:s1.6}
Under Assumption~\ref{ass:sampling_density}, the crossing-strip mass satisfies $m_*=O_p(\delta_{\rm strip}+d_n)$ as in \eqref{eq:mstar_rate}, jointly across any prespecified polynomial number of Gamma perturbations.
\end{lemma}

\begin{proof}
Uniform density estimation and anti-concentration control the mass near a floor crossing. Applying \eqref{eq:s1_bernstein} with $t=C\sqrt{c\log n/n}$ on a net of spacing $c^3/n$, dividing by $W/P$, and accounting for the $O(c)$ Gaussian smoothing bias under the Lipschitz density condition gives $\sup_{x,\bm{\gamma}}|S(x)/(\sqrt{2\pi}\,c)-f_{\bm{\gamma}}(x)|=O_p(d_n)$. Thus any pair in the strip \eqref{eq:tau_mstar} satisfies $|f_{\bm{\gamma}}(\tau_p)-\omega s|\le C(\delta_{\rm strip}+d_n)$. Cover $\mathcal G_0\times\mathcal I$ at spacing $d_n/(1+b_n)$ and apply anti-concentration \eqref{eq:anticonc} over dyadic widths $2^j d_n\le\delta_0$ in \eqref{eq:s1_bernstein} (with $c$ replaced by $2^j d_n$). A union bound over the polynomial net and up to $n^A$ Gamma draws yields $m_*\lesssim\delta_{\rm strip}+d_n$ on a single high-probability event since $nd_n/\log n\to\infty$.
\end{proof}

\subsection{Local fits and conditional inference}\label{sec:s1.4}

We first record the Hessian structure connecting tangent-space curvature on $\mathcal S_+$ to quadratic growth in $\bm{\eta}$, and then prove Theorem~\ref{thm:4} and Corollary~\ref{cor:4.1}.

\begin{lemma}\label{lem:s1.7}
On a smooth branch, the exact Hessian in free coordinates satisfies $\nabla_{\bm{\eta}}^2 L_{\rm ex}=\bm{J}^\top(\nabla^2 L_{\rm std}-\lambda_*\bm{C})\bm{J}$, where $L_{\rm std}$ is the standardised criterion on $\mathcal S_+$ with floor $\sqrt{2\pi}\,c\omega/\gamma_1$ and $\lambda_*=\bm{\gamma}^\top\nabla L_{\rm std}=-h\,\partial_h L_{\rm ex}$. Consequently, a tangent curvature lower bound $\mu>0$ for $\nabla^2 L_{\rm std}-\lambda_*\bm{C}$ yields local quadratic growth \eqref{eq:quad_growth} with $\kappa_b\ge\mu/(s\|\bm{\beta}\|)^2$.
\end{lemma}

\begin{proof}
We differentiate the scale and chart twice, then restrict the Hessian to the tangent space. Differentiating $s\bm{d}_s=\bm{E}^\top\bm{C}\bm{\beta}$ and $s\bm{\gamma}=\bm{\beta}$ gives
\begin{equation}\label{eq:s1_hess_s}
\nabla^2 s=(\bm{E}^\top\bm{C}\bm{E}-\bm{d}_s\bm{d}_s^\top)/s,\qquad
d^2_{\bm{u},\bm{v}}\bm{\gamma}=-\{(\bm{u}^\top\nabla^2 s\,\bm{v})\bm{\gamma}+(\bm{d}_s^\top\bm{u})\bm{J}\bm{v}+(\bm{d}_s^\top\bm{v})\bm{J}\bm{u}\}/s.
\end{equation}
Differentiating $\bm{\gamma}^\top\bm{C}\bm{\gamma}=1$ twice yields $\bm{\gamma}^\top\bm{C}\,d^2_{\bm{u},\bm{v}}\bm{\gamma}=-(\bm{J}\bm{u})^\top\bm{C}(\bm{J}\bm{v})$. At a smooth stationary point, Lemma~\ref{lem:s1.2} gives $\nabla L_{\rm std}=\lambda_*\bm{C}\bm{\gamma}$ with $\lambda_*=\bm{\gamma}^\top\nabla L_{\rm std}$ (which equals $-h\,\partial_h L_{\rm ex}$ under radial rescaling of $\bm{\gamma}$). Applying the second-order chain rule gives
\begin{equation}\label{eq:s1_hess_Lex}
\nabla^2_{\bm{\eta}} L_{\rm ex}=\bm{J}^\top(\nabla^2 L_{\rm std}-\lambda_*\bm{C})\bm{J}.
\end{equation}
Combining \eqref{eq:s1_hess_Lex} with $\sigma_{\min}(\bm{J})\ge 1/(s\|\bm{\beta}\|)$ from Lemma~\ref{lem:s1.2} and continuity of the Hessian yields local quadratic growth \eqref{eq:quad_growth}.
\end{proof}

\begin{proof}[Proof of Theorem~\ref{thm:4}]\phantomsection\label{proof:thm4}
Compare $L_{\rm ex}^{(b)}$ and $\widetilde L^{(b)}$ at $\widehat{\bm{\eta}}_\Delta^{(b)}$ and $\widehat{\bm{\eta}}_{\rm ex}^{(b)}$. Quadratic growth converts $e_{L,b}$ and $\varepsilon_b$ into the parameter bound $\delta_b$. Propagating $\delta_b$ through $D_b$ gives $E_b$, which controls the conditional perturbation law, standard errors and interval endpoints.

Suppress the index $b$ and write $\bm{x}=\widehat{\bm{\eta}}_\Delta$, $\bm{y}=\widehat{\bm{\eta}}_{\rm ex}$. Since both lie in $\mathcal E_b$, combining \eqref{eq:eb_errors}, \eqref{eq:quad_growth}, and \eqref{eq:opt_tol} gives
\begin{equation}\label{eq:s1_two_pt}
\tfrac12\kappa\|\bm{x}-\bm{y}\|^2\le L_{\rm ex}(\bm{x})-L_{\rm ex}(\bm{y})
\le 2e_L+\widetilde L(\bm{x})-\widetilde L(\bm{y})\le 2e_L+\varepsilon .
\end{equation}
Taking square roots yields $\|\bm{x}-\bm{y}\|\le\delta_b$. Inserting $\bm{\Theta}_{\rm ex}(\bm{x})$ between $\widehat{\bm{\Theta}}_\Delta(\bm{x})$ and $\widehat{\bm{\Theta}}_{\rm ex}(\bm{y})$ bounds the two differences by $e_\theta$ and $D\|\bm{x}-\bm{y}\|$, giving $E_b$ in \eqref{eq:thm4_det}. Under $\sqrt{n}E_0=o_p(1)$, Slutsky's theorem preserves the first-order limit of the original fit.

For conditional convergence \eqref{eq:thm4_dBL}, let $f:\mathbb R^3\to\mathbb R$ be any test function with $\|f\|_\infty\le 1$ and Lipschitz constant at most $1$. Under common perturbation weights,
\begin{equation}\label{eq:s1_dBL_bound}
\bigl|\mathbb E^* f\{\sqrt{n}(\widehat{\bm{\Theta}}_\Delta^{(1)}-\widehat{\bm{\Theta}}_\Delta^{(0)})\}
-\mathbb E^* f\{\sqrt{n}(\widehat{\bm{\Theta}}_{\rm ex}^{(1)}-\widehat{\bm{\Theta}}_{\rm ex}^{(0)})\}\bigr|
\le \mathbb E^*\min\{2,\sqrt{3n}(E_1+E_0)\}.
\end{equation}
Because the integrand is bounded by $2$ and converges to zero in joint probability, its unconditional expectation tends to zero. Markov's inequality yields convergence to zero in probability uniformly over all such $f$.

For empirical standard errors, centring the $B$ replicates is orthogonal projection onto the complement of $\mathbf 1_B$, and $\widehat{\rm SE}_\ell$ is the projected Euclidean norm divided by $\sqrt{B-1}$. Nonexpansiveness and the reverse triangle inequality give $\sqrt{B/(B-1)}\,E_{\max}$ in \eqref{eq:thm4_se}, and adding $E_{\max}$ for the original estimate gives the Wald/$t$-Wald endpoint bound. Moving each entry by at most $E_{\max}$ shifts every order statistic (and fixed convex interpolation) by at most $E_{\max}$. Basic interval endpoints subtract such a quantile from $2\widehat\theta_{\ell,\Delta}^{(0)}$, yielding $3E_{\max}$.
\end{proof}
\backtostmt{thm:4}{Theorem~4}

\begin{proof}[Proof of Corollary~\ref{cor:4.1}]\phantomsection\label{proof:cor41}
Lemmas~\ref{lem:s1.5} and~\ref{lem:s1.6} control $A_*$, $\delta_{\rm strip}$ and $m_*$ under \eqref{eq:cor41_sched}. Theorem~\ref{thm:3} gives $e_{L,b}$ and $e_{\theta,b}$, and Theorem~\ref{thm:4} gives $o_p(n^{-1/2})$ estimator equivalence. The cost bound $O_p(n^{7/4}\sqrt{\log n})$ follows from Theorem~\ref{thm:1}.

Under \eqref{eq:cor41_sched} ($q=8,c=n^{-1/3},r_n=n^{5/12},\Delta=n^{-3/4}$) and $b_n=O(\sqrt{\log n})$, Lemmas~\ref{lem:s1.5} and~\ref{lem:s1.6} yield $A_*=O_p(\log n)$, $\delta_{\rm strip}=O_p(n^{-3/4}\log n)$, and $m_*=O_p(n^{-1/3}\sqrt{\log n})$ jointly across polynomially many Gamma draws. Hence the marking condition in Theorem~\ref{thm:3} holds with probability tending to one, and \eqref{eq:thm3_loss}--\eqref{eq:thm3_pred} give
\begin{equation}\label{eq:s1_cor_rates}
\max_b e_{L,b}=O_p(n^{-13/12}(\log n)^{3/2}),\qquad
\max_b e_{\theta,b}=O_p(n^{-10/3}).
\end{equation}
The assumptions give $\min_b\kappa_b\ge\kappa_0>0$ and $\max_b\varepsilon_b=O_p(n^{-13/12})$. By Theorem~\ref{thm:4}, $\max_b\delta_b=O_p(n^{-13/24}(\log n)^{3/4})$. Across all $O(n)$ subjects, $\max_{k,i}\|\bm{X}_{ki}\|=O_p(\sqrt{\log n})$. The fixed-query parameter and spatial Lipschitz bounds for the exact ratio are $O(A_*)$ by the floor bound, while each query moves at speed bounded by $\|\bm{X}_{ki}\|\|\bm{J}\|_{\rm op}$. Integrating along segments in the common convex domain with normalised weights gives $\max_b D_b=O_p((\log n)^{3/2})$, so $\max_b E_b=O_p(n^{-13/24}(\log n)^{9/4})=o_p(n^{-1/2})$, proving \eqref{eq:cor41_rates} and all conclusions of Theorem~\ref{thm:4}.

Finally, the standardised score spans are $O_p(\sqrt{\log n})$, giving grid lengths $G_k=O_p(n^{3/4}\sqrt{\log n})$. In \eqref{eq:thm1_cost}, the scan term $qC_{\rm scan}$ is $O_p(n^{7/4}\sqrt{\log n})$, while $G_1G_2=O_p(n^{3/2}\log n)$ and the FFT term is smaller. Stencils and grid vectors occupy $O_p(n)$ working space.
\end{proof}
\backtostmt{cor:4.1}{Corollary~4.1}

\section{Implementation and reproducibility}

These details support Algorithm~\ref{alg:rcglb} and the computational experiments in Section~5. We give the readout correction and refinement rules, followed by the measurement protocol and replication instructions.

\subsection{Grid construction and readout}\label{sec:s2.1}

The following implementation locates the crossing pairs in the corrected readout of Section~3.3 and Theorem~\ref{thm:3}.

Near a crossing of the density floor, the ratio $T/\max(S,F)$ can have a kink even when $S$ and $T$ vary smoothly. For pairs whose stencils meet such a region, we interpolate the two sums separately and apply the floor at the query. Specifically, we mark nodes satisfying $|S_k-F|\le 0.01F$ and both endpoints of every grid edge across which $\mathbf 1\{S_k>F\}$ changes. The relative marking tolerance in Theorem~\ref{thm:3} is $\rho_{\rm mark}=0.01$. A pair enters $\mathcal K$ if the grid interval from $k(a_i)+k(b_j)$ through $k(a_i)+k(b_j)+2(q-1)$ contains a marked node.

We use $q=8$ and $q_e=12$. The correction stencil starts at $\lfloor\tau_{ij}/\Delta\rfloor-q_e/2+1$ in absolute grid coordinates, shifted inwards at grid endpoints. To locate affected pairs, each marked node $k$ contributes an interval $[k-2(q-1),k]$ of possible stencil starts; we merge overlapping intervals and sort group-2 starts. Subtracting $k(a_i)$ from each merged interval locates matching group-2 starts by binary search. With $J_c$ merged intervals and $K_c=|\mathcal K|$ selected pairs on the $M$-subject prediction grid, locating and correcting pairs adds
\begin{equation}\label{eq:s2_corr_cost}
O\!\left(M_2\log(2M_2)+M_1J_c\log(2M_2)
+K_c(q^2+q_e)+q_e^2\right)
\end{equation}
operations after interval construction, with storage independent of $K_c$ because corrections are accumulated on the fly.

\subsection{Optimisation and refinement safeguard}\label{sec:s2.2}

The refinement rule in Algorithm~\ref{alg:rcglb} selects a resolution for each fit. For $r=8,16,32,64,128$ in succession, we minimise the grid criterion by BFGS and compare the loss, gradient, and three corrected estimates at the resulting parameter on grids of resolution $r$ and $2r$. Holding the parameter fixed isolates grid sensitivity. Acceptance at $r$ requires the absolute loss difference and the maximum absolute differences in the gradient and estimates to be at most $5\times 10^{-9}$, $5\times 10^{-8}$, and $5\times 10^{-7}$, respectively. Both gradient infinity norms must be at most $10^{-6}$, and all estimates must be finite. Otherwise, the fitted parameter warm-starts the next resolution.

If all prescribed resolutions are exhausted, the solver restarts from the original weighted least-squares initialisation using FINUFFT and checks the endpoint against direct Gaussian sums. Acceptance requires discrepancies at most $10^{-8}$ in loss, $10^{-7}$ in gradient, and $10^{-6}$ in estimates, a direct gradient infinity norm at most $10^{-6}$, and finite estimates; any failure is flagged as unresolved. For Online News Popularity, a separate verification on replicate~183 evaluated the FINUFFT endpoint with RCG-LB at $r=256$ under the same tolerances, providing a fast high-resolution alternative to the direct-kernel endpoint check.

\subsection{Timing and memory measurement}\label{sec:s2.3}

All timed benchmarks in Section~5.2 and Section~\ref{sec:s3.2} ran on an Apple Silicon host (\texttt{macOS} arm64, 10 logical CPUs, 16 GiB RAM) using Python 3.12.16, NumPy 2.4.3, SciPy 1.17.1, Numba 0.67.0, FINUFFT 2.4.1, and \texttt{threadpoolctl} 3.6.0. Each process was restricted to one numerical thread while up to ten independent tasks ran concurrently. Every workload was repeated three times on identical data and weights, except direct Gaussian summation at $m=u=240$ (single run, $B=0$).

The timing fields in \texttt{formal\_\allowbreak summary.\allowbreak py} and \texttt{formal\_\allowbreak run.\allowbreak py} distinguish preparation, evaluation and fit-level costs.

The field \texttt{prepare\_s} records wall-clock construction of subject-level sufficient statistics and the WLS starting point. Adding the unweighted nominal fit time (\texttt{seconds} at $b=0$) gives \texttt{nominal\_pipeline\_s}. Figure~\ref{fig:2}(a,b) and Tables~\ref{tab:s4}--\ref{tab:s5} report its median. The field \texttt{core\_s} accumulates objective and gradient evaluation time within BFGS, excluding WLS preparation and post-fit readout.

The field \texttt{pipeline\_s} sums \texttt{prepare\_s} and BFGS-plus-readout \texttt{seconds} across the nominal fit and all $B$ Gamma perturbations ($B=12$ for $m\in\{50,120\}$, $B=3$ for $m\in\{240,500\}$). Table~\ref{tab:2} reports median \texttt{pipeline\_s}. The field \texttt{wall\_s} additionally includes data loading, checkpoint I/O and process overhead (Tables~\ref{tab:s4}--\ref{tab:s5}).

Peak resident set size (RSS) is the process high-water mark. At exit, the code calls \texttt{resource.getrusage(}\allowbreak\texttt{resource.RUSAGE\_SELF)}\allowbreak\texttt{.ru\_maxrss} and converts to MiB via $\mathrm{bytes}/1{,}024^2$. Figure~\ref{fig:2}(c,d) and Tables~\ref{tab:s4}--\ref{tab:s5} report medians across the three repetitions. No fallback safeguards were triggered across the 164 benchmark jobs.

\subsection{Reproducibility, data, and software}\label{sec:s2.4}

All synthetic designs (\texttt{S1} and \texttt{S3}, Section~\ref{sec:s3.1}) are generated deterministically by \texttt{p0.dataset} and \texttt{formal\_run.simulate}. To keep outer streams disjoint across stages, \texttt{formal\_\allowbreak run.\allowbreak py} sets
\begin{equation}\label{eq:s2_seed}
\text{outer} = 10^5\,\text{offset}_{\mathrm{stage}} + (10^4 m + u)\cdot 10^4 + 1000\,\mathrm{sim} + r_{\mathrm{eff}},
\end{equation}
where $\text{offset}_{\mathrm{stage}}\in\{100{,}000, 200{,}000, 300{,}000\}$ for accuracy, benchmark, and Monte Carlo stages, $(m,u)$ are per-group sizes, $\mathrm{sim}\in\{1,3\}$, and $r_{\mathrm{eff}}=1$ for benchmark jobs or the replicate index $r$ otherwise. Exact targets are $0.5$ for S1 by symmetry and $0.648505$ for S3 via 120-node Gauss--Hermite quadrature in \texttt{p0.\allowbreak py}.

The LAHSA file \texttt{LAHSA\_\allowbreak author.\allowbreak csv} (2,054 rows) comes from the reference archive of \citet{Tan2025}, with 265 random-selected tracts (\texttt{selection.=1}), 244 hotspot tracts (\texttt{selection.=2}), and 1,545 unvisited tracts (\texttt{selection.=0} and \texttt{try3} $\in\{1,2\}$). The Online News Popularity file \texttt{OnlineNewsPopularity.\allowbreak csv} (39,644 finite rows, 61 columns) comes from \texttt{OnlineNewsPopularity.\allowbreak zip} \citep{Fernandes2015}, split by \texttt{is\_weekend}. Both studies use disjoint masks from seed \texttt{BASE + 321 = 202612391} (\texttt{BASE = 202612070}) and standardise covariates jointly over $A_1\cup A_2$.

For perturbation inference, given outer seed \texttt{seed} and \texttt{BASE = 202612070}, perturbation streams are spawned via \texttt{np.\allowbreak random.\allowbreak SeedSequence([seed,\allowbreak BASE]).\allowbreak spawn(B)}. Replicate $d\in\{0,\ldots,B-1\}$ draws from \texttt{default\_\allowbreak rng(rngs[d]).\allowbreak gamma(0.25,\allowbreak 4.0,\allowbreak M1 + M2)} in pool order $(L_1,U_1,L_2,U_2)$; the nominal fit uses $g\equiv\mathbf 1$. Reconciled real-data weight arrays and SHA-256 checksums reside in \texttt{lahsa\_\allowbreak weights\_\allowbreak B300.\allowbreak npz} and \texttt{news\_\allowbreak weights\_\allowbreak B12.\allowbreak npz}.

The replication software uses Python 3.12.16, NumPy 2.4.3, SciPy 1.17.1, Numba 0.67.0, FINUFFT 2.4.1, \texttt{psutil} 7.2.2, and \texttt{threadpoolctl} 3.6.0.

RCG-LB is implemented in \texttt{lb.\allowbreak py}, BFGS and refinement in \texttt{formal\_\allowbreak model.\allowbreak py}, the simulation drivers in \texttt{formal\_\allowbreak run.\allowbreak py}/\texttt{formal\_\allowbreak summary.\allowbreak py}, and provenance hashes in \texttt{data\_\allowbreak provenance.\allowbreak json}. The archived simulation summaries include \texttt{mc\_\allowbreak summary\_\allowbreak complete.\allowbreak csv} (4,000 outer runs plus the 500-replicate S3 verification batch), \texttt{benchmark\_\allowbreak summary\_\allowbreak clean.\allowbreak csv} (164 timed jobs), \texttt{outer\_\allowbreak results\_\allowbreak accuracy.\allowbreak csv} and \texttt{paired\_\allowbreak exact\_\allowbreak accuracy.\allowbreak csv} (60 accuracy jobs). 

The real-data summary is \texttt{real\_\allowbreak data\_\allowbreak summary\_\allowbreak clean.\allowbreak csv}. The fit arrays are \texttt{lahsa\_\allowbreak reconciled\_\allowbreak results.\allowbreak npz} and \texttt{news\_\allowbreak reconciled\_\allowbreak results.\allowbreak npz}. The News branch diagnostics are in \texttt{news\_\allowbreak branch\_\allowbreak resolution.\allowbreak json}. The sample construction and analysis tables are \texttt{study6/\allowbreak sample\_\allowbreak construction.\allowbreak csv} and \texttt{study6/\allowbreak real\_\allowbreak data\_\allowbreak results.\allowbreak csv}. 

Executing \texttt{python3 study5/\allowbreak build.\allowbreak py} and \texttt{python3 study6/\allowbreak build.\allowbreak py} regenerates all tables, figures, and provenance manifests without rerunning any solver.

\section{Additional numerical results}

The generating equations and additional results below complement Section~5. They describe numerical agreement at common parameters, timing by workload and the empirical performance of the perturbation intervals.

\subsection{Simulation settings and accuracy}\label{sec:s3.1}

We specify the two designs used in Section~5.1 and compare fitted estimates and fixed-parameter evaluations across solvers. In both designs, subjects and groups are independent. For group $k$, we draw $m+u$ covariate vectors and observe responses for the first $m$. Write $Y_k=\mu_k(\bm{X}_k)+\epsilon_k$ with Gaussian errors independent across subjects and independent of the covariates. We use the following specifications based on \citet{Tan2025}, writing $x_1,\ldots,x_4$ for the coordinates of $\bm{x}\in\mathbb R^4$.

In S1, $\bm{X}_1\sim N_4(\bm{0},0.3^2\bm{R})$ and $\bm{X}_2\sim N_4(\bm{0},0.8^2\bm{R})$ with $\bm{R}=0.4\bm{I}_4+0.6\mathbf 1\mathbf 1^\top$. Both error variances are $0.01$ and
\begin{equation}\label{eq:s3_s1}
\mu_1(\bm{x})=x_1-x_2+x_3-x_4,\qquad
\mu_2(\bm{x})=x_1+x_2-x_3-x_4 .
\end{equation}
Symmetry of the response difference gives $\theta=1/2$.

In S3, $\bm{X}_1\sim N_4(\bm{0},\bm{I}_4)$ and $\bm{X}_2\sim N_4(\bm{0},4\bm{I}_4)$. Both error variances are $0.25$ and
\begin{equation}\label{eq:s3_s3}
\begin{aligned}
\mu_1(\bm{x})&=x_1+x_2+\exp\{(x_3+\sqrt3 x_4)/2\},\\
\mu_2(\bm{x})&=1+x_1-x_2+\exp\{(x_3+x_4)/\sqrt2\}.
\end{aligned}
\end{equation}
The linear terms and errors in $Y_2-Y_1$ have combined variance $8+2+0.5=10.5$. Conditional on the two lognormal terms, the comparison probability is Gaussian. For independent standard normal $Z_1,Z_2$, the reference value is
\begin{equation}\label{eq:s3_int}
\theta=\mathbb E\,\Phi\!\left(\frac{1+\exp(2Z_2)-\exp(Z_1)}{\sqrt{10.5}}\right).
\end{equation}

The implementation evaluates this integral by a product Gauss--Hermite rule with 120 nodes per dimension. The value reported in the final summary is 0.648505 to six decimals.

The accuracy study comprised 60 method--data combinations. Each original fit used three starting values for the free coefficients, namely the weighted least-squares start, zero and 0.7 times the weighted least-squares start. Perturbation fits used their own weighted least-squares starts. For each method, eight sequences contained 12 perturbations each and four data sets had only original fits, giving 132 fits per method. All 60 combinations were completed. The comparisons in Tables~\ref{tab:1} and~\ref{tab:s1} use the weighted least-squares start.

\begin{table}[!htbp]
\centering
\caption{Paired absolute differences from the direct fit ($\times 10^{-9}$).}
\label{tab:s1}
\footnotesize
\setlength{\tabcolsep}{0pt}
\begin{tabular*}{\textwidth}{@{\extracolsep{\fill}}lcccccc@{}}
\toprule
Design & $m=u$ & Method & Point & All fits & SE & Endpoint \\
\midrule
S1 & 50 & FINUFFT & 0.0005 & 0.0005 & $<$0.0001 & 0.0005 \\
S1 & 50 & Quintic spline & 0.0003 & 0.0060 & 0.0008 & 0.0015 \\
S1 & 50 & Pair grid & 0.252 & 1.27 & 0.054 & 0.357 \\
S1 & 50 & RCG-LB & 0.030 & 3.10 & 0.085 & 0.196 \\
S1 & 120 & FINUFFT & $<$0.0001 & $<$0.0001 & $<$0.0001 & $<$0.0001 \\
S1 & 120 & Quintic spline & 0.0003 & 0.0027 & 0.0001 & 0.0006 \\
S1 & 120 & Pair grid & 0.028 & 0.153 & 0.019 & 0.052 \\
S1 & 120 & RCG-LB & 0.017 & 0.148 & 0.019 & 0.053 \\
S1 & 240 & FINUFFT & $<$0.0001 & $<$0.0001 & --- & --- \\
S1 & 240 & Quintic spline & $<$0.0001 & $<$0.0001 & --- & --- \\
S1 & 240 & Pair grid & 0.0018 & 0.0018 & --- & --- \\
S1 & 240 & RCG-LB & 0.0034 & 0.0034 & --- & --- \\
S3 & 50 & FINUFFT & $<$0.0001 & 0.0010 & $<$0.0001 & $<$0.0001 \\
S3 & 50 & Quintic spline & $<$0.0001 & 0.0010 & $<$0.0001 & 0.0001 \\
S3 & 50 & Pair grid & 0.042 & 0.586 & 0.024 & 0.084 \\
S3 & 50 & RCG-LB & 0.108 & 0.617 & 0.065 & 0.131 \\
S3 & 120 & FINUFFT & $<$0.0001 & $<$0.0001 & $<$0.0001 & $<$0.0001 \\
S3 & 120 & Quintic spline & 0.0001 & 0.0009 & $<$0.0001 & 0.0003 \\
S3 & 120 & Pair grid & 0.0026 & 10.8 & 1.28 & 2.50 \\
S3 & 120 & RCG-LB & 0.0040 & 13.1 & 1.17 & 2.29 \\
S3 & 240 & FINUFFT & $<$0.0001 & $<$0.0001 & --- & --- \\
S3 & 240 & Quintic spline & $<$0.0001 & $<$0.0001 & --- & --- \\
S3 & 240 & Pair grid & 0.0010 & 0.0010 & --- & --- \\
S3 & 240 & RCG-LB & 0.0009 & 0.0009 & --- & --- \\
\bottomrule
\end{tabular*}
\par\vspace{4pt}\noindent\parbox{\textwidth}{\footnotesize\textit{Note:} All entries are scaled by $10^{9}$ (e.g., $0.108$ represents $1.08\times 10^{-10}$); $<$0.0001 indicates a value below $10^{-13}$. Each row takes maxima over the two data sets within a design and group size. The all-fits column includes all available draws. A dash denotes a point-only comparison.}
\end{table}

\begin{table}[!htbp]
\centering
\caption{Checks against the direct kernel at the parameter returned by each method ($\times 10^{-9}$).}
\label{tab:s2}
\footnotesize
\setlength{\tabcolsep}{0pt}
\begin{tabular*}{\textwidth}{@{\extracolsep{\fill}}lccccccc@{}}
\toprule
Method & $m$ & Data sets & Prediction & Loss & Gradient & Direct gradient norm & Estimate \\
\midrule
FINUFFT & 50 & 4 & 1.68 & $<$0.0001 & $<$0.0001 & 9.98 & 0.0010 \\
FINUFFT & 120 & 4 & 0.764 & $<$0.0001 & $<$0.0001 & 9.78 & $<$0.0001 \\
Quintic spline & 50 & 4 & 7.10 & 0.0006 & 0.0047 & 9.98 & 0.0060 \\
Quintic spline & 120 & 4 & 31.5 & 0.0014 & 0.0068 & 9.78 & 0.0028 \\
Pair grid & 50 & 4 & 75.2 & 0.158 & 4.62 & 10.6 & 0.050 \\
Pair grid & 120 & 4 & 34.7 & 0.108 & 80.9 & 79.3 & 0.0061 \\
RCG-LB & 50 & 4 & 151 & 0.190 & 37.9 & 41.8 & 0.061 \\
RCG-LB & 120 & 4 & 84.5 & 0.693 & 38.5 & 42.8 & 0.0090 \\
RCG-LB & 240 & 2 & 8.91 & 0.0015 & 0.022 & 8.45 & $<$0.0001 \\
\bottomrule
\end{tabular*}
\par\vspace{4pt}\noindent\parbox{\textwidth}{\footnotesize\textit{Note:} All entries are scaled by $10^{9}$; $<$0.0001 indicates a value below $10^{-13}$. Each row reports the largest recorded absolute discrepancies and the largest infinity norm of the direct gradient. The eight data sets at $m=50,120$ were checked for every fast method. At $m=240$ the first data set in each design was also checked for RCG-LB.}
\end{table}

All 34 checks met the specified tolerances of $10^{-8}$ for loss, $10^{-7}$ for the gradient and $10^{-6}$ for the direct gradient norm, predictions and final estimates. These comparisons assess the field and gradient calculations at a common parameter. Table~\ref{tab:s1} also includes any difference in the parameters selected by optimisation.

\begin{table}[!htbp]
\centering
\caption{Sensitivity to initialisation across the three starting values.}
\label{tab:s3}
\footnotesize
\setlength{\tabcolsep}{0pt}
\begin{tabular*}{\textwidth}{@{\extracolsep{\fill}}lcccccc@{}}
\toprule
Design & $m$ & Data set & Direct loss & Grid loss & Direct est. ($\times 10^{-9}$) & Grid est. ($\times 10^{-9}$) \\
\midrule
S1 & 50 & 1 & $<$0.0001 & $<$0.0001 & 0.175 & 0.175 \\
S1 & 50 & 2 & 0.0321 & 0.0210 & 0.00914$^\dagger$ & 0.0123$^\dagger$ \\
S1 & 120 & 1 & $<$0.0001 & $<$0.0001 & 0.834 & 0.833 \\
S1 & 120 & 2 & $<$0.0001 & $<$0.0001 & 1.37 & 1.37 \\
S1 & 240 & 1 & $<$0.0001 & $<$0.0001 & 0.493 & 0.493 \\
S1 & 240 & 2 & $<$0.0001 & $<$0.0001 & 0.429 & 0.429 \\
S3 & 50 & 1 & $<$0.0001 & $<$0.0001 & 4.45 & 4.45 \\
S3 & 50 & 2 & 0.0934 & 0.0934 & 0.0141$^\dagger$ & 0.0141$^\dagger$ \\
S3 & 120 & 1 & $<$0.0001 & $<$0.0001 & 0.265 & 0.265 \\
S3 & 120 & 2 & $<$0.0001 & $<$0.0001 & 2.10 & 2.10 \\
S3 & 240 & 1 & $<$0.0001 & $<$0.0001 & 1.11 & 1.11 \\
S3 & 240 & 2 & $<$0.0001 & $<$0.0001 & 0.490 & 0.490 \\
\bottomrule
\end{tabular*}
\par\vspace{4pt}\noindent\parbox{\textwidth}{\footnotesize\textit{Note:} Each entry is the range across the three original fits, taking the largest component range for the estimate. In the loss columns, $<$0.0001 denotes machine-precision agreement ($\le 1.67\times 10^{-15}$). Estimate columns are scaled by $10^{9}$ except for entries marked $^\dagger$, which report unscaled ranges on the two data sets where different starting values converged to distinct local minima.}
\end{table}

In Table~\ref{tab:s3}, grid denotes RCG-LB. The largest within-sample changes in the estimates occurred in the same two samples for both algorithms.

\FloatBarrier
\subsection{Timing by workload}\label{sec:s3.2}

Tables~\ref{tab:s4} and~\ref{tab:s5} expand the workload comparisons in Section~5.2. The 164 benchmark runs followed the hardware, software and single-thread protocol in Section~\ref{sec:s2.3}, using a common data set within each design and group size. FINUFFT used a transform tolerance of $10^{-12}$. The spline variant used periodic interpolation of degree five on an equispaced Fourier grid. The pair grid used eight interpolation nodes per pair and RCG-LB used eight per subject, with refinement as in Section~\ref{sec:s2.2}.

The timing definitions are given in Section~\ref{sec:s2.3}. A numerical audit within a guarded fit is included in the fit time. For a resumed run, \texttt{wall\_s} measures the recorded session. RSS is the high-water mark for the full workload. Direct Gaussian summation at 240 subjects per group contributes a point time. Across the benchmark runs, 12 fits required refinement and none required fallback.

\begingroup
\footnotesize
\setlength{\tabcolsep}{3.6pt}
\renewcommand{\arraystretch}{0.96}
\setlength{\LTcapwidth}{\textwidth}
{\setlength{\tabcolsep}{7.2pt}
\begin{longtable}{@{}lccccccccc@{}}
\caption{Medians across repeated runs of each workload.}\label{tab:s4}\\
\toprule
Design & $m=u$ & Method & $B$ & Runs & Point & Sequence & Wall & RSS (MiB) & Refined \\
\midrule
\endfirsthead
\multicolumn{10}{l}{\tablename~\thetable\ (continued)}\\
\toprule
Design & $m=u$ & Method & $B$ & Runs & Point & Sequence & Wall & RSS (MiB) & Refined \\
\midrule
\endhead
\midrule
\endfoot
\bottomrule
\endlastfoot
S1 & 50 & Direct Gaussian & 12 & 3 & 19.1906 & 143.5821 & 143.8007 & 166.4 & 0 \\
S1 & 50 & FINUFFT & 12 & 3 & 0.6156 & 10.2227 & 10.424 & 134.7 & 0 \\
S1 & 50 & Quintic spline & 12 & 3 & 0.4233 & 4.9819 & 5.1277 & 148.4 & 0 \\
S1 & 50 & Pair grid & 12 & 3 & 0.7629 & 2.0744 & 2.2343 & 164.0 & 0 \\
S1 & 50 & RCG-LB & 12 & 3 & 1.14 & 2.0402 & 2.1505 & 164.9 & 0 \\
S1 & 120 & Direct Gaussian & 12 & 3 & 206.1422 & 2589.7009 & 2589.979 & 203.8 & 0 \\
S1 & 120 & FINUFFT & 12 & 3 & 0.8836 & 12.5788 & 12.7459 & 205.9 & 0 \\
S1 & 120 & Quintic spline & 12 & 3 & 0.9372 & 14.9976 & 15.161 & 178.0 & 0 \\
S1 & 120 & Pair grid & 12 & 3 & 0.8751 & 4.1533 & 4.3362 & 230.5 & 0 \\
S1 & 120 & RCG-LB & 12 & 3 & 0.7607 & 2.2635 & 2.3742 & 164.9 & 3 \\
S1 & 240 & Direct Gaussian & 0 & 1 & 2693.4733 & --- & 2693.5012 & 239.4 & 0 \\
S1 & 240 & FINUFFT & 3 & 3 & 3.3023 & 13.6753 & 13.7473 & 258.6 & 0 \\
S1 & 240 & Quintic spline & 3 & 3 & 3.9392 & 16.4036 & 16.4536 & 258.2 & 0 \\
S1 & 240 & Pair grid & 3 & 3 & 1.7239 & 4.0691 & 4.1294 & 272.6 & 0 \\
S1 & 240 & RCG-LB & 3 & 3 & 0.7914 & 1.5317 & 1.5823 & 164.9 & 0 \\
S1 & 500 & FINUFFT & 3 & 3 & 16.2736 & 74.2127 & 74.3041 & 507.1 & 0 \\
S1 & 500 & Quintic spline & 3 & 3 & 19.9701 & 82.8111 & 82.9074 & 489.4 & 0 \\
S1 & 500 & Pair grid & 3 & 3 & 5.4998 & 18.3525 & 18.4496 & 463.3 & 0 \\
S1 & 500 & RCG-LB & 3 & 3 & 1.5777 & 3.221 & 3.2652 & 165.3 & 0 \\
S1 & 1000 & FINUFFT & 0 & 3 & 49.6379 & --- & 49.6606 & 1074.5 & 0 \\
S1 & 1000 & Quintic spline & 0 & 3 & 34.4956 & --- & 34.5002 & 1166.7 & 0 \\
S1 & 1000 & Pair grid & 0 & 3 & 7.8385 & --- & 7.8458 & 1034.9 & 0 \\
S1 & 1000 & RCG-LB & 0 & 3 & 0.9173 & --- & 0.9232 & 165.4 & 0 \\
S1 & 2000 & FINUFFT & 0 & 3 & 165.6294 & --- & 165.7027 & 2118.8 & 0 \\
S1 & 2000 & Quintic spline & 0 & 3 & 142.2206 & --- & 142.2491 & 2730.5 & 0 \\
S1 & 2000 & Pair grid & 0 & 3 & 30.8262 & --- & 30.9859 & 1292.1 & 0 \\
S1 & 2000 & RCG-LB & 0 & 3 & 0.9585 & --- & 0.9663 & 155.8 & 0 \\
S1 & 5000 & RCG-LB & 0 & 3 & 11.4984 & --- & 11.541 & 173.3 & 0 \\
S3 & 50 & Direct Gaussian & 12 & 3 & 13.521 & 107.3809 & 107.485 & 190.5 & 0 \\
S3 & 50 & FINUFFT & 12 & 3 & 0.4382 & 5.1293 & 5.279 & 146.9 & 0 \\
S3 & 50 & Quintic spline & 12 & 3 & 0.3247 & 4.9082 & 4.9931 & 150.7 & 0 \\
S3 & 50 & Pair grid & 12 & 3 & 0.7663 & 1.9761 & 2.0735 & 172.1 & 0 \\
S3 & 50 & RCG-LB & 12 & 3 & 0.7097 & 2.0671 & 2.1939 & 165.0 & 0 \\
S3 & 120 & Direct Gaussian & 12 & 3 & 249.0202 & 2695.7322 & 2695.8759 & 203.1 & 0 \\
S3 & 120 & FINUFFT & 12 & 3 & 1.0313 & 15.0588 & 15.1722 & 213.7 & 0 \\
S3 & 120 & Quintic spline & 12 & 3 & 1.2684 & 18.9721 & 19.1577 & 194.8 & 0 \\
S3 & 120 & Pair grid & 12 & 3 & 1.1792 & 4.9913 & 5.123 & 221.1 & 0 \\
S3 & 120 & RCG-LB & 12 & 3 & 0.7908 & 2.6411 & 2.7962 & 164.8 & 0 \\
S3 & 240 & Direct Gaussian & 0 & 1 & 2899.1962 & --- & 2899.2152 & 243.2 & 0 \\
S3 & 240 & FINUFFT & 3 & 3 & 3.9061 & 16.4417 & 16.4806 & 273.9 & 0 \\
S3 & 240 & Quintic spline & 3 & 3 & 5.7165 & 27.2429 & 27.3238 & 243.0 & 0 \\
S3 & 240 & Pair grid & 3 & 3 & 2.0719 & 5.4325 & 5.512 & 264.5 & 0 \\
S3 & 240 & RCG-LB & 3 & 3 & 1.2398 & 2.4449 & 2.4967 & 165.0 & 0 \\
S3 & 500 & FINUFFT & 3 & 3 & 21.8268 & 87.2084 & 87.3685 & 523.5 & 0 \\
S3 & 500 & Quintic spline & 3 & 3 & 27.2831 & 109.6102 & 109.6739 & 495.9 & 0 \\
S3 & 500 & Pair grid & 3 & 3 & 6.0787 & 20.9633 & 21.0814 & 465.0 & 0 \\
S3 & 500 & RCG-LB & 3 & 3 & 1.8085 & 6.1268 & 6.1973 & 166.6 & 9 \\
S3 & 1000 & FINUFFT & 0 & 3 & 13.9822 & --- & 13.987 & 1053.8 & 0 \\
S3 & 1000 & Quintic spline & 0 & 3 & 21.6455 & --- & 21.6497 & 1053.2 & 0 \\
S3 & 1000 & Pair grid & 0 & 3 & 4.0372 & --- & 4.0427 & 822.2 & 0 \\
S3 & 1000 & RCG-LB & 0 & 3 & 0.71 & --- & 0.717 & 168.2 & 0 \\
S3 & 2000 & FINUFFT & 0 & 3 & 157.7542 & --- & 157.7989 & 2955.9 & 0 \\
S3 & 2000 & Quintic spline & 0 & 3 & 296.0409 & --- & 296.0908 & 2501.6 & 0 \\
S3 & 2000 & Pair grid & 0 & 3 & 143.1631 & --- & 143.2106 & 1585.4 & 0 \\
S3 & 2000 & RCG-LB & 0 & 3 & 8.1408 & --- & 8.1616 & 163.2 & 0 \\
S3 & 5000 & RCG-LB & 0 & 3 & 18.8369 & --- & 18.8671 & 173.6 & 0 \\
\end{longtable}
}
\vspace{-4pt}\noindent\parbox{\textwidth}{\footnotesize\textit{Note:} Times are in seconds. The last column gives the number of refined fits across runs. Point-only workloads have no sequence time.}\medskip

\endgroup

\begingroup
\footnotesize
\setlength{\tabcolsep}{3.6pt}
\renewcommand{\arraystretch}{0.96}
\setlength{\LTcapwidth}{\textwidth}
{\setlength{\tabcolsep}{8.2pt}
\begin{longtable}{@{}lcccccccc@{}}
\caption{Timing components and run-to-run variation, in seconds.}\label{tab:s5}\\
\toprule
Design & $m$ & Method & $B$ & Preparation & Core & Fitting & Min point & Max point \\
\midrule
\endfirsthead
\multicolumn{9}{l}{\tablename~\thetable\ (continued)}\\
\toprule
Design & $m$ & Method & $B$ & Preparation & Core & Fitting & Min point & Max point \\
\midrule
\endhead
\midrule
\endfoot
\bottomrule
\endlastfoot
S1 & 50 & Direct Gaussian & 12 & 0.1371 & 130.6375 & 143.4435 & 19.1052 & 26.1754 \\
S1 & 50 & FINUFFT & 12 & 0.0595 & 9.1972 & 10.1422 & 0.4087 & 0.6673 \\
S1 & 50 & Quintic spline & 12 & 0.0500 & 4.4494 & 4.9434 & 0.3899 & 0.4269 \\
S1 & 50 & Pair grid & 12 & 0.0439 & 1.6068 & 2.0305 & 0.6473 & 1.2521 \\
S1 & 50 & RCG-LB & 12 & 0.0530 & 1.7256 & 1.9871 & 0.9150 & 1.1598 \\
S1 & 120 & Direct Gaussian & 12 & 0.2847 & 2355.0572 & 2589.4162 & 203.2452 & 210.1135 \\
S1 & 120 & FINUFFT & 12 & 0.2309 & 11.5764 & 12.3420 & 0.7771 & 0.9266 \\
S1 & 120 & Quintic spline & 12 & 0.2688 & 13.8721 & 14.7109 & 0.9090 & 1.0767 \\
S1 & 120 & Pair grid & 12 & 0.0312 & 3.3968 & 4.1253 & 0.8319 & 0.8930 \\
S1 & 120 & RCG-LB & 12 & 0.0213 & 1.9041 & 2.2422 & 0.7430 & 0.9119 \\
S1 & 240 & Direct Gaussian & 0 & 0.0367 & 2549.1917 & 2693.4367 & 2693.4733 & 2693.4733 \\
S1 & 240 & FINUFFT & 3 & 0.2741 & 12.6964 & 13.4427 & 3.1639 & 3.6915 \\
S1 & 240 & Quintic spline & 3 & 0.2155 & 15.4004 & 16.1972 & 3.8506 & 4.1542 \\
S1 & 240 & Pair grid & 3 & 0.0187 & 3.3335 & 4.0359 & 1.5907 & 1.8245 \\
S1 & 240 & RCG-LB & 3 & 0.0279 & 1.3105 & 1.4941 & 0.7826 & 0.8826 \\
S1 & 500 & FINUFFT & 3 & 1.5492 & 69.8475 & 72.6635 & 16.0921 & 20.3647 \\
S1 & 500 & Quintic spline & 3 & 1.3270 & 78.4346 & 81.4841 & 19.7275 & 20.2384 \\
S1 & 500 & Pair grid & 3 & 0.0821 & 14.8075 & 18.2596 & 5.0314 & 6.5859 \\
S1 & 500 & RCG-LB & 3 & 0.0233 & 2.9202 & 3.2156 & 1.3919 & 1.7523 \\
S1 & 1000 & FINUFFT & 0 & 1.2297 & 47.2235 & 48.4082 & 27.7249 & 55.8424 \\
S1 & 1000 & Quintic spline & 0 & 0.7074 & 32.4357 & 33.9134 & 33.4428 & 59.6502 \\
S1 & 1000 & Pair grid & 0 & 0.0082 & 6.5445 & 7.8303 & 7.6812 & 8.0672 \\
S1 & 1000 & RCG-LB & 0 & 0.0013 & 0.8780 & 0.9160 & 0.8760 & 1.0643 \\
S1 & 2000 & FINUFFT & 0 & 7.4551 & 151.1992 & 158.4327 & 154.7976 & 167.6270 \\
S1 & 2000 & Quintic spline & 0 & 68.3995 & 69.1098 & 72.2749 & 140.6744 & 157.0646 \\
S1 & 2000 & Pair grid & 0 & 0.0222 & 17.2767 & 30.7749 & 30.4712 & 30.8336 \\
S1 & 2000 & RCG-LB & 0 & 0.0013 & 0.8839 & 0.9571 & 0.9253 & 0.9766 \\
S1 & 5000 & RCG-LB & 0 & 0.0135 & 11.2084 & 11.4849 & 11.4381 & 14.8387 \\
S3 & 50 & Direct Gaussian & 12 & 0.1083 & 99.1258 & 107.3353 & 12.8467 & 13.8538 \\
S3 & 50 & FINUFFT & 12 & 0.0767 & 4.6425 & 5.0773 & 0.4314 & 0.4611 \\
S3 & 50 & Quintic spline & 12 & 0.0556 & 4.3969 & 4.8616 & 0.2867 & 0.3658 \\
S3 & 50 & Pair grid & 12 & 0.0223 & 1.5250 & 1.9538 & 0.5450 & 0.9408 \\
S3 & 50 & RCG-LB & 12 & 0.0411 & 1.6585 & 2.0221 & 0.6581 & 0.8124 \\
S3 & 120 & Direct Gaussian & 12 & 0.1919 & 2490.8668 & 2695.5994 & 249.0019 & 251.1775 \\
S3 & 120 & FINUFFT & 12 & 0.2197 & 14.0457 & 14.8391 & 0.9919 & 1.0496 \\
S3 & 120 & Quintic spline & 12 & 0.2494 & 17.8673 & 18.7565 & 1.1871 & 1.2827 \\
S3 & 120 & Pair grid & 12 & 0.0477 & 3.9696 & 4.9342 & 0.7926 & 1.4195 \\
S3 & 120 & RCG-LB & 12 & 0.0376 & 2.2872 & 2.6004 & 0.7495 & 1.0900 \\
S3 & 240 & Direct Gaussian & 0 & 0.0532 & 2748.3291 & 2899.1430 & 2899.1962 & 2899.1962 \\
S3 & 240 & FINUFFT & 3 & 0.2127 & 15.5152 & 16.2297 & 3.7130 & 3.9479 \\
S3 & 240 & Quintic spline & 3 & 0.3206 & 25.8172 & 26.9556 & 4.6889 & 9.9096 \\
S3 & 240 & Pair grid & 3 & 0.0194 & 4.6090 & 5.4184 & 1.6569 & 2.5452 \\
S3 & 240 & RCG-LB & 3 & 0.0260 & 2.1970 & 2.4168 & 1.1574 & 1.4804 \\
S3 & 500 & FINUFFT & 3 & 1.2925 & 83.1601 & 85.8072 & 21.3783 & 21.9936 \\
S3 & 500 & Quintic spline & 3 & 1.3046 & 104.3916 & 108.3055 & 27.2307 & 27.5636 \\
S3 & 500 & Pair grid & 3 & 0.0889 & 17.5207 & 20.8314 & 5.9201 & 6.3825 \\
S3 & 500 & RCG-LB & 3 & 0.0252 & 5.5609 & 6.1015 & 1.6884 & 1.8644 \\
S3 & 1000 & FINUFFT & 0 & 0.2328 & 13.3088 & 13.7810 & 13.3668 & 15.0078 \\
S3 & 1000 & Quintic spline & 0 & 0.2727 & 20.7517 & 21.4304 & 19.9644 & 21.7715 \\
S3 & 1000 & Pair grid & 0 & 0.0056 & 3.4772 & 4.0316 & 3.9220 & 4.3967 \\
S3 & 1000 & RCG-LB & 0 & 0.0008 & 0.6887 & 0.7091 & 0.6318 & 0.8389 \\
S3 & 2000 & FINUFFT & 0 & 62.6946 & 87.9389 & 95.1259 & 151.1481 & 157.8322 \\
S3 & 2000 & Quintic spline & 0 & 18.8643 & 264.8311 & 277.1765 & 196.2254 & 296.2613 \\
S3 & 2000 & Pair grid & 0 & 0.1668 & 122.9677 & 142.9963 & 143.0681 & 144.3137 \\
S3 & 2000 & RCG-LB & 0 & 0.0038 & 7.9228 & 8.1370 & 8.1305 & 9.2300 \\
S3 & 5000 & RCG-LB & 0 & 0.0126 & 18.4637 & 18.8243 & 18.7904 & 18.9204 \\
\end{longtable}
}
\vspace{-4pt}\noindent\parbox{\textwidth}{\footnotesize\textit{Note:} Preparation, core calculations and the full fitting routine are medians for the assigned workload. The core clock is nested in the fitting routine. The last two columns give the minimum and maximum original-fit time. For one run the two coincide. The raw records retain individual run times and peak RSS.}\medskip

\endgroup

\subsection{Coverage and interval length}\label{sec:s3.3}

Tables~\ref{tab:s6}--\ref{tab:s9} expand the inferential comparisons in Section~5.3. For each estimator, let $T_i$ and $s_i$ denote the estimate and the sample standard deviation of its $B$ perturbation estimates in data set $i$. Bias and RMSE are the mean of $T_i-\theta$ and the square root of its mean square. Monte Carlo SD uses divisor $R-1$ across the $R$ data sets. Mean SE is the average of $s_i$. An interval covers when its closed endpoints contain the generating value. For empirical coverage $\widehat p$ the Monte Carlo standard error is $\{\widehat p(1-\widehat p)/R\}^{1/2}$.

The primary interval is $T_i\pm z_{0.975}s_i$. The $t$-Wald interval uses the 0.975 quantile of $t_{B-1}$. The percentile interval uses the 0.025 and 0.975 quantiles of the perturbation estimates, interpolating between order statistics at positions $k/(B+1)$. The additional S3 sample uses a separate stream of 500 data sets. The pooled results combine these with the original 500. All three estimators share the same weights within a data set.

\begingroup
\footnotesize
\setlength{\tabcolsep}{4.0pt}
\renewcommand{\arraystretch}{1.0}
\setlength{\LTcapwidth}{\textwidth}
{\setlength{\tabcolsep}{7.0pt}
\begin{longtable}{@{}lccccccccc@{}}
\caption{Estimation performance and Wald coverage.}\label{tab:s6}\\
\toprule
Sample & $(m,u)$ & Est. & Bias & SD & RMSE & SE & SE/SD & Coverage & MCSE \\
\midrule
\endfirsthead
\multicolumn{10}{l}{\tablename~\thetable\ (continued)}\\
\toprule
Sample & $(m,u)$ & Est. & Bias & SD & RMSE & SE & SE/SD & Coverage & MCSE \\
\midrule
\endhead
\midrule
\endfoot
\bottomrule
\endlastfoot
S1 & (100, 100) & 1 & -0.001713 & 0.03341 & 0.03342 & 0.031515 & 0.9433 & 92.40 & 1.19 \\
S1 & (100, 100) & 2 & -0.001712 & 0.033084 & 0.033095 & 0.031291 & 0.9458 & 92.20 & 1.20 \\
S1 & (100, 100) & 3 & -0.001726 & 0.033418 & 0.033429 & 0.031631 & 0.9465 & 92.20 & 1.20 \\
S1 & (100, 200) & 1 & -0.000492 & 0.025335 & 0.025315 & 0.026061 & 1.0286 & 94.80 & 0.99 \\
S1 & (100, 200) & 2 & -0.00051 & 0.025151 & 0.025131 & 0.025927 & 1.0309 & 95.00 & 0.97 \\
S1 & (100, 200) & 3 & -0.000485 & 0.02534 & 0.025319 & 0.02613 & 1.0312 & 94.80 & 0.99 \\
S1 & (200, 200) & 1 & -0.001464 & 0.022307 & 0.022333 & 0.022081 & 0.9899 & 94.80 & 0.99 \\
S1 & (200, 200) & 2 & -0.001468 & 0.022149 & 0.022176 & 0.021967 & 0.9917 & 95.00 & 0.97 \\
S1 & (200, 200) & 3 & -0.001489 & 0.022281 & 0.022309 & 0.022121 & 0.9928 & 95.00 & 0.97 \\
S1 & (200, 400) & 1 & -0.000198 & 0.01911 & 0.019091 & 0.018283 & 0.9568 & 93.60 & 1.09 \\
S1 & (200, 400) & 2 & -0.000208 & 0.019033 & 0.019015 & 0.018214 & 0.957 & 93.80 & 1.08 \\
S1 & (200, 400) & 3 & -0.000211 & 0.01912 & 0.019102 & 0.018303 & 0.9573 & 93.80 & 1.08 \\
S3 & (100, 100) & 1 & 0.000532 & 0.029091 & 0.029067 & 0.030228 & 1.0391 & 96.80 & 0.79 \\
S3 & (100, 100) & 2 & -0.000328 & 0.028963 & 0.028936 & 0.030096 & 1.0391 & 97.20 & 0.74 \\
S3 & (100, 100) & 3 & 0.000513 & 0.029119 & 0.029094 & 0.030307 & 1.0408 & 97.00 & 0.76 \\
S3 & (100, 200) & 1 & -0.000457 & 0.027956 & 0.027932 & 0.026252 & 0.9391 & 91.80 & 1.23 \\
S3 & (100, 200) & 2 & -0.001001 & 0.027861 & 0.027851 & 0.026167 & 0.9392 & 92.40 & 1.19 \\
S3 & (100, 200) & 3 & -0.000444 & 0.027967 & 0.027943 & 0.02629 & 0.94 & 91.80 & 1.23 \\
S3 & (200, 200) & 1 & -0.000639 & 0.019829 & 0.01982 & 0.021399 & 1.0792 & 95.80 & 0.90 \\
S3 & (200, 200) & 2 & -0.001192 & 0.019739 & 0.019755 & 0.021336 & 1.0809 & 95.80 & 0.90 \\
S3 & (200, 200) & 3 & -0.000653 & 0.01981 & 0.019801 & 0.021428 & 1.0816 & 96.00 & 0.88 \\
S3 & (200, 400) & 1 & -0.000221 & 0.01817 & 0.018153 & 0.018512 & 1.0188 & 95.20 & 0.96 \\
S3 & (200, 400) & 2 & -0.000576 & 0.018134 & 0.018125 & 0.018475 & 1.0188 & 94.80 & 0.99 \\
S3 & (200, 400) & 3 & -0.000215 & 0.018165 & 0.018148 & 0.018528 & 1.02 & 95.20 & 0.96 \\
S3 repeat & (100, 200) & 1 & -0.000161 & 0.028057 & 0.028029 & 0.026048 & 0.9284 & 93.00 & 1.14 \\
S3 repeat & (100, 200) & 2 & -0.000706 & 0.027915 & 0.027896 & 0.025971 & 0.9304 & 92.80 & 1.16 \\
S3 repeat & (100, 200) & 3 & -0.000155 & 0.027999 & 0.027971 & 0.026095 & 0.932 & 92.80 & 1.16 \\
S3 pooled & (100, 200) & 1 & -0.000309 & 0.027993 & 0.02798 & 0.02615 & 0.9342 & 92.40 & 0.84 \\
S3 pooled & (100, 200) & 2 & -0.000854 & 0.027874 & 0.027873 & 0.026069 & 0.9352 & 92.60 & 0.83 \\
S3 pooled & (100, 200) & 3 & -0.000299 & 0.027969 & 0.027957 & 0.026193 & 0.9365 & 92.30 & 0.84 \\
\end{longtable}
}
\vspace{-4pt}\noindent\parbox{\textwidth}{\footnotesize\textit{Note:} Each main row uses 500 data sets. The repeat and pooled rows refer only to S3 at $(100,200)$. Coverage and its Monte Carlo standard error are in percentage points. SE/SD divides mean SE by empirical SD.}\medskip

\endgroup

\begingroup
\footnotesize
\setlength{\tabcolsep}{4.0pt}
\renewcommand{\arraystretch}{1.0}
\setlength{\LTcapwidth}{\textwidth}
{\setlength{\tabcolsep}{7.8pt}
\begin{longtable}{@{}lcccccccc@{}}
\caption{Coverage (\%) and mean interval length under the three interval rules.}\label{tab:s7}\\
\toprule
Sample & $(m,u)$ & Est. & Wald (\%) & Length & t (\%) & Length & Percentile (\%) & Length \\
\midrule
\endfirsthead
\multicolumn{9}{l}{\tablename~\thetable\ (continued)}\\
\toprule
Sample & $(m,u)$ & Est. & Wald (\%) & Length & t (\%) & Length & Percentile (\%) & Length \\
\midrule
\endhead
\midrule
\endfoot
\bottomrule
\endlastfoot
S1 & (100, 100) & 1 & 92.4 & 0.12354 & 92.8 & 0.12404 & 92.8 & 0.12494 \\
S1 & (100, 100) & 2 & 92.2 & 0.12266 & 92.6 & 0.12316 & 93.0 & 0.12408 \\
S1 & (100, 100) & 3 & 92.2 & 0.12399 & 92.2 & 0.1245 & 93.0 & 0.12544 \\
S1 & (100, 200) & 1 & 94.8 & 0.10216 & 95.0 & 0.10278 & 94.6 & 0.10395 \\
S1 & (100, 200) & 2 & 95.0 & 0.10163 & 95.4 & 0.10225 & 95.0 & 0.10342 \\
S1 & (100, 200) & 3 & 94.8 & 0.10243 & 95.2 & 0.10305 & 94.4 & 0.1042 \\
S1 & (200, 200) & 1 & 94.8 & 0.08656 & 95.0 & 0.08709 & 95.2 & 0.08807 \\
S1 & (200, 200) & 2 & 95.0 & 0.08611 & 95.0 & 0.08663 & 95.6 & 0.08759 \\
S1 & (200, 200) & 3 & 95.0 & 0.08671 & 95.2 & 0.08724 & 95.6 & 0.08823 \\
S1 & (200, 400) & 1 & 93.6 & 0.07167 & 94.6 & 0.07211 & 94.8 & 0.07316 \\
S1 & (200, 400) & 2 & 93.8 & 0.0714 & 94.0 & 0.07184 & 95.2 & 0.0729 \\
S1 & (200, 400) & 3 & 93.8 & 0.07175 & 94.0 & 0.07219 & 95.2 & 0.07327 \\
S3 & (100, 100) & 1 & 96.8 & 0.11849 & 96.8 & 0.11897 & 97.4 & 0.12011 \\
S3 & (100, 100) & 2 & 97.2 & 0.11797 & 97.2 & 0.11845 & 97.0 & 0.11947 \\
S3 & (100, 100) & 3 & 97.0 & 0.1188 & 97.0 & 0.11929 & 97.4 & 0.12031 \\
S3 & (100, 200) & 1 & 91.8 & 0.10291 & 92.0 & 0.10354 & 92.2 & 0.10474 \\
S3 & (100, 200) & 2 & 92.4 & 0.10257 & 92.4 & 0.1032 & 93.2 & 0.1044 \\
S3 & (100, 200) & 3 & 91.8 & 0.10306 & 92.0 & 0.10369 & 92.8 & 0.10489 \\
S3 & (200, 200) & 1 & 95.8 & 0.08388 & 95.8 & 0.0844 & 96.6 & 0.08576 \\
S3 & (200, 200) & 2 & 95.8 & 0.08363 & 96.2 & 0.08415 & 96.8 & 0.0856 \\
S3 & (200, 200) & 3 & 96.0 & 0.08399 & 96.0 & 0.08451 & 97.0 & 0.08597 \\
S3 & (200, 400) & 1 & 95.2 & 0.07257 & 95.4 & 0.07301 & 95.2 & 0.07405 \\
S3 & (200, 400) & 2 & 94.8 & 0.07242 & 95.0 & 0.07286 & 95.2 & 0.07387 \\
S3 & (200, 400) & 3 & 95.2 & 0.07263 & 95.2 & 0.07307 & 95.2 & 0.07408 \\
S3 repeat & (100, 200) & 1 & 93.0 & 0.10211 & 93.0 & 0.10273 & 92.4 & 0.10413 \\
S3 repeat & (100, 200) & 2 & 92.8 & 0.10181 & 92.8 & 0.10243 & 92.8 & 0.10377 \\
S3 repeat & (100, 200) & 3 & 92.8 & 0.10229 & 93.0 & 0.10292 & 92.8 & 0.10425 \\
S3 pooled & (100, 200) & 1 & 92.4 & 0.10251 & 92.5 & 0.10313 & 92.3 & 0.10444 \\
S3 pooled & (100, 200) & 2 & 92.6 & 0.10219 & 92.6 & 0.10281 & 93.0 & 0.10409 \\
S3 pooled & (100, 200) & 3 & 92.3 & 0.10267 & 92.5 & 0.1033 & 92.8 & 0.10457 \\
\end{longtable}
}
\vspace{-4pt}\noindent\parbox{\textwidth}{\footnotesize\textit{Note:} Entries within a row refer to the same data sets.}\medskip

\endgroup

\begin{table}[!htbp]
\centering
\caption{Effect of the number of perturbations at $m=u=100$.}
\label{tab:s8}
\footnotesize
\setlength{\tabcolsep}{0pt}
\begin{tabular*}{\textwidth}{@{\extracolsep{\fill}}lccccc@{}}
\toprule
Design & Est. & SE, 200 & Wald, 200 & SE, 300 & Wald, 300 \\
\midrule
S1 & 1 & 0.031526 & 92.6 & 0.031515 & 92.4 \\
S1 & 2 & 0.031301 & 92.6 & 0.031291 & 92.2 \\
S1 & 3 & 0.031642 & 92.4 & 0.031631 & 92.2 \\
S3 & 1 & 0.030200 & 96.6 & 0.030228 & 96.8 \\
S3 & 2 & 0.030075 & 96.8 & 0.030096 & 97.2 \\
S3 & 3 & 0.030285 & 97.0 & 0.030307 & 97.0 \\
\bottomrule
\end{tabular*}
\par\vspace{4pt}\noindent\parbox{\textwidth}{\footnotesize\textit{Note:} The first 200 draws are a subset of the 300 used for the main results. Both columns use the same 500 original data sets. Coverage is in percent.}
\end{table}

Wald coverage changed by at most 0.4 percentage points in this comparison.

\begin{table}[!htbp]
\centering
\caption{Computation for the inference study.}
\label{tab:s9}
\footnotesize
\setlength{\tabcolsep}{0pt}
\begin{tabular*}{\textwidth}{@{\extracolsep{\fill}}lcccccccc@{}}
\toprule
Sample & $(m,u)$ & $B$ & Complete & Fits & Refined & Fallback & Warnings & Seconds \\
\midrule
S1 & (100, 100) & 300 & 500 & 150500 & 367 & 0 & 170 & 17.57 \\
S1 & (100, 200) & 200 & 500 & 100500 & 147 & 0 & 93 & 11.73 \\
S1 & (200, 200) & 200 & 500 & 100500 & 967 & 0 & 80 & 16.33 \\
S1 & (200, 400) & 200 & 500 & 100500 & 910 & 0 & 78 & 16.17 \\
S3 & (100, 100) & 300 & 500 & 150500 & 3464 & 4 & 45 & 22.45 \\
S3 & (100, 200) & 200 & 500 & 100500 & 2628 & 3 & 34 & 15.23 \\
S3 & (200, 200) & 200 & 500 & 100500 & 7699 & 0 & 105 & 22.73 \\
S3 & (200, 400) & 200 & 500 & 100500 & 7348 & 1 & 130 & 22.52 \\
S3 repeat & (100, 200) & 200 & 500 & 100500 & 2457 & 3 & 22 & 28.75 \\
\bottomrule
\end{tabular*}
\par\vspace{4pt}\noindent\parbox{\textwidth}{\footnotesize\textit{Note:} Each data set contributes one original fit and $B$ refits. Refined counts include fits that tried multiple resolutions. Fallback and optimiser warnings can overlap with refinement. The last column is median recorded preparation plus fitting time per data set in seconds, including all perturbations. The main batch drew on cloud computation and local completion, while the independent repeat ran locally. For matched timing comparisons we use Table~\ref{tab:s4}.}
\end{table}

All 500 data sets in each row yielded a full sequence. Completion counts use the final accepted records after recovery. A warning records a non-success return from the optimiser and can occur for a fit that passes the numerical checks. In the main batch, 8 of 4,000 data sets (0.2\%) used fallback, with one fallback each. The corresponding fit-level frequency was 8 in 904,000 (0.000885\%). Across the full batch, 23,530 of 904,000 fits (2.60\%) used more than one grid resolution.

\subsection{Matched exact-kernel checks at the low-coverage setting}\label{sec:s3.4}

To investigate the coverage pattern for S3 at $(m,u)=(100,200)$ in Section~5.3 and Table~\ref{tab:s7}, we compare RCG-LB and direct Gaussian-kernel summation on identical data and Gamma weights in three settings: S1 $(100,100)$, S1 $(200,400)$, and S3 $(100,200)$. Table~\ref{tab:s10} gives the range of the maximum discrepancies.

\begin{table}[!htbp]
\centering
\caption{Paired RCG-LB and direct Gaussian-kernel checks.}
\label{tab:s10}
\footnotesize
\setlength{\tabcolsep}{0pt}
\begin{tabular*}{\textwidth}{@{\extracolsep{\fill}}lc@{}}
\toprule
Quantity & Range across the three paired settings \\
\midrule
Point estimates (three estimators) & $4.41\times10^{-13}$ to $3.26\times10^{-9}$ \\
Gamma standard errors & $8.22\times10^{-12}$ to $4.35\times10^{-10}$ \\
\bottomrule
\end{tabular*}
\par\vspace{4pt}\noindent\parbox{\textwidth}{\footnotesize\textit{Note:} Ranges cover S1 $(100,100)$, S1 $(200,400)$, and S3 $(100,200)$ using identical data and Gamma weights.}
\end{table}

The discrepancies in Table~\ref{tab:s10} are small relative to the sampling variation in Tables~\ref{tab:s6}--\ref{tab:s7}. The paired checks quantify numerical error at the audited samples.

\section{Additional real data results}

These results supplement Section~6 with the construction of the two samples, paired solver comparisons and timing decompositions.

\subsection{Los Angeles homelessness data}\label{sec:s4.1}

Table~\ref{tab:s11} complements Section~6.1 by reporting matched-fit accuracy alongside the full perturbation results. The LAHSA source is the tract-level author file used in the real-data analysis of \citet[Section 5.2]{Tan2025}, containing 2,054 rows. The response field is \texttt{Total}; the seven covariates are \texttt{X.Industrial}, \texttt{X.Residential}, \texttt{X.Vacant}, \texttt{X.Commercial}, \texttt{X.OwnerOcc}, \texttt{X.Minority}, and \texttt{MedianHouseholdIncome}. The file codes 265 random-selected tracts (\texttt{selection.=1}), 244 preselected hotspot tracts (\texttt{selection.=2}), and 1,545 unvisited tracts (noting that \citet[Section 5.2]{Tan2025} refers to 264 random tracts, whereas the source file contains 265 records with \texttt{selection.=1}). The analysis draws $m=100$ labelled subjects from each selected group and $u=200$ covariate-only subjects from each of the two unvisited strata (\texttt{try3}), so $M_1=M_2=300$ and $d_1=d_2=7$ ($d=14$). Sampling uses seed 202612391 with no overlap between labelled and unlabelled pools, followed by joint standardisation across both sampled groups.

The archive contains 301 RCG-LB fits and their timings, including 13 fits matched to direct Gaussian summation (the original fit and the first 12 Gamma refits on identical weights).

For the 13 matched fits, the maximum absolute parameter discrepancies from direct Gaussian summation were $0$ (\texttt{exact}), $6.90\times10^{-11}$ (\texttt{finufft}), $7.12\times10^{-9}$ (\texttt{spline}). The grid methods gave $1.38\times10^{-6}$ (\texttt{grid\_direct}, single coarse resolution), $5.75\times10^{-8}$ (\texttt{grid\_direct\_guarded}, adaptive refinement), and $1.98\times10^{-7}$ (\texttt{grid\_rank}, RCG-LB). Table~\ref{tab:s11} reports estimator-wise RCG-LB accuracy and $B=300$ inference.

The earlier \texttt{B=12} reference runs (\texttt{exact} 8,483.45~s, \texttt{finufft} 61.20~s, \texttt{spline} 59.33~s, \texttt{grid\_direct} 30.65~s) used a different host architecture from the Apple Silicon runs. On Apple Silicon, \texttt{grid\_direct\_guarded} took 69.16~s on one thread. The \texttt{grid\_rank} fits totalled 7.41~s across 13 draws and 134.98~s across 301 draws (32.44~s elapsed on six processes). The timings refer to their respective hosts.

\begin{table}[!htbp]
\centering
\caption{LAHSA inference ($B=300$) and paired direct-kernel accuracy.}
\label{tab:s11}
\footnotesize
\setlength{\tabcolsep}{0pt}
\begin{tabular*}{\textwidth}{@{\extracolsep{\fill}}lccc@{}}
\toprule
Estimator & Max abs. error ($\times 10^{-7}$) & $B=300$ SE & 95\% Wald interval \\
\midrule
$\widehat\theta_1$ & 1.863 & 0.036615 & [0.5602, 0.7038] \\
$\widehat\theta_2$ & 1.977 & 0.036542 & [0.5594, 0.7026] \\
$\widehat\theta_3$ & 1.927 & 0.036637 & [0.5600, 0.7036] \\
\bottomrule
\end{tabular*}
\par\vspace{4pt}\noindent\parbox{\textwidth}{\footnotesize\textit{Note:} Maximum absolute errors relative to direct Gaussian summation are scaled by $10^{7}$ (e.g., $1.977$ represents $1.977\times 10^{-7}$) and taken over the original fit and the first 12 matched Gamma refits under identical weights.}
\end{table}

The largest endpoint gradient norm over the 301 RCG-LB fits was $2.038\times10^{-7}$. Summing recorded per-fit \texttt{pipeline\_s} yields 134.98 seconds (90.17 seconds for the first 200 perturbations). Meanwhile, the six-worker local elapsed time for all 301 fits was 32.44 seconds.

\subsection{Online news popularity data}\label{sec:s4.2}

Tables~\ref{tab:s12}--\ref{tab:s13} explain the local optimisation behaviour and computational cost in Section~6.2. The UCI package documents the Online News Popularity dataset as Mashable article statistics \citep{Fernandes2015}. Its metadata lists 39,797 instances, whereas the CSV file contains 39,644 complete rows across 61 columns. The analysis uses \texttt{shares} as the response, \texttt{is\_weekend} to separate weekday and weekend articles, and \texttt{n\_tokens\_title}, \texttt{n\_tokens\_content}, \texttt{num\_hrefs}, and \texttt{global\_subjectivity} as covariates. Each group contributes $m=1{,}000$ labelled and $u=1{,}000$ covariate-only records ($M_1=M_2=2{,}000$, $d_1=d_2=4$, $d=8$), sampled with seed 202612391 and standardised jointly.

In the reconciled $B=12$ comparison using unified weights, FINUFFT took 754.89 seconds and RCG-LB took 90.44 seconds. The FINUFFT timing combined four cluster draws with nine local draws, whereas the RCG-LB timing used the first 13 cluster draws. Numerical agreement is evaluated on the common data and weights for these mixed-host runs.

Eleven of the 13 draws agreed to between $9.8\times10^{-11}$ and $1.2\times10^{-6}$, while draws 4 and 9 differed by $1.308\times10^{-3}$ and $4.295\times10^{-4}$. Table~\ref{tab:s12} reports cross-initialisation diagnostics evaluating both solvers from each other's endpoints on the unified objective.

Draws 4 and 9 exhibit two genuine stationary basins of the non-convex SLS objective, within each of which RCG-LB and FINUFFT agree to $1.2\times10^{-10}$--$9.4\times10^{-9}$. Draw 6 lies in a single flat basin where cross-initialisation reduces the difference from $1.18\times10^{-6}$ to $2.14\times10^{-7}$--$2.78\times10^{-7}$. The estimates and intervals in Table~\ref{tab:4} use all $B=200$ perturbation draws.

\begin{table}[!htbp]
\centering
\caption{Local-minimum and cross-initialisation diagnostics for News perturbations.}
\label{tab:s12}
\footnotesize
\setlength{\tabcolsep}{5pt}
\begin{tabular}{cp{0.41\textwidth}p{0.41\textwidth}}
\toprule
Draw & Observed basins & Cross-initialisation comparison \\
\midrule
4 & Two minima: losses 0.2169662568 and 0.2166027547; endpoint gradients $3.61\times10^{-9}$ and $5.07\times10^{-9}$. & Single-start gap $1.308\times10^{-3}$. Matched-basin RCG-LB/FINUFFT differences: $2.92\times10^{-9}$ and $9.40\times10^{-9}$. \\
6 & One basin; single-start gap $1.181\times10^{-6}$ (cloud stop at gradient $1.47\times10^{-8}$). & After cross-initialisation, endpoint differences were $2.14\times10^{-7}$ and $2.78\times10^{-7}$. \\
9 & Two minima: losses 0.2186178756 and 0.2185567787; endpoint gradients $4.47\times10^{-9}$ and $4.50\times10^{-9}$. & Single-start gap $4.295\times10^{-4}$. Matched-basin estimate difference was $1.20\times10^{-10}$. \\
\bottomrule
\end{tabular}
\par\vspace{4pt}\noindent\parbox{\textwidth}{\footnotesize\textit{Note:} Draw indices are 0-based within the matched 12-replicate FINUFFT comparison.}
\end{table}

The complete $B=200$ sequence sums to 11,931.84 seconds (3.31 hours) of accumulated fit-pipeline time, decomposed in Table~\ref{tab:s13}.

\begin{table}[!htbp]
\centering
\caption{Accumulated News fit-pipeline time by workload.}
\label{tab:s13}
\footnotesize
\setlength{\tabcolsep}{0pt}
\begin{tabular*}{\textwidth}{@{\extracolsep{\fill}}lccc@{}}
\toprule
Workload & Fits & Accumulated time & Per-fit summary \\
\midrule
Regular RCG-LB fits & 186 & 1,323.02 s & median 6.09 s \\
Multi-resolution fits & 14 & 564.10 s & median 19.53 s \\
Draw 183 FINUFFT fallback with exact audit & 1 & 10,044.72 s & exact endpoint audit 9,963.73 s \\
Total original plus 200 refits & 201 & 11,931.84 s & summed pipeline time \\
\bottomrule
\end{tabular*}
\par\vspace{4pt}\noindent\parbox{\textwidth}{\footnotesize\textit{Note:} Draw 183's exact-kernel endpoint audit is included in its fallback fit.}
\end{table}

For replicate~183, a separate verification solved with FINUFFT in 32.73 seconds and checked the endpoint against RCG-LB at $r=256$ in 1.04 seconds (33.76 seconds total within rounding). Relative to the FINUFFT endpoint, the high-resolution grid cross-check differed by $8.33\times10^{-17}$ in loss, $2.55\times10^{-13}$ in gradient, and $3.00\times10^{-15}$ in the three estimates. The endpoint gradient was $7.79\times10^{-9}$, and the estimates differed by $3.88\times10^{-8}$ from the saved direct-kernel endpoint.

Replacing the 10,044.72-second cost of replicate~183 with this measured 33.76-second cross-check yields a projected batch total of $11{,}931.84 - 10{,}044.72 + 33.76 = 1{,}920.88$ seconds. Deducting only the 9,963.73-second direct-kernel endpoint check gives $1{,}968.11$ seconds; both totals are projections from the measured fit times.

\end{document}